\documentclass[11pt,a4paper]{article}
\usepackage[T1]{fontenc}
\usepackage{lmodern}
\usepackage[a4paper,textwidth=14cm,textheight=23.80cm,top=2.7cm,footskip=34pt,headsep=0pt,headheight=0pt]{geometry}
\usepackage{amsmath,amssymb,amsthm,mathtools}
\usepackage{enumitem}
\usepackage{needspace}
\setlist{nosep}
\setlist[enumerate]{leftmargin=*}
\usepackage[colorlinks=true,linkcolor=blue,citecolor=blue,urlcolor=blue]{hyperref}
\hypersetup{pdftitle={A quantitative de Finetti theorem for fermion pairs},pdfauthor={Robin Reuvers}}

\renewcommand{\thesection}{\Roman{section}}
\makeatletter
\renewcommand\section{\@startsection{section}{1}{\z@}%
  {-3.0ex \@plus -1ex \@minus -.2ex}{1.6ex \@plus .2ex}%
  {\centering\normalfont\normalsize\bfseries\MakeUppercase}}
\renewcommand\subsection{\@startsection{subsection}{2}{\z@}%
  {-2.6ex\@plus -1ex \@minus -.2ex}{1.2ex \@plus .2ex}%
  {\normalfont\normalsize\bfseries}}
\renewcommand{\@seccntformat}[1]{\csname the#1\endcsname.\quad}
\makeatother
\makeatletter\newcommand{\appsection}[1]{%
  \refstepcounter{section}%
  \par\addpenalty\@secpenalty\vspace{3.0ex plus 1ex minus .2ex}%
  {\centering\normalfont\normalsize\bfseries Appendix \thesection: #1\par}%
  \addcontentsline{toc}{section}{Appendix \thesection: #1}%
  \nobreak\vspace{1.6ex plus .2ex}\@afterheading}\makeatother

\theoremstyle{plain}
\newtheorem{theorem}{Theorem}
\newtheorem{maincorollary}[theorem]{Corollary}
\newtheorem{mainproposition}[theorem]{Proposition}
\newtheorem{lemma}{Lemma}[section]
\newtheorem{proposition}[lemma]{Proposition}

\theoremstyle{remark}
\newtheorem{remark}[lemma]{Remark}

\newcommand{\cH}{\mathcal{H}}
\newcommand{\cF}{\mathcal{F}}
\newcommand{\cN}{\mathcal{N}}
\newcommand{\cG}{\mathcal{G}}
\newcommand{\cA}{\mathcal{A}}
\newcommand{\C}{\mathbb{C}}
\newcommand{\R}{\mathbb{R}}
\newcommand{\1}{\mathbf{1}}
\newcommand{\dG}{\mathrm{d}\Gamma}
\newcommand{\Tr}{\operatorname{Tr}}
\renewcommand{\Re}{\operatorname{Re}}
\newcommand{\Var}{\operatorname{Var}}
\newcommand{\op}{\mathrm{op}}
\newcommand{\eps}{\epsilon}

\begin{document}

\title{\vspace{-14mm}\bfseries\Large A quantitative de Finetti theorem for fermion pairs}
\author{Robin Reuvers\\[4pt]
{\small Dipartimento di Matematica e Fisica, Universit\`a degli Studi Roma Tre,}\\
{\small Largo San Leonardo Murialdo 1, 00146 Roma, Italy}\\
{\small\texttt{robin.reuvers@uniroma3.it}}}
\date{}
\maketitle
\vspace{-8mm}

\begin{abstract}
In a superconductor, a macroscopic number of fermion pairs occupy the same two-particle state. We show that at this scale the pair correlations of every state of $N$ fermions are those of a mixture of BCS states (fermionic Gaussian states), up to an error of order $1/N$ that does not depend on the number of orbitals. Here, pair correlations are the expectations of products of pair operators, each divided by $\sqrt N$. Correlations below this scale, such as the exchange correlations of a Fermi sea, are not seen. This is a de Finetti theorem in which pairs play the role of particles and BCS states the role of product states, and the rate $1/N$ is optimal. It rests on a second result: for every number-conserving Hamiltonian that is a polynomial in the normalized pair operators, plus any one-body term, each eigenvector has, up to $O(1/N)$, the energy of its BCS state of maximal overlap. As a further consequence, Yang's conjecture on the largest eigenvalue of the $K$-particle density matrix holds to leading order in $N$ for every $K$, unless almost all orbitals are filled.


\end{abstract}

\newif\ifarxiv\arxivtrue
\ifarxiv
\makeatletter
\renewcommand*\l@section[2]{\ifnum\c@tocdepth>\z@\addpenalty\@secpenalty\addvspace{0pt\@plus\p@}%
  \setlength\@tempdima{2.6em}\begingroup\parindent\z@\rightskip\@pnumwidth\parfillskip-\@pnumwidth
  \leavevmode\bfseries\advance\leftskip\@tempdima\hskip-\leftskip#1\nobreak\hfil\nobreak
  \hb@xt@\@pnumwidth{\hss#2}\par\endgroup\fi}
\renewcommand*\l@subsection{\@dottedtocline{2}{2.6em}{2.2em}}
\makeatother
{\linespread{1}\small\setcounter{tocdepth}{1}\tableofcontents}
\fi
\section{Introduction}\label{sec:intro}
Let $\Psi\in\wedge^N\cH$ be a normalized state of $N$ fermions with one-particle Hilbert space $\cH$. By the Pauli
principle, the eigenvalues of its one-particle reduced density matrix $N\Tr_{2\dots N}|\Psi\rangle\langle\Psi|$ are at
most $1$. Its two-particle reduced density matrix $\gamma^{(2)}_\Psi=\binom N2\Tr_{3\dots N}|\Psi\rangle\langle\Psi|$
counts pairs: for a normalized pair wave function $g$, $\langle g|\gamma^{(2)}_\Psi|g\rangle$ is the expected number of
the $N(N-1)/2$ pairs that are in the state $g$. Yang showed that this number is at most of order $N$
\cite{Yang62,Yang63}. An eigenvalue of order $N$, which he called off-diagonal long-range order after Penrose and
Onsager \cite{PenroseOnsager56}, signals pair condensation, as in a superconductor \cite{BCS57} or a fermionic
superfluid.

For even $N$ and even, finite $\dim\cH$, Yang also showed that the largest possible eigenvalue is attained by the
antisymmetrized product $g_{\rm Y}\wedge\cdots\wedge g_{\rm Y}$ of $N/2$ copies of a pair wave function $g_{\rm Y}$
spread evenly over all orbitals. All $N/2$ pairs have the wave function $g_{\rm Y}$, as in a Bose--Einstein
condensate, but by the Pauli principle the product vanishes unless $g_{\rm Y}$ involves at least $N$ orbitals. As the
bosonic condensate $u^{\otimes N}$ is the projection of a coherent state onto $N$ particles, Yang's state is the
projection of a BCS state, a pure fermionic Gaussian state (Section~\ref{sec:setting} and Appendix~\ref{app:bcs}).

For bosons, the quantum de Finetti theorem says that the reduced density matrices of every state are approximately
those of a mixture of condensates. We show that a similar statement holds for fermion pairs, with the pair condensates
of BCS states in place of condensates. For every state of $N$ fermions, the part of order $N$ of the two-particle
density matrix is that of a mixture of BCS states, up to a relative error of order $1/N$, and the same holds for the
correlation functions of any number of pair operators.

For $g\in\wedge^2\cH$ let $B(g)$ annihilate a pair in the state $g$, so that
$\langle g|\gamma^{(2)}_\Psi|g\rangle=\langle\Psi|B^*(g)B(g)|\Psi\rangle$. By Yang's bound this is at most of order
$N\|g\|^2$, so the natural variable is $b(g)=N^{-1/2}B(g)$. The pair amplitude $\alpha_\omega\in\wedge^2\cH$ of a BCS
state $\omega$ is defined by $\langle g|\alpha_\omega\rangle=\omega(B(g))$. Our main result says that if
$\dim\cH<\infty$, then for every $\Psi\in\wedge^N\cH$ there is a phase-invariant probability measure $\mu$ on BCS
states with $N$ particles on average such that
\begin{equation}\label{eq:intro-dF}
  \langle\Psi|b^\#(g_1)\cdots b^\#(g_L)|\Psi\rangle
  =\int\omega\big(b^\#(g_1)\big)\cdots\omega\big(b^\#(g_L)\big)\,d\mu(\omega)+O\Big(\frac1N\Big),
\end{equation}
where each $b^\#$ is $b$ or $b^*$. Here $\omega(b(g))=N^{-1/2}\langle g|\alpha_\omega\rangle$, and $N|\omega(b(g))|^2$
is the number of pairs that the pair condensate of $\omega$ has in a normalized state $g$. We say that $\Psi$ has the
pair correlations of a mixture of BCS states. The error is at most $C_L\|g_1\|\cdots\|g_L\|/N$, with $C_L$ depending
only on $L$, not on the dimension of $\cH$. The rate $1/N$ is optimal, and a version holds in infinite dimension.

Conversely, every phase-invariant mixture occurs: if the BCS states are projected onto $N$ particles and mixed
with the same weights, the result has the pair correlations of the mixture, up to $O(1/N)$. So, to this accuracy,
states of $N$ fermions and such mixtures have the same pair correlations. Phase invariance is invariance under
$e^{\mathrm i\theta\cN}$, with $\cN$ the number operator, which multiplies pair amplitudes by a phase. The projected
states are the number-projected BCS states of nuclear physics \cite{Bayman60,DietrichMangPradal64}, and for even $N$
the antisymmetrized geminal powers of quantum chemistry, possibly times a Slater determinant
\cite{Coleman65,ColemanYukalov00}.

The approximation~\eqref{eq:intro-dF} is a de Finetti theorem. The bosonic quantum de Finetti theorem says that, for
fixed $k$ and $N\to\infty$, the $k$-particle density matrices of any state of $N$ bosons are approximately averages of
the projections onto $u\otimes\cdots\otimes u$ over one-particle states $u$. St{\o}rmer, and Hudson and Moody, proved it
for infinite symmetric states \cite{Stormer69,HudsonMoody76}. For $N$ bosons in finite dimension it was proved by
K\"onig and Renner \cite{KonigRenner05}, and with an error of order $1/N$ times the dimension by Christandl, K\"onig,
Mitchison and Renner \cite{CKMR07}. Lewin, Nam and Rougerie proved it in infinite dimension, without a rate
\cite{LewinNamRougerie14}. Pairs of fermions behave like bosons under exchange, but the bosonic theorem, with pair wave functions in the role
of $u$, fails if taken literally. Pair operators
do not obey the bosonic commutation relations, and copies of a pair wave function lose their normalization when
antisymmetrized.

What replaces the bosonic picture is the following. The normalized operators $b(g)$ commute up to $O(1/N)$, and BCS
states take the place of product states. The Pauli principle survives in them: each pair mode of a BCS state holds at
most one pair, so a condensate of many pairs must spread over many pair modes, whereas any number of bosons can occupy
a single mode. When $g$ is
spread over many orbitals, the expectation of $B(g)$ in a BCS state can be of order $\sqrt N$, while its fluctuations are at
most $\|g\|$, however many orbitals $g$ involves. After division by $\sqrt N$ the fluctuations are of order $N^{-1/2}$,
and this is why the errors do not depend on the number of orbitals.

The approximation~\eqref{eq:intro-dF} is weaker than the bosonic theorem in two ways. First, it sees only two-particle states that
hold a number of pairs of order $N$. A Slater determinant, in which every two-particle state holds at most one pair,
has no pair correlations at this scale. Second, it concerns correlation functions of normalized pair operators, not
reduced density matrices in trace norm. A version in trace norm cannot hold: $\gamma^{(2)}_\Psi/N$ has trace
$(N-1)/2$, while every average of the operators $|\alpha_\omega\rangle\langle\alpha_\omega|/N$ has trace at most
$\frac12$. Almost all of the two-particle density matrix lies below the scale of pair condensation.

We obtain the measure $\mu$ by duality from our second result, concerning eigenvectors of pair Hamiltonians. A pair
Hamiltonian $H$ is a hermitian, number-conserving polynomial in normalized pair operators, plus a one-body term of any
size, such as a kinetic energy. Compare an eigenvector of $H$ with a BCS state of maximal overlap. We show that this
BCS state has $N$ particles on average and that its energy equals the eigenvalue up to $O(1/N)$, even when the overlap
is exponentially small in $N$. For the largest eigenvalue this means that no state of $N$ fermions gives $H$ a larger
expectation than the best BCS state with $N$ particles on average, up to $O(1/N)$. The separation of convex sets turns
these bounds, one for each $H$, into the measure in \eqref{eq:intro-dF}.

For polynomials of degree two, Hastings and O'Donnell argued that Gaussian states nearly
maximize a weighted sum of a few squares of quadratic operators \cite[Appendix~B]{HastingsODonnell22}. Parekh proved the energy bound for the largest eigenvalue without a one-body term,
using a second-order bound at a maximizer of the overlap \cite[Lemmas~3.1 and~3.2]{Parekh26}. He also used duality
to approximate the quartic moments of every state on the Fock space by those of a mixture of Gaussian states of any
particle number, with an error of order one \cite[Proposition~3.3]{Parekh26}. Our method gives such bounds for
moments of every order. For states of $N$ particles it divides the pair operators by $\sqrt N$, and the bounds are
then independent of the dimension at every order, not only for quartic moments.

Pair Hamiltonians are special. The reduced BCS Hamiltonian, divided by $N$, is one, but a genuine two-body interaction is not, because
it acts on all pairs of particles rather than on a few pair wave functions. For pair Hamiltonians, generalized
Hartree--Fock theory is exact up to $O(1/N)$. Our result on eigenvectors bounds the ground state energy from below by
the lowest energy of a BCS state with $N$ particles on average, and projected BCS states give the matching upper bound.

The correlation functions in \eqref{eq:intro-dF} test the density matrix of $2k$ particles only on products of $k$
pairs. We also compare it on all vectors, that is, in operator norm. Its part of order $N^k$ still comes from a
mixture of BCS states, up to a relative error of order $N^{-1/2}$, and for $k\ge2$ this rate is optimal. As a
consequence, Yang's conjecture on the largest eigenvalue of the $K$-particle density matrix \cite{Yang63} holds to
leading order in $N$ for every $K$, unless almost all orbitals are filled.

Our results resemble Lieb's classical limit of quantum spin systems \cite{Lieb73}, since BCS states are the coherent
states of the spin representation of $\mathrm{Spin}(2M)$ on Fock space, with $M=\dim\cH$ \cite{Perelomov86,Oeckl15}.
A classical limit usually comes from a large quantum number, such as a large spin or many bosons in one mode, and the
coherent-state inequalities of Berezin and Lieb \cite{Berezin72,Lieb73} are the standard tool. Here there is no large
quantum number. Every fermion mode is a spin $\frac12$, and these inequalities lose a factor that grows with the number
of orbitals. Instead, many pairs occupy many orbitals together, and collective pair operators see them.

BCS states are more than a variational ansatz. At the scale of pair condensation, mixtures of BCS states describe the
pair correlations of every state of $N$ fermions, and single BCS states give the energies of all eigenvectors of pair
Hamiltonians. Below this scale the results say nothing, and the next step, a central limit theorem for the
fluctuations of the pair operators, is open.

\emph{Relation to the literature.} Quantum de Finetti theorems underlie the derivation of mean-field theories
\cite{FannesSpohnVerbeure80,RaggioWerner89,AmmariNier08,LewinNamRougerie14,Rougerie15}, and the dimension is their weak
point. The bound of Diaconis and Freedman for finite exchangeable sequences does not depend on the number of values
\cite{DiaconisFreedman80}, but the quantum versions depend on the dimension in trace norm
\cite{KonigRenner05,CKMR07,LewinNamRougerie15}, and on its logarithm in the norm of one-way LOCC measurements
\cite{BrandaoChristandlYard11,BrandaoHarrow17}. For fixed dimension they hold as operator inequalities, which give
bounds in every Schatten norm \cite{YeBerghDatta26}. Rougerie asked whether the dependence on the dimension can be
removed \cite[Remark~4.2(4)]{Rougerie15}. In trace norm it cannot \cite[Example~II.9 and Corollary~III.9]{CKMR07}, but in
Hilbert--Schmidt norm it was removed for bosons, with a bound of order $N^{-1/2}$ for two-particle density matrices
\cite{JeronimoWuXu26} and of order $N^{-1/4}$ for any fixed number of particles \cite{Miyamoto26}. Our bound~\eqref{eq:intro-dF} for the pair correlations of fermions does not
depend on the dimension either.

For fermions, the existing de Finetti theorems answer other questions. In the theorem of Fournais, Lewin and Solovej
for the semiclassical limit, the variables are phase-space densities, bounded by the Pauli principle
\cite{FournaisLewinSolovej18}. Others concern states that are symmetric under permutations of modes or of copies
\cite{CrismaleFidaleo12,KrausLewensteinCirac13,KrumnowZimborasEisert17,BurkatStudzinskiStrelchuk26,NegariSalek26,Negari26}, or, like
the theorem of Brand\~ao and Harrow \cite{BrandaoHarrow16}, need no symmetry \cite{KrumnowZimborasEisert24,Negari26}.

In the theory of pairing, special cases reduce to known results. A pair wave function spread evenly over a shell gives
a quasi-spin, which is covered by Lieb's classical limit of spin systems \cite{Lieb73}. For states that are symmetric
under permutations of the pair modes, the de Finetti theorem for spins applies \cite{Stormer69,CKMR07}. It describes, for instance, the equilibrium states of the strong-coupling
BCS model in the thermodynamic limit \cite{Thirring68,FannesSpohnVerbeure80}. For the reduced BCS Hamiltonian, the BCS solution is
asymptotically exact \cite{BZT61}. Replacing the collective pair operator by a suitable complex number gives its
energy per unit volume asymptotically, for the ground state \cite{Bogoliubov60} and for excited states
\cite{Petrina04}, and also its free energy per unit volume \cite{BogolyubovJr72}. For long-range Fermi lattice systems, Bru
and de Siqueira Pedra show that extreme equilibrium states are equilibrium states of effective local models
\cite{BruPedra13}. This is a form of the Bogoliubov approximation at the level of states, in infinite volume and
without rates. For a reduced BCS Hamiltonian with a rank-one interaction on an energy shell, Hainzl and Panza proved that the grand-canonical ground state energy
is the minimum of the BCS functional, up to an error that does not depend on the volume \cite{HainzlPanza26}. None of
these results describes the pair correlations of every $N$-fermion state at the scale of pair
condensation.

\emph{Organization.} Section~\ref{sec:results} states the results, explains the ideas of the proofs and lists open problems. Sections~\ref{sec:proof-eigen}
and~\ref{sec:proof-dF} prove the result on eigenvectors and the de Finetti theorem. Appendix~\ref{app:bcs} collects facts
about BCS states, Appendix~\ref{app:projected} contains the estimates for projected BCS states,
Appendix~\ref{app:optimal} the proof that the rate $1/N$ is optimal, and Appendix~\ref{app:opnorm} the proofs of the
results in operator norm.

\addtocontents{toc}{\protect\setcounter{tocdepth}{2}}
\section{Setting and results}\label{sec:results}
\subsection{Pair operators and BCS states}\label{sec:setting}

Let $\cH$ be a separable Hilbert space (the one-particle space) and let $\cF$ be the fermionic Fock space over $\cH$,
with vacuum $|0\rangle$, creation and annihilation operators $a^*(f)$, $a(f)$ and number operator $\cN$. For an
orthonormal basis $(e_i)$ of $\cH$ we write $a_i=a(e_i)$ and $n_i=a_i^*a_i$ for the annihilation and number operators
of $e_i$, respectively. The second quantization of a one-body operator $e$ is $\dG(e)=\sum_{ij}\langle e_i|e|e_j\rangle\,a_i^*a_j$.

\emph{Pair operators.} A \emph{pair wave function} is a vector $g\in\wedge^2\cH$. We write
$g=\sum_{i<j}G_{ij}\,e_i\wedge e_j$ with an antisymmetric coefficient matrix $G$, so that $\|g\|^2=\frac12\|G\|_2^2$,
where $\|G\|_2$ is the Hilbert--Schmidt norm. Every $g$ has the normal form $g=\sum_k\lambda_k\,f_k\wedge f_{\bar k}$
with orthonormal $f_k,f_{\bar k}$ and $\lambda_k>0$, the antisymmetric analogue of the singular value decomposition
\cite{Hua44,Yang62,Youla61}. We call the pairs of orbitals $(f_k,f_{\bar k})$
the \emph{pair modes} and the numbers $\lambda_k$ the \emph{paired singular values} of $g$.
The operator that annihilates a pair in the state $g$, and its normalized version, are
\[
  B(g)=\sum_{i<j}\overline{G_{ij}}\,a_ja_i,\qquad b(g)=N^{-1/2}B(g),
\]
where $N$ is the particle number under consideration. Then $B^*(g)|0\rangle=|g\rangle$, and the two-particle density
matrix $\gamma^{(2)}_\rho$ of a state $\rho$ on $\wedge^N\cH$ satisfies
$\langle g|\gamma^{(2)}_\rho|g\rangle=\Tr\rho\,B^*(g)B(g)$. A \emph{monomial} of degree $L$ is a product
$w=X_1\cdots X_L$ in which each factor $X_j$ is $b(g_j)$ or $b^*(g_j)$. We put $\nu(w)=\prod_j\|g_j\|$, and we call
$w$ \emph{number conserving} if it has as many factors $b$ as factors $b^*$.

\emph{BCS states.} A BCS state is the image of the vacuum under a Bogoliubov transformation
\cite{Bogoliubov58,Valatin58}, that is, a unitary on $\cF$ that maps creation and annihilation operators to linear
combinations of creation and annihilation operators. BCS states are also called pure quasi-free states, pure fermionic
Gaussian states or Hartree--Fock--Bogoliubov states, and Appendix~\ref{app:bcs} collects the facts about them that
we use. A state $\omega$ on $\cF$ with finitely many particles on average has a one-particle density matrix
$\gamma_\omega$ and a \emph{pair amplitude} $\alpha_\omega\in\wedge^2\cH$, defined by
\[
  \langle f|\gamma_\omega|h\rangle=\omega\big(a^*(h)a(f)\big),\qquad
  \langle g|\alpha_\omega\rangle=\omega\big(B(g)\big).
\]
All correlation functions of a BCS state $\omega$ follow from $\gamma_\omega$ and $\alpha_\omega$ by Wick's theorem. In particular,
its two-particle density matrix is $|\alpha_\omega\rangle\langle\alpha_\omega|$ plus an operator between $0$ and $1$, so if $\alpha_\omega\ne0$,
the two-particle state $\alpha_\omega/\|\alpha_\omega\|$ holds $\|\alpha_\omega\|^2$ pairs, up to one. These pairs form
the \emph{pair condensate} of $\omega$. The Slater
determinants are the BCS states with $\alpha_\omega=0$. Every BCS state has a definite parity: its Fock vector is an
eigenvector of $(-1)^{\cN}$. We write $\cG_N$ for the set of BCS states with $N$ particles on average and parity
$(-1)^N$. BCS states of the other parity have zero projection onto $\wedge^N\cH$. The set $\cG_N$ is invariant under
the phase transformations $e^{\mathrm i\theta\cN}$, which multiply $\alpha_\omega$ by a phase.

\emph{Projected BCS states.} For $\omega\in\cG_N$ with Fock vector $\Omega$, the projected BCS state is
$\Psi_\omega=P_N\Omega/\|P_N\Omega\|$, where $P_N$ is the projection onto $\wedge^N\cH$. For even $N$ these are, up
to normalization, the antisymmetrized geminal powers $B^*(g)^{N/2}|0\rangle$ of quantum chemistry \cite{Coleman65},
possibly times a Slater determinant, as Nakamura and Blatt observed for the BCS ansatz \cite{Nakamura59,Blatt60}.
Each projected state comes from a whole family of BCS states: all states proportional to $e^{t\cN}\Omega$, $t\in\R$,
have the projected state $\Psi_\omega$. In this family, the BCS state
with $N$ particles on average has the largest overlap with $\Psi_\omega$ (Appendix~\ref{app:B-sectors}). This is why we describe projected states by BCS states in $\cG_N$.

\emph{Example.} Let $N=2n$ and $g_{\rm Y}=m^{-1/2}\sum_{k\le m}e_k\wedge e_{\bar k}$, with $m\ge n$ pair modes and
$e_k\wedge e_{\bar k}=(e_k\otimes e_{\bar k}-e_{\bar k}\otimes e_k)/\sqrt2$. The state proportional to
$B^*(g_{\rm Y})^n|0\rangle$ is the normalized projection of $g_{\rm Y}\otimes\cdots\otimes g_{\rm Y}$ onto
$\wedge^N\cH$ \cite[Eq.~(5.9)]{Reuvers18}. Since $(a_k^*a_{\bar k}^*)^2=0$, it is the uniform superposition of all
ways to fill $n$ of the $m$ pair modes. Nevertheless $\langle B^*(g_{\rm Y})B(g_{\rm Y})\rangle=n(1-\frac{n-1}m)$, so
the state $g_{\rm Y}$ holds all but a fraction $\frac{n-1}m$ of the $n$ pairs. It is the projection $\Psi_\omega$ of
the BCS state $\omega$ with Fock vector proportional to $\prod_k(\sqrt{m-n}+\sqrt n\,a_k^*a_{\bar k}^*)|0\rangle$, whose
pair condensate consists of $\|\alpha_\omega\|^2=n(1-\frac nm)$ pairs in the state $g_{\rm Y}$. If the pair modes span
$\cH$, this is Yang's state \cite{Yang62}.

\subsection{The de Finetti theorem}\label{sec:dF}

\begin{theorem}[De Finetti theorem for fermion pairs]\label{thm:dF}
Let $N\le\dim\cH$, let $b(g)=N^{-1/2}B(g)$, and let $\cG_N$ be the set of BCS states with $N$ particles on average and
parity $(-1)^N$. There are explicit constants $C_L$ and $C'_L$, depending only on $L$
(see Section~\ref{sec:proof-dF}), such that the following statements hold.
\begin{enumerate}[label=(\roman*)]
\item If $\dim\cH<\infty$, then for every state $\rho$ on $\wedge^N\cH$ there is a phase-invariant probability measure
  $\mu$ on $\cG_N$ such that for all $L$, all $g_1,\dots,g_L\in\wedge^2\cH$ and every choice of each $b^\#$ as $b$ or
  $b^*$
  \begin{equation}\label{eq:dF}
    \Big|\Tr\rho\,b^\#(g_1)\cdots b^\#(g_L)-\int\prod_{j=1}^L\omega\big(b^\#(g_j)\big)\,d\mu(\omega)\Big|
    \le\frac{C_L}N\prod_{j=1}^L\|g_j\| .
  \end{equation}
  Here $\omega(X)$ is the expectation of $X$ in $\omega$. The measure also reproduces the one-particle density matrix:
  $\int\gamma_\omega\,d\mu(\omega)=\gamma_\rho$.
\item Conversely, if $\dim\cH<\infty$ and $\mu$ is a phase-invariant probability measure on $\cG_N$, then the mixture
  $\rho_\mu=\int|\Psi_\omega\rangle\langle\Psi_\omega|\,d\mu(\omega)$ of projected BCS states satisfies \eqref{eq:dF},
  for all $L$, $g_j$ and $b^\#$, with $C'_L$ in place of $C_L$. Without phase invariance, this holds for all
  number-conserving monomials.
\item If $\dim\cH=\infty$, then (i) holds, except for the statement on $\gamma_\rho$, with $\mu$ a phase-invariant
  probability measure on the set $\cA_N$ of pair amplitudes of quasi-free states with at most $N$ particles on average
  (Lemma~\ref{lem:AN}), and $\omega(b(g))$ replaced by $N^{-1/2}\langle g|\alpha\rangle$.
\end{enumerate}
\end{theorem}

Only the pair amplitude of $\omega$ enters \eqref{eq:dF}, since $\omega(b(g))=N^{-1/2}\langle g|\alpha_\omega\rangle$.
The \emph{pair value} of a monomial $w$ at $\alpha\in\wedge^2\cH$ is the number $w(\alpha)$ obtained by replacing each
factor $b(g)$ by $N^{-1/2}\langle g|\alpha\rangle$ and each factor $b^*(g)$ by its complex conjugate. Then
\eqref{eq:dF} reads $|\Tr\rho\,w-\int w(\alpha_\omega)\,d\mu(\omega)|\le C_L\nu(w)/N$, where $\nu(w)=\prod_j\|g_j\|$.
We call a measure as in (i) a \emph{de Finetti measure} of $\rho$. The constants are explicit but not optimized, since the proofs aim for simplicity. They can very likely be
improved, and the proofs give constants that decrease as $N$ grows (Section~\ref{sec:proof-dF}).

BCS states do not have a fixed particle number, but projected BCS states do. By (ii), a single projected BCS state $\Psi_\omega$ has the
pair correlations of the states $e^{\mathrm i\theta\cN}\omega$, averaged over $\theta$. For bosons, the product state $u^{\otimes N}$ plays this role:
it is the projection of a coherent state onto $N$ particles, and it determines $u$ only up to a phase. Together, (i)
and (ii) say that if $\dim\cH<\infty$, every state on $\wedge^N\cH$ has the pair correlations of a mixture of
projected BCS states, up to $(C_L+C'_L)\nu(w)/N$.

\begin{remark}[Optimality]\label{rem:optimal}
The rate $1/N$ cannot be improved, in (i) or in (ii). For even $N$, the state of the example in Section~\ref{sec:setting} with $m=2N$, a Dicke state
\cite{Dicke54}, has $\langle b^*(g_{\rm Y})b(g_{\rm Y})\rangle$ larger than the pair value
$|\omega(b(g_{\rm Y}))|^2$ of every $\omega\in\cG_N$ by at least $1/(4N)$, and it is itself a projected BCS state.
The proof is in Appendix~\ref{app:optimal}.
\end{remark}

\begin{remark}[The two-particle density matrix]\label{rem:gamma2}
The norm of a hermitian operator is the largest modulus of its diagonal matrix elements in unit vectors. So
Theorem~\ref{thm:dF}(i), applied to $b^*(g)b(g)$ for all $g$ at once, gives
\[
  \Big\|\frac{\gamma^{(2)}_\rho}N-\int\frac{|\alpha_\omega\rangle\langle\alpha_\omega|}N\,d\mu(\omega)\Big\|\le\frac{C_2}N=\frac2N
\]
in operator norm. The eigenvalues of order $N$ that Yang's bound allows therefore come, up to an error of at most $2$,
from a mixture of the operators $|\alpha_\omega\rangle\langle\alpha_\omega|$. This says nothing about the part of $\gamma^{(2)}_\rho$ of order one.

Together with Theorem~\ref{thm:dF}(ii), the bound gives the $N$-representability problem \cite{Coleman63} a simple
answer at this scale: if $\dim\cH<\infty$, then up to $O(1/N)$ in operator norm the set of all $\gamma^{(2)}_\rho/N$ is
the closed convex hull of the operators $|\alpha_\omega\rangle\langle\alpha_\omega|/N$, $\omega\in\cG_N$. It is also
the closed convex hull of the two-particle density matrices of projected BCS states, divided by $N$. For even $N$ these
states are, up to limits, the antisymmetrized geminal powers \cite{Coleman65}, which Coleman showed to give extreme
points of the set of two-particle density matrices \cite{Coleman63,Coleman72}. That set has further extreme points
\cite{Erdahl72}, but at the scale of pair condensation they add nothing. For bosons the de Finetti theorem gives the
analogous answer \cite{CKMR07,Rougerie15}. The full problem is computationally hard (QMA-complete)
\cite{LiuChristandlVerstraete07}.
\end{remark}

\begin{remark}[Hard-core bosons]\label{rem:hardcore}
Let $\cH$ be spanned by pair modes $(e_j,e_{\bar j})_{j\le m}$. If each pair mode is empty or doubly occupied, the
pairs are hard-core bosons on $m$ sites, with annihilation operators $B_j=a_{\bar j}a_j$ \cite{Anderson58}, and the
BCS states $\prod_j(u_j+v_jB_j^*)|0\rangle$ are their product states. For $g=\sum_j\xi_j\,e_j\wedge e_{\bar j}$,
Theorem~\ref{thm:dF}(i) therefore describes the collective correlations of every state of $n=N/2$ hard-core bosons
by a mixture of product states, with error $O(1/n)$ uniformly in $m$. The measure can be taken on product states with
at most $n$ bosons on average, since the bound $AA^*\le\gamma-\gamma^2$ in the proof of Lemma~\ref{lem:AN} and the
concavity of $x(1-x)$ give $|\langle e_j\wedge e_{\bar j}|\alpha_\omega\rangle|^2\le q_j(1-q_j)$ for
$q_j=\frac12(\gamma_{jj}+\gamma_{\bar j\bar j})$, and $\sum_jq_j\le n$. Hard-core bosons on $m$ sites are equivalent to a spin-$\frac12$ system on the same sites \cite{MatsubaraMatsuda56},
and the de Finetti theorem for such systems needs symmetry under permutations of the sites
\cite{Stormer69,CKMR07}. Here no symmetry is needed. The rate is optimal if $m\ge2n$, because the Dicke state of
Appendix~\ref{app:optimal} on $N$ of the sites is a state of hard-core bosons.
\end{remark}

\subsection{Eigenvectors and BCS states}\label{sec:eigen}

We now turn to Hamiltonians. Fix finitely many pair wave functions $g_i$. For a polynomial $H=\sum_wc_w\,w$ in the
operators $b(g_i)$, $b^*(g_i)$ we write $\|c\|_1=\sum_w|c_w|$, $H_N$ for the restriction of $H$ to $\wedge^N\cH$ and
$H(\alpha)=\sum_wc_w\,w(\alpha)$ for its pair value. The polynomial is number conserving if all its monomials are. It
is hermitian if $c_{w^*}=\overline{c_w}$ for every $w$, where $w^*$ is the adjoint monomial (then $H(\alpha)$ is real).

\needspace{5\baselineskip}
\begin{theorem}[Eigenvectors and BCS states]\label{thm:eigen}
Let $N\le\dim\cH<\infty$. Let $H=\sum_wc_w\,w$ be a hermitian, number-conserving polynomial of degree at most $2k$ in
the operators $b(g_i)$, $b^*(g_i)$, with $\|g_i\|\le1$, and let $T_0=\dG(e)$ be a one-body term, with $e$ hermitian on
$\cH$.
Let $\psi\in\wedge^N\cH$ be an eigenvector of $H+T_0$ with eigenvalue $\lambda$, and let $\varphi$ be any BCS state
that maximizes $|\langle\varphi|\psi\rangle|$ among all BCS states of parity $(-1)^N$, of any mean particle number.
Then $\varphi$ has $N$ particles on average, and
\[
  \big|\lambda-\langle\varphi|(H+T_0)\varphi\rangle\big|\le\frac{C_{\le2k}}N\,\|c\|_1 ,
\]
where $C_{\le2k}$ depends only on $k$ (see Section~\ref{sec:s4-expansion}). The bound holds however small the overlap is.
\end{theorem}

We call $H+T_0$, with $H$ and $T_0$ as in Theorem~\ref{thm:eigen}, a \emph{pair Hamiltonian}. The one-body term $T_0$
can be a kinetic energy of any size. An example is the reduced BCS Hamiltonian with a positive semidefinite coupling
matrix $W$, which is $N$ times a pair Hamiltonian with $\|c\|_1=\Tr W$. Theorem~\ref{thm:eigen} holds for every
eigenvector, not only the ground state. That every eigenvalue is, up to $O(1/N)$, the energy of some BCS state would
already follow from the cases of the lowest and the highest eigenvalue, because $\cG_N$ is connected and the energies
of its states fill an interval.\footnote{In the normal form \eqref{eq:bcs-normal}, move the occupations $s_k$ to $0$
or $1$ at fixed $\sum_ks_k$, and then rotate the Slater determinant.} The content of the theorem is the link with the
eigenvector: the BCS state can be taken to be one of maximal overlap with it.

For the lowest eigenvalue, Theorem~\ref{thm:eigen} shows that the generalized Hartree--Fock energy over $\cG_N$
\cite{BachLiebSolovej94} is a lower bound for $\lambda_{\min}$, up to $O(1/N)$. The upper bound is not automatic,
because BCS states do not have a fixed particle number. Projecting a BCS state onto $\wedge^N\cH$ changes its
one-particle density matrix by an amount of order one in trace norm (Lemma~\ref{lem:shift}), and this matters because $T_0$ may be large.
For a minimizer of the pair energy $H(\alpha_\omega)+\Tr e\gamma_\omega$, in which $\omega(H)$ is replaced by its
pair value, this change costs only $O(1/N)$ in energy (Section~\ref{sec:s5-ghf}).

\needspace{5\baselineskip}
\begin{maincorollary}[Generalized Hartree--Fock theory for pair Hamiltonians]\label{cor:ghf}
Let $N\le\dim\cH<\infty$, and let $H$, $\|c\|_1$ and $T_0$ be as in Theorem~\ref{thm:eigen}. Then the lowest eigenvalue of
$H+T_0$ on $\wedge^N\cH$ is the lowest energy of a BCS state with $N$ particles on average, up to $O(1/N)$:
\[
  \Big|\lambda_{\min}\big((H+T_0)|_{\wedge^N\cH}\big)-\min_{\omega\in\cG_N}\omega(H+T_0)\Big|
  \le\frac{C_{\rm HF}}N\,\|c\|_1 ,
\]
where $C_{\rm HF}$ depends only on $k$ (see Section~\ref{sec:s5-ghf}).
\end{maincorollary}

Without a one-body term, Corollary~\ref{cor:ghf} has a convex version, with the minimum over $\cG_N$ replaced by a
minimum of the pair value over the set $\cA_N$ of Theorem~\ref{thm:dF}(iii). This is the set of pair amplitudes,
defined by the same formula, of all quasi-free states, pure or mixed, with at most $N$ particles on average. It is
convex, and Lemma~\ref{lem:AN} describes it explicitly by the paired singular values. A pair amplitude does not
determine a one-particle density matrix, which is why $H$ has no one-body term here.

\needspace{5\baselineskip}
\begin{mainproposition}[BCS variational principle]\label{prop:variational}
Let $H$ be a pair Hamiltonian without one-body term, with $\|c\|_1$ as in Theorem~\ref{thm:eigen}, and let
$H_N=H|_{\wedge^N\cH}$. If $N$ is even
and $\dim\cH\ge2N$, then the lowest eigenvalue of $H_N$ is the minimum of the pair value $H(\alpha)$ over $\cA_N$, up
to $O(1/N)$:
\[
  \Big|\lambda_{\min}(H_N)-\min_{\alpha\in\cA_N}H(\alpha)\Big|\le\frac{C''_{\le2k}}N\,\|c\|_1 ,
\]
where $C''_{\le2k}$ depends only on $k$ (see Section~\ref{sec:s5-variational}). The lower bound
$\lambda_{\min}(H_N)\ge\min_{\alpha\in\cA_N}H(\alpha)-C_{\le2k}\|c\|_1/N$ holds for every $N\le\dim\cH$.
\end{mainproposition}

Proposition~\ref{prop:variational} reduces the ground-state energy to a classical minimization. The pair value
$H(\alpha)$ depends on $\alpha$ only through the numbers $z_i=N^{-1/2}\langle g_i|\alpha\rangle$, one for each $g_i$,
and as $\alpha$ ranges over $\cA_N$ these fill a convex set. Up to $O(1/N)$, the lowest eigenvalue of $H_N$ is
therefore the minimum of a polynomial in the $z_i$ and their conjugates over this set, a problem whose size depends
neither on $N$ nor on the dimension of $\cH$. For $H=-b^*(g)b(g)$ it is the BCS problem without kinetic energy, which
Lemma~\ref{lem:AN} reduces to a minimization in one variable. Remark~\ref{rem:s5-odd} treats odd $N$ and
$\dim\cH<2N$.

For states rather than energies, Theorem~\ref{thm:dF} and Corollary~\ref{cor:ghf} together locate the de Finetti
measures of approximate ground states, which give most of their weight to BCS states of nearly minimal pair energy.
The proof is in Section~\ref{sec:s5-ghf}.

\begin{maincorollary}[Approximate ground states]\label{cor:condensation}
Let $N\le\dim\cH<\infty$, let $H$, $\|c\|_1$ and $T_0=\dG(e)$ be as in Theorem~\ref{thm:eigen}, and let $E_{\rm pair}$
be the minimum of the pair energy $H(\alpha_\omega)+\Tr e\gamma_\omega$ over $\omega\in\cG_N$. Let $\rho$ be a state on
$\wedge^N\cH$ with $\Tr\rho(H+T_0)\le\lambda_{\min}\big((H+T_0)|_{\wedge^N\cH}\big)+\delta$, and let $\mu$ be a de
Finetti measure of $\rho$. Then the excess pair energy, which is nonnegative on $\cG_N$, satisfies
\[
  \int\big(H(\alpha_\omega)+\Tr e\gamma_\omega-E_{\rm pair}\big)\,d\mu(\omega)\le\delta+\frac{C_{\rm HF}}N\,\|c\|_1 .
\]
In particular, for every $t>0$, $\mu$ gives weight at most $\big(\delta+C_{\rm HF}\|c\|_1/N\big)/t$ to the BCS states
whose pair energy exceeds $E_{\rm pair}+t$.
\end{maincorollary}

\begin{remark}[Particles and holes]\label{rem:holes}
If $M=\dim\cH$ is finite and $N(1-N/M)\ge1$, Theorem~\ref{thm:dF}(i) and (ii) and Theorem~\ref{thm:eigen} hold with
$N(1-N/M)$ in place of $N$, in the normalization of $b(g)$ and in the errors. Their error estimates use $N$ only in this
normalization and in the bound $\|\alpha_\omega\|^2\le N/2$ on $\cG_N$ (Lemma~\ref{lem:s4-pair} and the proof of
Proposition~\ref{prop:projected}), which improves to $\frac12N(1-N/M)$ because
$\|\alpha_\omega\|^2=\frac12\Tr(\gamma_\omega-\gamma_\omega^2)$ by \eqref{eq:bcs-alpha} and $\Tr\gamma_\omega^2\ge N^2/M$.
This is the scale of Yang's bound (Theorem~\ref{thm:yang}), symmetric under exchanging particles and holes and close
to the number of holes for a nearly full band.
\end{remark}

\subsection{One-body operators and states without a fixed particle number}\label{sec:onebody}

Theorem~\ref{thm:dF} reproduces the one-particle density matrix, but it says nothing about joint correlations of pair
operators and one-body operators. Its proof covers them: Theorem~\ref{thm:dF}(i) holds, with constants $\tilde C_L$ in
place of $C_L$, also when some of the factors in \eqref{eq:dF} are normalized one-body operators
(Section~\ref{sec:s5-onebody}). These are $N^{-1}\dG(e)$, with the operator norm
$\|e\|_\op$ in place of $\|g_j\|$, or $N^{-1/2}\dG(e)$, with the Hilbert--Schmidt norm $\|e\|_2$. The two
normalizations differ by the factor $N^{1/2}$, so the second gives the better bound when $\|e\|_2<N^{1/2}\|e\|_\op$, for
instance for the number of particles in fewer than $N$ orbitals.

The particle number enters the proof of Theorem~\ref{thm:dF}(i) in one place: the BCS state of maximal overlap has
$N$ particles on average. For pair operators, and for one-body operators measured in Hilbert--Schmidt norm, this is
needed only to bound the expectations. If $\dim\cH=M<\infty$, every BCS state has at most $M$ particles on average, so for
these operators the proof applies to every state on $\cF$, with $M$ in place of $N$.

\needspace{16\baselineskip}
\begin{mainproposition}[Fock space]\label{prop:fock}
Let $M=\dim\cH<\infty$. Consider monomials $w=X_1\cdots X_L$ whose factors are $M^{-1/2}B(g)$, $M^{-1/2}B^*(g)$ or
$M^{-1/2}\dG(e)$, and let $\nu(w)$ be the product of the norms $\|g\|$ and $\|e\|_2$ of the factors.
\begin{enumerate}[label=(\roman*)]
\item For every state $\rho$ on $\cF$ there is a probability measure $\mu$ on the set of BCS states such that
  \[
    \Big|\Tr\rho\,w-\int\prod_{j=1}^L\omega(X_j)\,d\mu(\omega)\Big|\le\frac{\tilde C_L\,\nu(w)}M
  \]
  for every $L$ and every such monomial $w$, with $\tilde C_L$ as in Section~\ref{sec:s5-onebody}. Moreover
  $\int\gamma_\omega\,d\mu(\omega)=\gamma_\rho$ and
  $\int\alpha_\omega\,d\mu(\omega)=\alpha_\rho$. If
  $\rho$ has a definite parity, $\mu$ can be chosen on the BCS states of that parity, and if $\rho$ is invariant
  under a compact group of unitaries on $\cH$, acting on $\cF$ by second quantization, $\mu$ can be chosen invariant
  under it.
\item Let $H'=T_0+\sum_wc_w\,w$ be hermitian, with $T_0$ a hermitian operator that is quadratic in the creation and
  annihilation operators, and finitely many monomials $w$ as above, of degrees $L_w$. If $\psi$ is an eigenvector of
  $H'$ with eigenvalue $\lambda$ and definite parity, and $\varphi$ is a BCS state of the same parity with maximal
  overlap with $\psi$, then $|\lambda-\langle\varphi|H'\varphi\rangle|\le M^{-1}\sum_w|c_w|\,\tilde C_{L_w}\nu(w)$.
\end{enumerate}
\end{mainproposition}

No converse is needed, since a mixture of BCS states is a state on $\cF$. For $L=2$, part (i) is a bound of the
kind proved for all quartic moments in \cite[Proposition~3.3]{Parekh26}, there with a smaller constant, and (ii)
gives a bound of the kind in \cite[Lemma~3.2]{Parekh26} for every eigenvector and every degree. For example, for
$B^*(g_{\rm Y})B(g_{\rm Y})$ with pair modes spanning $\cH$, BCS states reach the largest eigenvalue up to a relative
error $O(1/M)$, while Slater determinants reach only a fraction $O(1/M)$ of it \cite{BGKT19}. Fixing the particle
number replaces $M$ by $N$, and for monomials of degree $L\ge3$ this is what makes Theorem~\ref{thm:dF} independent of
the dimension.

A symmetry of the state passes to the measure: if $\rho$ on $\wedge^N\cH$ is invariant under a compact group of
unitaries on $\cH$, acting by $U^{\otimes N}$, then the measure in Theorem~\ref{thm:dF}(i) can be chosen invariant
under it (Section~\ref{sec:s5-onebody}). As with the phase, it need not pass to the BCS states in the mixture. For fermions with spin
$\frac12$, for instance, the measure of a state that is invariant under spin rotations, such as a state of total spin
zero, can be chosen invariant, but the pairing need not be spin-singlet. By Theorem~\ref{thm:dF}(ii), the average over
all spin rotations of a projected BCS state with triplet pairing is an invariant state with the pair correlations of
triplet pair condensates in all directions.

\subsection{Density matrices of $2k$ particles and Yang's conjecture}\label{sec:opnorm}

Theorem~\ref{thm:dF} tests the $2k$-particle density matrix only on products of $k$ pairs, the vectors
$B^*(g_1)\cdots B^*(g_k)|0\rangle$. Most vectors of $2k$ particles are not of this form: four particles can, for
instance, be bound in a quartet. We now test it on all vectors, that is, in operator norm.

We normalize the $j$-particle density matrix $\gamma^{(j)}_\rho$ to have trace $\binom Nj$. For $\alpha\in\wedge^2\cH$
let $p_\alpha=B^*(\alpha)^k|0\rangle/k!$, so that $\|p_\alpha\|\le\|\alpha\|^k/\sqrt{k!}$, and let
$p_\omega=p_{\alpha_\omega}$. By Wick's theorem, $|p_\omega\rangle\langle p_\omega|$ is the $2k$-particle density
matrix of $\omega\in\cG_N$ up to terms of order $N^{k-1}$, so the next theorem compares $\gamma^{(2k)}_\rho$ with a
mixture of density matrices of BCS states.

\needspace{13\baselineskip}
\begin{theorem}[Pair condensates in operator norm]\label{thm:opnorm}
For every $k\ge1$ there is a constant $C^{\rm op}_k$, depending only on $k$, with the following properties.
\begin{enumerate}[label=(\roman*)]
\item Let $N\le\dim\cH<\infty$ and let $\rho$ be a state on $\wedge^N\cH$. The measure $\mu$ in
  Theorem~\ref{thm:dF}(i) can be chosen such that, in addition, for all $k\ge1$ at once,
  \begin{equation}\label{eq:opnorm}
    \Big\|\frac{\gamma^{(2k)}_\rho}{N^k}-\int\frac{|p_\omega\rangle\langle p_\omega|}{N^k}\,d\mu(\omega)\Big\|\le C^{\rm op}_kN^{-1/2}
  \end{equation}
  in operator norm. The same holds if $\dim\cH=\infty$, with the measure of Theorem~\ref{thm:dF}(iii) and $p_\alpha$ in
  place of $p_\omega$.
\item For $k\ge2$ the rate $N^{-1/2}$ cannot be improved: for every even $N\ge8k$ there are $\cH$ and a state $\rho$
  on $\wedge^N\cH$ such that the left side of \eqref{eq:opnorm}, with $p_\alpha$ in place of $p_\omega$, is at least
  $c^{\rm op}_kN^{-1/2}$ for every probability measure on the pair amplitudes $\alpha$ with $\|\alpha\|^2\le N/2$, where
  $c^{\rm op}_k>0$ depends only on $k$.
\end{enumerate}
\end{theorem}

The proofs of this theorem and the next are in Appendix~\ref{app:opnorm}. For $k=1$, Remark~\ref{rem:gamma2} gives
the better rate $1/N$. For $k\ge2$ the example behind (ii) combines a pair
condensate with a fraction $1/(2k)$ of the particles bound in quartets, each spread over many sets of four orbitals.
The quartets are invisible in the pair correlations, but the $2k$-particle density matrix has a matrix element of
order $N^{k-1/2}$ between $k$ condensed pairs and one quartet with $k-2$ pairs, which no mixture of BCS states
produces. For bosons the rate $N^{-1/2}$ in Hilbert--Schmidt norm cannot be improved either
\cite[Theorems~1.9 and~B.6]{JeronimoWuXu26}.

The theorem describes only the part of $\gamma^{(2k)}_\rho$ of order $N^k$. The integral in \eqref{eq:opnorm} has
trace at most $(N/2)^k/k!$, while $\gamma^{(2k)}_\rho$ has trace $\binom N{2k}$, so almost all of the trace sits in
correlations below the scale of pair condensation.

The largest eigenvalue of the $K$-particle density matrix of $N$ fermions is at most of order $N^{\lfloor K/2\rfloor}$.
Yang conjectured this in \cite{Yang62} and proved it in \cite{Yang63}, with an argument of Bell for odd $K$
\cite{Bell62}. Coleman gave another proof \cite[Theorem~6.3]{Coleman63}, following an unpublished report of Sasaki.
In \cite{Yang63} Yang also conjectured which states have the largest eigenvalue. For even $K$ he proposed the state
that is optimal for $K=2$, Yang's state of Section~\ref{sec:setting}, and for odd $K$ the same
kind of state with one pair mode filled \cite[Eqs.~(8)--(12)]{Yang63}. To leading order in $N$ the conjecture is true for every $K$, if $N/\dim\cH$ stays away from $1$. The upper bound is
a corollary of the de Finetti theorem in operator norm, Theorem~\ref{thm:opnorm}(i). For $K=2k$, the density matrix
$\gamma^{(2k)}_\rho$ is, up to $O(N^{k-1/2})$, a mixture of the operators $|p_\omega\rangle\langle p_\omega|$, and
each of them has norm at most the leading-order eigenvalue of Yang's state. Bell's argument reduces odd $K$ to this
case.

\begin{theorem}[Yang's conjecture to leading order]\label{thm:yang}
For $K\ge2$ let $k=\lfloor K/2\rfloor$. There is a constant $C^{\rm Y}_K$, depending only on $K$, such that for all
$N\le M=\dim\cH\le\infty$ and all states $\rho$ on $\wedge^N\cH$
\[
  \lambda_{\max}\big(\gamma^{(K)}_\rho\big)\le\frac1{k!}\Big(\frac N2\Big(1-\frac NM\Big)\Big)^k+C^{\rm Y}_KN^{k-1/2},
\]
with $N/M=0$ if $M=\infty$. For all $N\le M<\infty$, Yang's states $\rho$ (Appendix~\ref{app:yang}) have $\lambda_{\max}(\gamma^{(K)}_\rho)$ at
least the first term on the right minus $C^{\rm Y}_KN^{k-1}$.
\end{theorem}

When $N/\dim\cH$ stays away from $1$, the errors are of relative order $N^{-1/2}$. The leading constant was known
for $K=2$ \cite{Yang62,Yang63,Coleman63,Sasaki65,VanVreumingenSchoutens23} and, as far as we know, is new for $K\ge3$:
the proofs of Coleman, and of Yang for $K=3$ and $K=4$, give leading constants larger by the factor $(K-1)!!$ for even
$K$ and $K!!$ for odd $K$.

For $K\ge3$ the exact conjecture, at finite $N$ and $\dim\cH$, remains open. Luo obtained partial results
\cite{Luo14}. For states of hard-core bosons (Remark~\ref{rem:hardcore}), Yang's bound for $K=2$ is the bound
of \cite{TennieVedralSchilling17}, and Visconti proved the conjecture for even $K$ \cite{ViscontiPC}. The Hilbert--Schmidt norm of $\gamma^{(K)}_\rho$ is at most of order $N^{K/2}$, as
Christiansen proved for $K=2$ \cite{Christiansen24} and Visconti for every $K$ \cite{Visconti26}. Christiansen also
sharpened Yang's bound for $K=2$ in terms of the paired singular values of the eigenvector \cite{Christiansen25}.

Finally, we correct two statements in our earlier work. Conjecture~3.6 of \cite{CarlenLiebReuvers16}, stated there as
open, is the theorem of \cite{Yang63}, with Bell's argument \cite{Bell62} for odd $K$ (see also
\cite[Theorem~6.3]{Coleman63}). The values of Yang's states in \cite[Corollary~3.7]{CarlenLiebReuvers16} and
\cite[Conjecture~5.6]{Reuvers18} were already given by Yang \cite[Eqs.~(8)--(12)]{Yang63}.

\subsection{Ideas of the proofs}\label{sec:ideas}

The proofs make precise the mechanism described in the introduction. By the Pauli principle, a condensate of many
pairs spreads over many pair modes, and in a BCS state the pair operator $B(g)$ can have an expectation of order
$\sqrt N$, while its fluctuations are of order one, however many orbitals $g$ involves. We expand around a BCS state
$\varphi$ with at most $N$ particles on average, and write $\varphi$ also for its Fock vector. After division by
$\sqrt N$, the expectation $\varphi(b(g))$ is at most $\|g\|/\sqrt2$ in modulus, and the fluctuation
$b(g)-\varphi(b(g))$ is small, $\|(b(g)-\varphi(b(g)))\varphi\|\le\|g\|N^{-1/2}$ (Lemma~\ref{lem:s4-pair}). So a
monomial applied to $\varphi$ is its pair value times $\varphi$, plus terms with $n\ge1$ fluctuations, of order
$N^{-n/2}$, whatever the dimension of $\cH$. For the rate $1/N$ in Theorems~\ref{thm:dF} and~\ref{thm:eigen}, the terms
with one fluctuation must contribute less than their size suggests.

\emph{Eigenvectors.} For Theorem~\ref{thm:eigen} (Section~\ref{sec:proof-eigen}), let $\varphi$ be a BCS state of
maximal overlap with the eigenvector $\psi$. Since $\lambda\langle\varphi|\psi\rangle=\langle(H+T_0)\varphi|\psi\rangle$,
we must show that the terms with fluctuations in $(H+T_0)\varphi$ have small overlap with $\psi$, compared with
$\langle\varphi|\psi\rangle$. Let $X$ be a pair operator or $T_0$, with fluctuation $\hat X=X-\varphi(X)$. The vectors
$e^{t\hat X}\varphi$, $t\in\C$, are multiples of BCS states, so the overlap of $\psi$ with them, divided by their norm, is largest at $t=0$.
Its first derivative there vanishes, which means that $\psi$ is orthogonal to $\hat X\varphi$. So the terms with one
fluctuation vanish, and $T_0$ contributes only its expectation, whatever its size. For $n\ge2$ fluctuations
$\hat X_1,\dots,\hat X_n$ of pair operators, the overlap of $\psi$ with $\hat X_1\cdots\hat X_n\varphi$ is a Taylor coefficient of
$f(t)=\langle\psi|\Phi_t\rangle$, where $\Phi_t=e^{t_1\hat X_1}\cdots e^{t_n\hat X_n}\varphi$. Since $\Phi_t/\|\Phi_t\|$ is a
BCS state, maximality gives $|f(t)|\le\langle\varphi|\psi\rangle\|\Phi_t\|$. For $n\ge3$ we use Cauchy's estimate for
Taylor coefficients with $|t_l|$ of order $N^{1/2}$, where $\|\Phi_t\|$ is still bounded but $\Phi_t$ is far from
$\varphi$. This gives a constant times $\langle\varphi|\psi\rangle N^{-n/2}$, and it uses that the maximum is global.
For $n=2$ the second-order condition at the maximum gives the same bound, so for polynomials of degree two a local
maximum is enough. All bounds are proportional to $\langle\varphi|\psi\rangle$, so its size does not matter.
Maximal overlap was proposed for Slater determinants by Laforgue (see \cite{PaldusCizekKeating73}) and Brenig
\cite{Brenig57}, and for BCS states by Kobe \cite{Kobe65}. Paldus, \v{C}\'{\i}\v{z}ek and Keating derived the
second-order condition for Slater determinants \cite{PaldusCizekKeating73}.
These conditions were recently used for eigenvalue bounds, for bosonic product states
\cite{JeronimoWuXu26,GayJeronimoLiuLeighWuXu26} and for fermionic Gaussian states \cite{Parekh26}
(Section~\ref{sec:s4-thouless}).

\emph{Duality.} Theorem~\ref{thm:dF}(i) follows from Theorem~\ref{thm:eigen} by duality
(Section~\ref{sec:s5-duality}). For the largest eigenvalue, Theorem~\ref{thm:eigen} implies that, up to $O(1/N)$, no
state on $\wedge^N\cH$ gives a pair Hamiltonian $H+\dG(e)$ a larger expectation than the largest pair energy
$H(\alpha_\omega)+\Tr e\gamma_\omega$, $\omega\in\cG_N$, because the energy of a BCS state is its pair energy up to
$O(1/N)$. Take finitely many monomials. Their expectations in a state, together with the entries of its one-particle density
matrix, form a point in a finite-dimensional space. The corresponding averages over all probability measures on
$\cG_N$ form a compact convex set. If the point were farther from this set than the errors in \eqref{eq:dF} allow, a
hyperplane would separate them. The coefficients of the hyperplane define a pair Hamiltonian, and its expectation in
the state would exceed the bound. So some measure reproduces the expectations of these monomials within the errors.
Even if $\dim\cH<\infty$ there are infinitely many monomials, of all degrees and with all pair wave functions. But
the probability measures on $\cG_N$ form a compact set, so one measure serves them all
(Lemma~\ref{lem:s5-duality}). If $\dim\cH=\infty$, the same argument applies to measures on the set $\cA_N$ of pair
amplitudes, which is weakly compact, without the one-particle density matrix. The same duality is used in \cite{JeronimoWuXu26,Parekh26}.

\emph{Projected BCS states.} Theorem~\ref{thm:dF}(ii) and the upper bounds in Corollary~\ref{cor:ghf} and
Proposition~\ref{prop:variational} use projected BCS states $\Psi_\omega$. We expand around $\omega$ itself, but
$\omega$ need not have maximal overlap with $\Psi_\omega$, so maximality is not available. Its role is played by the
law of the number of pairs in $\omega$, a sum of independent Bernoulli variables, one for each pair mode. The
overlaps of $\Psi_\omega$ with fluctuations applied to the Fock vector of $\omega$ are, up to simple factors, finite
differences of this law, and its Fourier transform shows that the law is smooth on the scale of its width. This gives
bounds like those from maximality, except that the terms with one fluctuation no longer vanish. They are small if the
pair condensate is large, because the law is then wide, and otherwise because the pair values of the other factors
are small. So the errors are again of order $1/N$ (Section~\ref{sec:s5-projected} and Appendix~\ref{app:projected}). Bayman first evaluated
number-projected BCS states through an integral of this kind, by the saddle-point method \cite{Bayman60}.

\emph{Operator norm.} A Slater determinant of $2k$ orbitals is a product of $k$ pairs,
$B^*(g_1)\cdots B^*(g_k)|0\rangle$, so every vector of $2k$ particles is a combination of such products, with different pair wave functions in
each product. But the coefficients can be large. If the $g_i$ are unit vectors, the moduli of the coefficients of a normalized
superposition of $m$ quartets on disjoint orbitals add up to order $\sqrt m$, and the error in
Theorem~\ref{thm:eigen} grows with the square of this sum. For Theorem~\ref{thm:opnorm} we split the vector into a
part whose coefficients add up to at most $\sqrt N$, which the expansion still handles, and a
part with small overlap with every product, on which the density matrix is one order in $N$ below Yang's bound
(Appendix~\ref{app:opnorm}). We prove this last bound by normal ordering and induction on $k$, and in
Theorem~\ref{thm:yang} it gives only the error terms. Up to these errors, Theorem~\ref{thm:opnorm} bounds the largest
eigenvalue of $\gamma^{(2k)}_\rho$ by the largest value of $\|p_\omega\|^2$, where $p_\omega$ is the vector of $k$ condensed pairs
(Section~\ref{sec:opnorm}). Two elementary estimates then give the leading term: $\|p_\omega\|^2\le\|\alpha_\omega\|^{2k}/k!$,
from $\|B(g)\|^2\le\frac n2\|g\|^2$ on $\wedge^n\cH$ (Lemma~\ref{lem:bcs-pairops}), and
$\|\alpha_\omega\|^2\le\frac N2(1-\frac NM)$ for $\omega\in\cG_N$ (Remark~\ref{rem:holes}).

\subsection{Open problems}\label{sec:open}

\emph{1. Dynamics.} Let $H$ be a pair Hamiltonian without one-body term. Its pair value $H(\alpha)$ generates a flow
on the BCS states, the time-dependent BCS equations without kinetic energy. Are the pair correlations of
$e^{-\mathrm itNH}\rho\,e^{\mathrm itNH}$ given, up to an error that tends to zero as $N\to\infty$, by the image of a
de Finetti measure of $\rho$ under this flow (an Egorov theorem for pairs)? Effective dynamics of this kind has been
derived in other fermionic settings
\cite{BruPedra21a,BruPedra21b,BenedikterPortaSchlein14,MarcantoniPortaSabin25}.

\emph{2. Positive temperature.} Is the canonical free energy of a pair Hamiltonian given, to leading order, by the
minimum of the BCS free-energy functional? For the reduced BCS model \cite{BogolyubovJr72,DuffieldPule88} and for long-range Fermi lattice systems
\cite{BruPedra13}, the pressure is known in the thermodynamic limit. Theorem~\ref{thm:dF} cannot answer the question,
because the entropy is not a function of the pair correlations. The usual tool, the Berezin--Lieb inequalities
\cite{Berezin72,Lieb73,Simon80}, loses a factor of order $\dim\cH$ for general pair Hamiltonians (Section~\ref{sec:intro}).

\emph{3. Fluctuations.} Theorem~\ref{thm:dF} is a law of large numbers for the variables
$N^{-1/2}\langle g|\alpha_\omega\rangle$, with $\omega$ distributed according to a de Finetti measure. Is there a central limit theorem for the fluctuations $B(g)-\langle g|\alpha_\omega\rangle$, which are of order
one? For the equilibrium states of the strong-coupling BCS model, they are known to be Gaussian in the thermodynamic
limit \cite{GoderisVets89,GoderisVerbeureVets91}.

\emph{4. Two-body interactions.} For a genuine two-body potential, which acts on all pairs, a derivation of the BCS
functional from the many-body problem without heuristic steps is a well-known open problem
\cite[Appendix~A]{HainzlHamzaSeiringerSolovej08}, \cite{HainzlSeiringer16}. Our results do not reach it, because the
energy of such a potential depends on the part of the two-particle density matrix of order one, which
Theorem~\ref{thm:dF} does not describe at all (Remark~\ref{rem:gamma2}).

\addtocontents{toc}{\protect\setcounter{tocdepth}{1}}%
\section{Proof of Theorem~\ref*{thm:eigen}: maximal overlap}\label{sec:proof-eigen}

Throughout this section $\dim\cH=M<\infty$ and $a_p=a(e_p)$ for an orthonormal basis $(e_p)$ of $\cH$. A
\emph{quadratic operator} is an operator on $\cF$ of the form
$X=\sum_{pq}h_{pq}a_p^*a_q+\frac12\sum_{pq}(h'_{pq}a_p^*a_q^*+h''_{pq}a_qa_p)+\text{const}$ with complex matrices
$h,h',h''$. Pair operators, $\dG(e)$ and $\cN$ are quadratic. We use $\varphi$ both for a BCS state and for its Fock
vector, and write $\varphi(X)=\langle\varphi|X\varphi\rangle$.

Let $\psi$ be the normalized eigenvector of Theorem~\ref{thm:eigen}, and $\varphi$ a BCS state of parity $(-1)^N$ of
maximal overlap with $\psi$. We choose the phase of $\varphi$ so that $\eta=\langle\varphi|\psi\rangle>0$ and write
$\psi=\eta\varphi+\chi$ with $\chi\perp\varphi$. Since $H+T_0$ is hermitian,
\begin{equation}\label{eq:s4-basic}
  \lambda\eta=\langle\psi|(H+T_0)\varphi\rangle=\eta\,\langle\varphi|(H+T_0)\varphi\rangle+\langle\chi|(H+T_0)\varphi\rangle ,
\end{equation}
and we must show that $\langle\chi|(H+T_0)\varphi\rangle$ is of order $\eta/N$. The overlap $\eta$ may be exponentially
small in $N$, so every estimate has to be proportional to $\eta$.

The proof makes the outline in Section~\ref{sec:ideas} precise, in three steps. First, we write
$\varphi=\mathcal U|0\rangle$ with a Bogoliubov transformation $\mathcal U$, so that $\varphi$ is the vacuum of the
quasiparticle operators $d_p=\mathcal Ua_p\mathcal U^*$ (Section~\ref{sec:s4-quasi}). A quadratic operator $X$ is also
quadratic in the $d_p$, so $X\varphi$ is its expectation $\varphi(X)$ times $\varphi$ plus a vector with two
quasiparticles, of norm at most $\|g\|N^{-1/2}$ if $X=b(g)$ (Lemma~\ref{lem:s4-pair}). Second, maximality bounds the
overlaps of $\chi$ with products of fluctuations $X-\varphi(X)$ applied to $\varphi$ (Lemma~\ref{lem:s4-thouless}).
Third, we expand each monomial around the expectations of its factors (Proposition~\ref{prop:s4-expansion}). The error
bounds depend only on $\|g\|$, $N$, $\eta$ and the degrees of the monomials, not on $M$.

\subsection{Quasiparticles and fluctuations}\label{sec:s4-quasi}

Let $\varphi$ be a BCS state of either parity, and let $d_1,\dots,d_M$ be its quasiparticle operators
(Appendix~\ref{app:bcs}). Then $d_p\varphi=0$, the $d_p$ satisfy the canonical anticommutation relations,
$a=ud+vd^*$ with $\|u\|_\op,\|v\|_\op\le1$, and the vectors $\prod_{p\in J}d_p^*\varphi$, $J\subset\{1,\dots,M\}$, form
an orthonormal basis of $\cF$. A vector has $i$ quasiparticles, or at most $i$, if it is a combination of basis vectors
with $|J|=i$, or with $|J|\le i$. The operators $Y_P=\frac12\sum_{pq}P_{pq}d_p^*d_q^*$, with $P$ antisymmetric, create
pairs of quasiparticles. We use two facts.
\begin{enumerate}[label=(C\arabic*)]
\item $\|Y_P\varphi\|^2=\frac12\|P\|_2^2$, and the vectors $Y_P\varphi$ are exactly the vectors with two quasiparticles.
\item If $X_1,\dots,X_n$ are quadratic operators, then $e^{X_1}\cdots e^{X_n}\varphi$ is a nonzero multiple of a BCS
  state of the parity of $\varphi$ (Lemma~\ref{lem:bcs-complex}(ii)).
\end{enumerate}

Normal ordering in the $d_p$ decomposes every quadratic operator uniquely as
\begin{equation}\label{eq:s4-decomposition}
  X=\varphi(X)+X^++X^0+X^-,
\end{equation}
where $X^+=Y_P$, $X^0=\sum_{pq}Q_{pq}\,d_p^*d_q$ and $X^-=\frac12\sum_{pq}R_{pq}\,d_qd_p$ with $P,R$ antisymmetric, and
$X^0\varphi=X^-\varphi=0$. The three parts change the number of quasiparticles by $+2$, $0$ and $-2$. The
\emph{fluctuation} of $X$ is $\hat X=X-\varphi(X)=X^++X^0+X^-$, and $\hat X\varphi=X^+\varphi$ has two quasiparticles.
We put
\[
  s_\varphi(X)=\max\big(\|X^+\varphi\|,\|(X^-)^*\varphi\|\big),\qquad o_\varphi(X)=\|Q\|_\op .
\]
The first number measures how strongly $X$ creates or annihilates quasiparticle pairs, and for hermitian $X$,
$s_\varphi(X)^2=\Var_\varphi(X)$. The second measures how strongly $X$ moves quasiparticles that are already there.

For a pair operator $B(g)$, both numbers are at most $\|g\|$ in every BCS state, however many orbitals $g$ involves,
because a Bogoliubov transformation does not increase Hilbert--Schmidt norms. Its expectation can be larger, but by
the Pauli principle it is at most of order $\sqrt N$ if the state has at most $N$ particles on average. So for
$b(g)=N^{-1/2}B(g)$ the fluctuations are of order $N^{-1/2}$ and the expectation is bounded.

\begin{lemma}[Pair operators at a BCS state]\label{lem:s4-pair}
Let $\varphi$ be a BCS state, $g\in\wedge^2\cH$, and $X=b(g)$ or $X=b^*(g)$. Then $s_\varphi(X),o_\varphi(X)\le\|g\|N^{-1/2}$.
If $\varphi$ has at most $N$ particles on average, then $|\varphi(X)|\le\|g\|/\sqrt2$.
\end{lemma}

\begin{proof}
Inserting $a=ud+vd^*$ into $B(g)=\frac12\sum_{ij}\overline{G_{ij}}a_ja_i$ and normal ordering gives
\eqref{eq:s4-decomposition} with
\[
  P=-v^T\overline Gv,\qquad Q=-v^T\overline Gu,\qquad R=u^T\overline Gu .
\]
Since $\|u\|_\op,\|v\|_\op\le1$, the Hilbert--Schmidt norms of $P$ and $R$ are at most $\|G\|_2=\sqrt2\|g\|$, and
$\|Q\|_\op\le\|G\|_\op\le\|g\|$. By (C1), $\|B(g)^+\varphi\|=2^{-1/2}\|P\|_2\le\|g\|$, and likewise
$\|(B(g)^-)^*\varphi\|=2^{-1/2}\|R\|_2\le\|g\|$. For $B^*(g)$, $P$, $Q$ and $R$ become $\bar R$, $Q^*$ and $\bar P$,
with the same bounds. Dividing by $\sqrt N$ gives the first claim. Finally
$|\varphi(B(g))|=|\langle g|\alpha_\varphi\rangle|\le\|g\|\sqrt{N/2}$ by \eqref{eq:bcs-alpha}, which gives the second
claim.
\end{proof}

Products of fluctuations are controlled by counting quasiparticles. Each fluctuation adds at most two, and
its size on a vector depends on how many there are.

\begin{lemma}[Fluctuations]\label{lem:s4-sector}
Let $\varphi$ be a BCS state and $X$ a quadratic operator with $s_\varphi(X),o_\varphi(X)\le\eps$. If $\xi$ has at most
$i$ quasiparticles, then $\hat X\xi$ has at most $i+2$, and $\|\hat X\xi\|\le\frac32(i+1)\,\eps\,\|\xi\|$. Hence, if
$s_\varphi(X_l),o_\varphi(X_l)\le\eps_l$ for $l=1,\dots,n$, then
\begin{equation}\label{eq:s4-sector}
  \|\hat X_1\cdots\hat X_n\varphi\|\le\big(\tfrac32\big)^n(2n-1)!!\,\prod_{l=1}^n\eps_l .
\end{equation}
\end{lemma}

\begin{proof}
We bound the three parts of $\hat X$ separately and add. First let $\xi$ have exactly $k$ quasiparticles. The unitary
$\mathcal U$ with $d_p=\mathcal Ua_p\,\mathcal U^*$ and $\varphi=\mathcal U|0\rangle$ (Appendix~\ref{app:bcs}) maps
$\wedge^k\cH$ onto the vectors with $k$ quasiparticles. The part $X^-$ is $\mathcal U B(r)\,\mathcal U^*$ for the
$r\in\wedge^2\cH$ with coefficient matrix $\bar R$, and $\|r\|=2^{-1/2}\|R\|_2=\|(X^-)^*\varphi\|\le\eps$ by (C1). So
Lemma~\ref{lem:bcs-pairops} gives $\|X^-\xi\|\le\sqrt{k/2}\,\eps\|\xi\|$. Likewise $X^+=\mathcal U B^*(y)\,\mathcal U^*$
for the $y$ with coefficient matrix $P$, where $\|y\|=\|X^+\varphi\|\le\eps$, so
$\|X^+\xi\|\le\sqrt{(k+2)/2}\,\eps\|\xi\|$. Finally $X^0=\mathcal U\dG(Q)\,\mathcal U^*$, so
$\|X^0\xi\|\le k\|Q\|_\op\|\xi\|\le k\eps\|\xi\|$. Now let $\xi$ have at most $i$ quasiparticles. Each part maps the
components of $\xi$ with different numbers of quasiparticles to orthogonal vectors, and the bounds increase with $k$, so
they hold for $\xi$ with $k$ replaced by $i$. The three bounds add up to at most $\frac32(i+1)\eps\|\xi\|$, since by
concavity of the square root and $\sqrt{2x}\le\frac x2+1$,
\[
  i+\sqrt{\tfrac{i+2}2}+\sqrt{\tfrac i2}\le i+\sqrt{2(i+1)}\le\tfrac32(i+1).
\]
For \eqref{eq:s4-sector} we apply the factors to $\varphi$ one at a time, starting with $\hat X_n$. After $n-l$ of them
the vector has at most $2(n-l)$ quasiparticles, so applying $\hat X_l$ multiplies its norm by at most
$\frac32(2n-2l+1)\eps_l$. As $l$ runs from $n$ to $1$, the numbers $2n-2l+1$ run through $1,3,\dots,2n-1$, so the product of these bounds is the
right side of \eqref{eq:s4-sector}.
\end{proof}

\subsection{Cauchy estimates}\label{sec:s4-thouless}

Let $\psi$ be a unit vector of definite parity, and let $\varphi$ maximize the overlap
with $\psi$ among all BCS states of that parity. We choose its phase so that $\eta=\langle\varphi|\psi\rangle>0$, and put
$\chi=\psi-\eta\varphi$. For quadratic operators $X_1,\dots,X_n$ and $t\in\C^n$ let
\[
  \Phi_t=e^{t_1\hat X_1}\cdots e^{t_n\hat X_n}\varphi .
\]
By (C2), every $\Phi_t$ is a nonzero multiple of a BCS state of that parity. So maximality gives
\begin{equation}\label{eq:s4-max}
  |\langle\psi|\Phi_t\rangle|\le\eta\,\|\Phi_t\|\qquad\text{for all }t\in\C^n ,
\end{equation}
and this one inequality is all we use. For $n=1$ and $X_1=Y_P$ the curve $t\mapsto\Phi_t$ is a complex Thouless orbit
\cite{Thouless60}. The states $\Phi_t/\|\Phi_t\|$ need not lie in $\cG_N$, but they lie in the set over which $\varphi$
is maximal. This is why Theorem~\ref{thm:eigen} maximizes over BCS states of any mean particle number.

We need the overlap $\langle\chi|\hat X_1\cdots\hat X_n\varphi\rangle$, which is the coefficient of $t_1\cdots t_n$ in the entire
function $\langle\chi|\Phi_t\rangle$. For $n\le2$, we use \eqref{eq:s4-max} only near $t=0$, where a local maximum would
suffice. For $n\ge3$ we use Cauchy's estimate on a torus with $|t_l|$ of order $1/(n\eps_l)$, where
$s_\varphi(X_l),o_\varphi(X_l)\le\eps_l$. There, $\Phi_t$ is not close to $\varphi$, so the maximum has to be global.

\needspace{5\baselineskip}
\begin{lemma}[Cauchy estimates]\label{lem:s4-thouless}
Let $\psi$, $\varphi$, $\eta$ and $\chi$ be as above, and let $X,X_1,\dots,X_n$ be quadratic operators.
\begin{enumerate}[label=(\roman*)]
\item $\langle\chi|\varphi\rangle=0$ and $\langle\chi|\hat X\varphi\rangle=0$. So $\chi$ has no component with two
  quasiparticles.
\item $|\langle\chi|\hat X_1\hat X_2\varphi\rangle|\le\eta\,\|\hat X_1\varphi\|\,\|\hat X_2\varphi\|$.
\item If $s_\varphi(X_l),o_\varphi(X_l)\le\eps_l$ for $l=1,\dots,n$, then
  \[
    |\langle\chi|\hat X_1\cdots\hat X_n\varphi\rangle|\le\eta\,\theta_n\prod_{l=1}^n\eps_l,
  \]
  with $\theta_1=0$, $\theta_2=1$ and $\theta_n=2\,(\frac32)^n(2n+1)^{n+1/2}$ for $n\ge3$.
\item If $Z$ is a hermitian quadratic operator and $Z\psi=\lambda_Z\psi$, then $\varphi(Z)=\lambda_Z$. In particular, if
  $\psi\in\wedge^N\cH$, then $\varphi\in\cG_N$.
\end{enumerate}
\end{lemma}

A maximizer exists by compactness (Lemma~\ref{lem:bcs-complex}(i)), and $\eta>0$ because the Slater determinants
of a given parity span the vectors of that parity.

\begin{proof}
(i) and (ii). First, $\langle\chi|\varphi\rangle=\eta-\eta=0$. Let $n=2$. To second order,
\[
  \Phi_t=\varphi+v_t+S_t\varphi+O(|t|^3),\qquad v_t=(t_1\hat X_1+t_2\hat X_2)\varphi,
\]
with $S_t=\frac12t_1^2\hat X_1^2+t_1t_2\hat X_1\hat X_2+\frac12t_2^2\hat X_2^2$.
The vector $v_t$ has two quasiparticles, so it is orthogonal to $\varphi$. With $f_t=\langle\varphi|S_t\varphi\rangle$
we get
\[
  \|\Phi_t\|^2=1+\|v_t\|^2+2\Re f_t+O(|t|^3),\qquad
  \langle\psi|\Phi_t\rangle=\eta+\langle\chi|v_t\rangle+\eta f_t+\langle\chi|S_t\varphi\rangle+O(|t|^3).
\]
We insert this into the square of \eqref{eq:s4-max}. The terms of first order give
$2\eta\Re\langle\chi|v_t\rangle\le O(|t|^2)$. Since $v_t$ is linear in $t$, choosing the phase of $t$ and letting
$|t|\to0$ gives $\langle\chi|v_t\rangle=0$. By (C1) the vectors $\hat X\varphi=X^+\varphi$, as $X$ ranges over the
quadratic operators, are all the vectors with two quasiparticles, so this is (i). To second order the terms with
$f_t$ now cancel, and
\[
  2\eta\,\Re\langle\chi|S_t\varphi\rangle\le\eta^2\|v_t\|^2+O(|t|^3).
\]
Both sides are homogeneous of degree two in $t$, so the remainder can be dropped. Replacing $t$ by $e^{\mathrm
i\vartheta}t$ then gives
\begin{equation}\label{eq:s4-second}
  |\langle\chi|S_t\varphi\rangle|\le\tfrac\eta2\,\|v_t\|^2\qquad\text{for all }t\in\C^2 .
\end{equation}
Finally, $\langle\chi|\hat X_1\hat X_2\varphi\rangle$ is the coefficient of $t_1t_2$ in the quadratic form
$\langle\chi|S_t\varphi\rangle$, so it is half the difference of its values at $t=(r,1/r)$ and $t=(r,-1/r)$, for
every $r>0$. By \eqref{eq:s4-second} and the parallelogram identity,
\[
  |\langle\chi|\hat X_1\hat X_2\varphi\rangle|\le\tfrac\eta2\big(r^2\|\hat X_1\varphi\|^2+r^{-2}\|\hat X_2\varphi\|^2\big),
\]
and taking the infimum over $r>0$ gives (ii).

(iii) For $n=1$ and $n=2$ this is (i) and (ii), since $\|\hat X_l\varphi\|=\|X_l^+\varphi\|\le\eps_l$. Let $n\ge3$.
We may assume $\eps_l>0$ for all $l$, since otherwise
$\hat X_l=0$ by Lemma~\ref{lem:s4-sector}. Let $G(t)=\langle\chi|\Phi_t\rangle$. Expanding the exponentials,
\[
  G(t)=\sum_{k_1,\dots,k_n\ge0}\frac{t_1^{k_1}\cdots t_n^{k_n}}{k_1!\cdots k_n!}\,
  \langle\chi|\hat X_1^{k_1}\cdots\hat X_n^{k_n}\varphi\rangle ,
\]
so the coefficient of $t_1t_2\cdots t_n$ is the overlap in (iii). By \eqref{eq:s4-max},
\[
  |G(t)|\le|\langle\psi|\Phi_t\rangle|+\eta\,|\langle\varphi|\Phi_t\rangle|\le2\eta\,\|\Phi_t\| .
\]
To bound $\|\Phi_t\|$, we expand the exponentials, apply \eqref{eq:s4-sector} to each term and sum with the multinomial
formula. With $z=\sum_l\eps_l|t_l|$,
\[
  \|\Phi_t\|\le\sum_{m\ge0}\frac{(2m-1)!!}{m!}\Big(\frac{3z}2\Big)^m=\sum_{m\ge0}\binom{2m}m\Big(\frac{3z}4\Big)^m
  =(1-3z)^{-1/2}\qquad\text{if }z<\tfrac13 ,
\]
since $(2m-1)!!/m!=\binom{2m}m2^{-m}$, and the second sum is the binomial series of $(1-3z)^{-1/2}$. On the torus
$|t_l|=x/(3n\eps_l)$, $0<x<1$, we have $z=x/3$, and Cauchy's estimate in each variable gives
\[
  |\langle\chi|\hat X_1\cdots\hat X_n\varphi\rangle|\le2\eta\,(1-x)^{-1/2}\Big(\frac{3n}x\Big)^n\prod_{l=1}^n\eps_l .
\]
The best choice is $x=2n/(2n+1)$. Then $(1-x)^{-1/2}=(2n+1)^{1/2}$ and $3n/x=\frac32(2n+1)$, which gives $\theta_n$.

(iv) By (i), and since $Z$ is hermitian,
\[
  0=\langle\chi|(Z-\varphi(Z))\varphi\rangle=\langle(Z-\varphi(Z))(\psi-\eta\varphi)|\varphi\rangle=(\lambda_Z-\varphi(Z))\,\eta .
\]
For $\psi\in\wedge^N\cH$ take $Z=\cN$.
\end{proof}

\emph{Prior work.} In the language of coherent states \cite{Perelomov86}, parts (i) and (ii) are the first- and
second-order conditions for a maximum of the Husimi function $\Phi\mapsto|\langle\Phi|\psi\rangle|^2/\|\Phi\|^2$ along
the vectors $\Phi_t$. For product states, the maximal overlap defines the geometric measure of entanglement
\cite{WeiGoldbart03}. Laforgue (see \cite{PaldusCizekKeating73}) and Brenig \cite{Brenig57} proposed the Slater
determinant of maximal overlap. Its orbitals are the Brueckner orbitals, characterized by the Brillouin--Brueckner
condition \cite{Lowdin62,KutzelniggSmith64}. Paldus, \v{C}\'{\i}\v{z}ek and Keating derived the second-order condition
\cite{PaldusCizekKeating73}, and part (ii) is its analogue. Kobe proposed the BCS state of maximal overlap and extended
the Brillouin--Brueckner condition to it, which gives part (i) \cite{Kobe65}. For fermionic Gaussian states, part (ii)
was proved for $X_1=X_2$ hermitian \cite[Lemma~3.1]{Parekh26}, and with part (i) this case implies the general one by
polarization. For bosonic product states, the analogues of (i) and (ii) give a de Finetti theorem in trace norm
\cite{JeronimoWuXu26}, and maximality has been used at all orders in \cite[Theorem~9]{GayJeronimoLiuLeighWuXu26}. Part
(iii) is the analogue for BCS states.

\emph{Degree two.} For Hamiltonians of degree two, parts (i) and (ii) of Lemma~\ref{lem:s4-thouless} suffice. Let
$H=\sum_iX_i^2$ with hermitian quadratic $X_i$. By part (i), $\langle\chi|T_0\varphi\rangle=0$ and
$\langle\chi|X_i^2\varphi\rangle=\langle\chi|\hat X_i^2\varphi\rangle$. Part (ii) with $X_1=X_2=X_i$ and
\eqref{eq:s4-basic} then give $|\lambda-\langle\varphi|(H+T_0)\varphi\rangle|\le\sum_i\Var_\varphi(X_i)$, which is of
order $1/N$ if each $X_i$ is a hermitian combination of $b(g)$ and $b(g)^*$ (Lemma~\ref{lem:s4-pair}). For the largest
eigenvalue and $T_0=0$, this bound appears in the proofs of \cite[Lemma~3.2 and Corollary~3.4]{Parekh26}.

\subsection{The maximal-overlap expansion and the proof of Theorem~\ref*{thm:eigen}}\label{sec:s4-expansion}

In the third step, we expand each monomial around the expectations of its factors in $\varphi$. This is bookkeeping,
except for one point. Terms with fewer than two fluctuations do not contribute, so the error is quadratic in the
fluctuations. We state the expansion for general quadratic operators, because Section~\ref{sec:proof-dF} and
Appendix~\ref{app:opnorm} apply it to other sets $\Sigma$. A set $\Sigma$ of quadratic operators is
\emph{$(\beta,\eps)$-bounded} at a BCS state $\varphi$ if $|\varphi(X)|\le\beta$ and
$s_\varphi(X),o_\varphi(X)\le\eps$ for all $X\in\Sigma$. Let $\theta_n$ be as in Lemma~\ref{lem:s4-thouless}, put
$\kappa_1=0$, $\kappa_2=1$ and $\kappa_n=(\frac32)^n(2n-1)!!$ for $n\ge3$, and let
\[
  \sigma_n=\theta_n+\kappa_n,\qquad E_L(\beta,\eps)=\sum_{n=2}^L\binom Ln\beta^{L-n}\eps^n\sigma_n .
\]
The constants $\theta_n$ bound overlaps with $\chi$ (Lemma~\ref{lem:s4-thouless}(iii)), and the $\kappa_n$ bound
expectations of products of fluctuations in a BCS state (\eqref{eq:s4-mean} below).

For $n\ge3$ the constants $\theta_n$, and hence $\sigma_n$, are large, because the Cauchy estimate of
Lemma~\ref{lem:s4-thouless}(iii) uses a small torus. In the proof of Theorem~\ref{thm:eigen}, $\eps=N^{-1/2}$, so
they come with a factor $N^{-n/2}$ and the leading constant for large $N$ comes from $n=2$. We have not tried to
improve these constants.

\needspace{9\baselineskip}
\begin{proposition}[Maximal-overlap expansion]\label{prop:s4-expansion}
Let $\Sigma$ be a finite set of quadratic operators, $T_0$ hermitian quadratic, and $H'=T_0+\sum_wc_w\,w$ hermitian on
$\cF$, where $w=X_1\cdots X_{L_w}$ runs over finitely many products of elements of $\Sigma$.
\begin{enumerate}[label=(\roman*)]
\item Let $\psi$ be a unit eigenvector of $H'$ with eigenvalue $\lambda$ and definite parity, and $\varphi,\eta$ as in
  Lemma~\ref{lem:s4-thouless}. If $\Sigma$ is $(\beta,\eps)$-bounded at $\varphi$, then both
  $|\lambda-\langle\varphi|H'\varphi\rangle|$ and $\big|\lambda-\varphi(T_0)-\sum_wc_w\prod_l\varphi(X_l)\big|$ are at
  most $\sum_w|c_w|\,E_{L_w}(\beta,\eps)$.
\item If $\Sigma$ is $(\beta,\eps)$-bounded at a BCS state $\varphi$ of either parity, then
  $\big|\langle\varphi|H'\varphi\rangle-\varphi(T_0)-\sum_wc_w\prod_{l}\varphi(X_l)\big|\le\sum_w|c_w|\,E_{L_w}(\beta,\eps)$.
\end{enumerate}
\end{proposition}

\begin{proof}
Let $\Sigma$ be $(\beta,\eps)$-bounded at a BCS state $\varphi$. Writing each factor of $w=X_1\cdots X_{L_w}$ as
its expectation plus its fluctuation, $X_l=\varphi(X_l)+\hat X_l$, we get
\[
  w=\sum_{I\subset\{1,\dots,L_w\}}\Big(\prod_{l\notin I}\varphi(X_l)\Big)\hat X_I,
\]
where $\hat X_I$ is the ordered product of the $\hat X_l$ with $l\in I$. We apply this to $\varphi$ and sort the
terms by the number $n=|I|$ of fluctuations. The term without fluctuations is $\prod_l\varphi(X_l)\,\varphi$. There
are $\binom{L_w}n$ sets of size $n$, and their coefficients are at most $\beta^{L_w-n}$ in modulus. We prove (ii)
first, since the second bound in (i) uses it.

(ii) We take the expectation in $\varphi$. We need the expectations of products of fluctuations, and for use in
Appendix~\ref{app:opnorm} we bound them with a separate size for each factor. If
$s_\varphi(X_l),o_\varphi(X_l)\le\eps_l$ for $l=1,\dots,n$, then
\begin{equation}\label{eq:s4-mean}
  |\langle\varphi|\hat X_1\cdots\hat X_n\varphi\rangle|\le\kappa_n\prod_{l=1}^n\eps_l .
\end{equation}
For $n=1$ the expectation is zero. For $n=2$ it is $\langle(X_1^-)^*\varphi|X_2^+\varphi\rangle$, which is at most
$\eps_1\eps_2$ in modulus. For $n\ge3$ it is at most the norm of $\hat X_1\cdots\hat X_n\varphi$, which
\eqref{eq:s4-sector} bounds. With $\eps_l=\eps$, summing over $I$ gives
\begin{equation}\label{eq:s4-classical}
  \Big|\langle\varphi|w\varphi\rangle-\prod_l\varphi(X_l)\Big|\le\sum_{n=2}^{L_w}\binom{L_w}{n}\beta^{L_w-n}\eps^n\kappa_n.
\end{equation}

(i) As in \eqref{eq:s4-basic}, $\lambda-\langle\varphi|H'\varphi\rangle=\langle\chi|H'\varphi\rangle/\eta$. The term $T_0$
costs nothing, because $T_0\varphi=\varphi(T_0)\varphi+T_0^+\varphi$ and $\chi$ is orthogonal to both vectors by
Lemma~\ref{lem:s4-thouless}(i). In $\langle\chi|w\varphi\rangle$ the term without fluctuations gives zero for the same
reason, and Lemma~\ref{lem:s4-thouless}(iii) bounds the others. Summing over $I$,
\[
  |\langle\chi|w\varphi\rangle|\le\eta\sum_{n=2}^{L_w}\binom{L_w}n\beta^{L_w-n}\eps^n\,\theta_n,
\]
which proves the first bound. Adding \eqref{eq:s4-classical} gives the second.
\end{proof}

\begin{proof}[Proof of Theorem~\ref{thm:eigen}]
The operator $H+T_0$ on $\cF$ is hermitian and commutes with $\cN$, so $\psi$ is an eigenvector of it with parity
$(-1)^N$, and $\varphi\in\cG_N$ by Lemma~\ref{lem:s4-thouless}(iv). Let $\Sigma$ consist of the $b(g_i)$ and
$b^*(g_i)$. By Lemma~\ref{lem:s4-pair} it is $(2^{-1/2},N^{-1/2})$-bounded at $\varphi$, and
$E_L(2^{-1/2},N^{-1/2})=K_L(N)/N$, where
\[
  K_L(N):=\sum_{n=2}^{L}\binom Ln2^{-\frac{L-n}2}\,\sigma_n\,N^{1-\frac n2},\qquad C_L:=K_L(1).
\]
For example, $C_2=\sigma_2=2$. Since $n\ge2$, $K_L(N)$ decreases in $N$. So $K_L(N)/N\le C_L/N\le C_{\le2k}/N$ for $L\le2k$, where
$C_{\le2k}=\max_{L\le2k}C_L$, and Proposition~\ref{prop:s4-expansion}(i) gives
$|\lambda-\langle\varphi|(H+T_0)\varphi\rangle|\le C_{\le2k}\|c\|_1/N$.
\end{proof}

Since $\prod_l\varphi(X_l)=w(\alpha_\varphi)$, the second bound in Proposition~\ref{prop:s4-expansion}(i) compares
$\lambda$ with the pair value. In the setting of Theorem~\ref{thm:eigen} it gives
$|\lambda-\varphi(T_0)-H(\alpha_\varphi)|\le C_{\le2k}\|c\|_1/N$. Part (ii), with $T_0=0$ and $\Sigma$ as in that
proof, gives the following lemma, used in the proof of Corollary~\ref{cor:ghf}.

\begin{lemma}[Energy of a BCS state]\label{cor:s4-bcs-energy}
Let $H$ be as in Theorem~\ref{thm:eigen} and $\omega$ a BCS state, of either parity, with at most $N$ particles on
average and Fock vector $\Omega$. Then $|\langle\Omega|H\Omega\rangle-H(\alpha_\omega)|\le C_{\le2k}\|c\|_1/N$.
\end{lemma}

\section{Proof of Theorem~\ref*{thm:dF}, Corollary~\ref*{cor:ghf} and Proposition~\ref*{prop:variational}}\label{sec:proof-dF}

As outlined in Section~\ref{sec:ideas}, part (i) of Theorem~\ref{thm:dF} follows from Theorem~\ref{thm:eigen} by
convex duality, and part (ii) by integrating an estimate for projected BCS states (Proposition~\ref{prop:projected}).
Corollary~\ref{cor:ghf} and Proposition~\ref{prop:variational} take the lower bound from Theorem~\ref{thm:eigen} and
the upper bound from projected BCS states.

The constants $K_L(N)$ are defined in Section~\ref{sec:s4-expansion}, and $K'_j(N)$ in the proof of
Proposition~\ref{prop:projected} (Appendix~\ref{app:projected}). They decrease in $N$, so every bound below with
$K_L(N)$ or $K'_j(N)$ also holds with $C_L=K_L(1)$ or $C'_{2j}=K'_j(1)$. We put $C'_{\le2k}=\max_{j\le k}C'_{2j}$.
For odd $L$ we may take $C'_L=0$, since monomials of odd degree do not conserve the particle number (see the proof
of Theorem~\ref{thm:dF}(ii)).

By Lemma~\ref{lem:bcs-pairops}, $\|b(g)\|\le\|g\|/\sqrt2$ on $\wedge^N\cH$. Since $\|\alpha\|^2\le N/2$ on $\cA_N$
(Lemma~\ref{lem:AN}), each factor $N^{-1/2}\langle g|\alpha\rangle$ of a pair value obeys the same bound, so
$|w(\alpha)|\le2^{-L/2}\nu(w)$ for $\alpha\in\cA_N$ and every monomial $w$ of degree $L$.

\subsection{Duality: proof of Theorem~\ref*{thm:dF}(i)}\label{sec:s5-duality}

Duality tests a state against arbitrary complex combinations of monomials, so we first state Theorem~\ref{thm:eigen}
for the hermitian part of such a combination. Let $c$ be a finitely supported function on number-conserving monomials
$w$ of degree $L_w\ge2$, with pair wave functions of any nonzero norm. The hermitian part of $\sum_wc_w\,w$ is
$\tilde H=\frac12\sum_w\big(c_w\,w+\overline{c_w}\,w^*\big)$, so that
\begin{equation}\label{eq:s5-herm}
  \Re\sum_wc_w\Tr\rho\,w=\Tr\rho\,\tilde H_N,\qquad \Re\sum_wc_w\,w(\alpha)=\tilde H(\alpha).
\end{equation}

\begin{lemma}[Eigenvalue bound]\label{lem:s5-eigenbound}
Let $\dim\cH\ge N$. Let $c$ be finitely supported on number-conserving monomials of degree at least $2$, with hermitian part $\tilde H$ as in \eqref{eq:s5-herm}, and let $\eps_w=K_{L_w}(N)\,\nu(w)/N$.
\begin{enumerate}[label=(\alph*)]
\item If $\dim\cH<\infty$, then for every hermitian $e$ on $\cH$,
  $\lambda_{\max}\big((\tilde H+\dG(e))|_{\wedge^N\cH}\big)\le\sup_{\omega\in\cG_N}\big[\tilde H(\alpha_\omega)+\Tr e\gamma_\omega\big]+\sum_w|c_w|\eps_w$.
\item In general, $\sup\operatorname{spec}\tilde H_N\le\sup_{\omega\in\cG_N}\tilde H(\alpha_\omega)+\sum_w|c_w|\eps_w$.
\end{enumerate}
\end{lemma}

\begin{proof}
(a) Theorem~\ref{thm:eigen} requires pair wave functions of norm at most $1$. By homogeneity we may rescale them to
norm $1$, which multiplies $c_w$ by $\nu(w)$. Let $\varphi$ be a BCS state of parity $(-1)^N$ of maximal overlap with
an eigenvector for $\lambda_{\max}$, so that $\varphi\in\cG_N$ (Lemma~\ref{lem:s4-thouless}(iv)). The proof of
Theorem~\ref{thm:eigen}, with $T_0=\dG(e)$ and the second bound of Proposition~\ref{prop:s4-expansion}(i), applied to
the sum defining $\tilde H$, gives, since $\nu(w^*)=\nu(w)$,
\[
  \big|\lambda_{\max}-\tilde H(\alpha_\varphi)-\Tr e\gamma_\varphi\big|\le\sum_w|c_w|\eps_w .
\]

(b) We approximate by finite dimensions. Let $\Pi_m$ be finite-rank projections increasing strongly to $\1$, with
$\dim\Pi_m\cH\ge N$, and let $\tilde H^{(m)}$ be $\tilde H$ with every $g$ replaced by $(\Pi_m\otimes\Pi_m)g$. A BCS
state on $\Pi_m\cH$, extended by the vacuum, lies in $\cG_N(\cH)$ and has the same pair amplitude. Since
$\|(\Pi_m\otimes\Pi_m)g\|\le\|g\|$, (a) applied in $\Pi_m\cH$ bounds $\langle\psi|\tilde H^{(m)}\psi\rangle$ for every
unit vector $\psi\in\wedge^N\Pi_m\cH$ by the right side of (b). By \eqref{eq:bcs-norm}, $\tilde H^{(m)}\to\tilde H$ in
norm on $\wedge^N\cH$, and the spaces $\wedge^N\Pi_m\cH$ increase to a dense subspace, which gives (b).
\end{proof}

Lemma~\ref{lem:s5-eigenbound} holds for one polynomial at a time. We want one measure that reproduces the
expectations of all such polynomials at once, and the separation of convex sets exchanges the two quantifiers.

\begin{lemma}[Duality]\label{lem:s5-duality}
Let $\mathcal K$ be a compact metrizable space, $(f_i)_{i\in I}$ continuous complex functions on $\mathcal K$, and
$x_i\in\C$, $\eps_i\ge0$ for $i\in I$. Suppose that for every finitely supported $c:I\to\C$
\[
  \Re\sum_ic_ix_i\le\max_{\mathcal K}\Re\sum_ic_if_i+\sum_i|c_i|\eps_i .
\]
Then there is a Borel probability measure $\mu$ on $\mathcal K$ with $|x_i-\int f_i\,d\mu|\le\eps_i$ for all $i\in I$.
\end{lemma}

\begin{proof}
The Borel probability measures on $\mathcal K$ form a convex weak-$*$ compact set $\mathcal P$. Let $F\subset I$ be
finite. The set of vectors $(\int f_i\,d\mu+r_i)_{i\in F}$ with $\mu\in\mathcal P$ and $|r_i|\le\eps_i$ is convex and
compact in $\C^F$. If it did not contain $(x_i)_{i\in F}$, a real-linear functional $y\mapsto\Re\sum_ic_iy_i$ would
separate them strictly. Its maximum over the set is $\max_{\mathcal K}\Re\sum_ic_if_i+\sum_i|c_i|\eps_i$, so the
strict separation contradicts the assumption. Hence the closed set of $\mu\in\mathcal P$ with
$|x_i-\int f_i\,d\mu|\le\eps_i$ for $i\in F$ is not empty. The set for $F\cup F'$ lies in the sets for $F$ and $F'$,
so these sets have the finite intersection property, and by compactness of $\mathcal P$ they intersect.
\end{proof}

\begin{proof}[Proof of Theorem~\ref{thm:dF}(i)]
A monomial that does not conserve the particle number has expectation $0$ in every state on $\wedge^N\cH$. Its pair
value has integral $0$ against every phase-invariant measure, since
$w(e^{\mathrm i\theta}\alpha)=e^{\mathrm i\theta(\#b-\#b^*)}w(\alpha)$. So we only need number-conserving monomials
of degree $L\ge2$ with nonzero pair wave functions.

First let $\dim\cH<\infty$, and let $\mathcal K=\cG_N$. This set is compact by Lemma~\ref{lem:bcs-complex}(i), since
the mean particle number is continuous. We apply Lemma~\ref{lem:s5-duality} with two kinds of indices. For each
monomial $w$ we take $f_w(\omega)=w(\alpha_\omega)$, $x_w=\Tr\rho\,w$ and $\eps_w$ as in Lemma~\ref{lem:s5-eigenbound}. For each
matrix entry we take $f(\omega)=\langle u|\gamma_\omega|v\rangle$, $x=\langle u|\gamma_\rho|v\rangle$ and $\eps=0$,
with $u,v$ in an orthonormal basis. A finitely supported $c$ then gives a polynomial $\tilde H$ and a hermitian
one-body operator $e$, and by \eqref{eq:s5-herm}
\begin{align*}
  \Re\sum_wc_w\Tr\rho\,w+\Tr e\gamma_\rho&=\Tr\rho\big(\tilde H+\dG(e)\big)\\
  &\le\max_{\omega\in\cG_N}\Big[\Re\sum_wc_w\,w(\alpha_\omega)+\Tr e\gamma_\omega\Big]+\sum_w|c_w|\eps_w
\end{align*}
by Lemma~\ref{lem:s5-eigenbound}(a). This is the assumption of Lemma~\ref{lem:s5-duality}, which gives a measure with
\eqref{eq:dF} for every $w$ and $\int\gamma_\omega\,d\mu=\gamma_\rho$. Finally we average the measure over the phase
transformations. This changes none of the integrals and makes the measure phase invariant.

If $\dim\cH=\infty$, we take $\mathcal K=\cA_N$, which contains every $\alpha_\omega$, $\omega\in\cG_N$. It is weakly
compact and phase invariant by Lemma~\ref{lem:AN}(ii), and metrizable since it is bounded. Each $w(\alpha)$ is a
product of the weakly continuous functionals $\langle g|\alpha\rangle$ and their conjugates, so it is continuous on
$\mathcal K$. We omit the matrix entries and use Lemma~\ref{lem:s5-eigenbound}(b).
\end{proof}

\subsection{Projected BCS states: proof of Theorem~\ref*{thm:dF}(ii)}\label{sec:s5-projected}

\begin{proposition}[Projected BCS states]\label{prop:projected}
Let $\dim\cH<\infty$, $N\ge1$ and $\omega\in\cG_N$. For every number-conserving monomial $w$ with $j\ge1$ factors $b$
and $j$ factors $b^*$, in any order,
\[
  \big|\langle\Psi_\omega|w\,\Psi_\omega\rangle-w(\alpha_\omega)\big|\le\frac{K'_j(N)\,\nu(w)}{N}\le\frac{C'_{2j}\,\nu(w)}{N}.
\]
\end{proposition}

\begin{proof}[Proof of Theorem~\ref{thm:dF}(ii)]
The map $\omega\mapsto|\Psi_\omega\rangle\langle\Psi_\omega|$ is continuous on $\cG_N$, since $\|P_N\Omega\|>0$
(Appendix~\ref{app:B-sectors}), so $\rho_\mu$ is well defined. For number-conserving $w$,
$\Tr\rho_\mu w-\int w(\alpha_\omega)\,d\mu=\int\big(\langle\Psi_\omega|w\Psi_\omega\rangle-w(\alpha_\omega)\big)d\mu(\omega)$,
which Proposition~\ref{prop:projected} bounds. For monomials that do not conserve the particle number,
$\Tr\rho_\mu w=0$, and $\int w(\alpha_\omega)\,d\mu=0$ if $\mu$ is phase invariant. In particular, a single projected
BCS state is covered. The uniform measure on the states $e^{\mathrm i\theta\cN}\omega$ gives
$\rho_\mu=|\Psi_\omega\rangle\langle\Psi_\omega|$, since $e^{\mathrm i\theta\cN}$ is a scalar on $\wedge^N\cH$.
\end{proof}

The proof of Proposition~\ref{prop:projected} is in Appendix~\ref{app:projected}, and its idea is outlined in
Section~\ref{sec:ideas}. A number-conserving monomial commutes with $P_N$, so with $\Psi_\omega=P_N\Omega/\sqrt p$ and
$p=\|P_N\Omega\|^2$,
\begin{equation}\label{eq:s5-proj}
  \langle\Psi_\omega|w\Psi_\omega\rangle=\frac{\langle P_N\Omega|w\,\Omega\rangle}{p},
\end{equation}
and on the right we can expand $w$ around $\Omega$ itself as in Section~\ref{sec:proof-eigen}. The term without
fluctuations is $w(\alpha_\omega)$, and a product of $n$ fluctuations applied to $\Omega$ has norm $O(N^{-n/2})$ by
Lemma~\ref{lem:s4-sector}. Since $\omega$ need not have maximal overlap with $\Psi_\omega$, the Cauchy estimates are
replaced by an explicit bound on the projected overlaps $\langle P_N\Omega|\zeta\rangle/p$ of vectors $\zeta$ with a
given number of quasiparticles (Lemma~\ref{lem:B-overlaps}).

The number of pairs in $\Omega$ is a sum $S$ of independent Bernoulli variables, one for each pair mode, with variance
$V=\|\alpha_\omega\|^2$, and $p$ is the probability that $S$ equals its expectation. The overlap of $P_N\Omega$ with an
excitation of $m$ pair modes is, up to a factor, an $m$-th finite difference of the law of the number of pairs in the
other modes. Each difference gains a factor $V^{-1/2}$, the inverse width of the law. Unlike at a maximal-overlap
state, the terms with one fluctuation do not vanish. They are of order $V^{-1/2}N^{-1/2}$, which is large when the
pair condensate is small. But a number-conserving monomial has a second factor, whose pair value is at most
$(V/N)^{1/2}$, and the product is of order $1/N$ whatever $V$ is.

\subsection{The variational principle: proof of Proposition~\ref*{prop:variational}}\label{sec:s5-variational}

Replacing $H$ by $-H$, we prove Proposition~\ref{prop:variational} in the equivalent form
$|\lambda_{\max}(H_N)-\max_{\cA_N}H|\le C''_{\le2k}\|c\|_1/N$. The upper bound, valid for every $N\le\dim\cH$, is
Lemma~\ref{lem:s5-eigenbound}(b), since $\cA_N$ contains the amplitudes of $\cG_N$. For the lower bound we use
projected BCS states as trial states. Proposition~\ref{prop:projected} gives, for every $\omega\in\cG_N$,
\begin{equation}\label{eq:s5-lower-G}
  \lambda_{\max}(H_N)\ge\langle\Psi_\omega|H_N\Psi_\omega\rangle\ge H(\alpha_\omega)-\frac{C'_{\le2k}\|c\|_1}{N},
\end{equation}
so it remains to show that every amplitude in $\cA_N$ is close to that of a state in $\cG_N$.

The amplitudes of $\cG_N$ do not fill $\cA_N$, since for each paired singular value $\lambda_k$ the occupation is one
of the two roots of $s(1-s)=\lambda_k^2$, and the occupations must give exactly $N$ particles on average. But they come
close enough. A change of $\alpha$ changes the pair value of a monomial by $O(N^{-1}\|\alpha\|)$ times the size of the
change, since one factor changes by at most $N^{-1/2}$ times it and another is at most $N^{-1/2}\|\alpha\|$. So it
suffices to approximate $\alpha$ within $O(\|\alpha\|^{-1})$, which an adjustment of at most one pair achieves.

\begin{lemma}[Reverse inclusion]\label{lem:reverse}
Let $N$ be even and $2N\le\dim\cH<\infty$. For every $\alpha\in\cA_N$ there is $\omega\in\cG_N$ with
$\|\alpha_\omega-\alpha\|\le\min(\|\alpha\|,\|\alpha\|^{-1})$. One can take $\alpha_\omega=0$ if $\|\alpha\|<1$.
\end{lemma}

The proof is in Appendix~\ref{app:projected}.

\begin{lemma}[Lipschitz step]\label{lem:s5-lipschitz}
Let $\alpha,\alpha'\in\cA_N$, and let $w$ be a monomial of degree $2j\ge2$ with pair wave functions of norm at most
$1$. Then $|w(\alpha)-w(\alpha')|\le\frac{2j}N\max(\|\alpha\|,\|\alpha'\|)\,\|\alpha-\alpha'\|$.
\end{lemma}

\begin{proof}
Telescoping over the factors gives $2j$ terms. In each, the pair values of one factor at $\alpha$ and $\alpha'$ differ
by at most $N^{-1/2}\|\alpha-\alpha'\|$, a second factor is at most $N^{-1/2}\max(\|\alpha\|,\|\alpha'\|)$ in modulus,
and the others are at most $2^{-1/2}$, as at the start of this section.
\end{proof}

In Lemma~\ref{lem:reverse}, $\max(\|\alpha\|,\|\alpha_\omega\|)\|\alpha-\alpha_\omega\|\le2$. Indeed, if
$\|\alpha\|<1$, then $\alpha_\omega=0$ and the product is $\|\alpha\|^2<1$. Otherwise
$\|\alpha_\omega\|\le\|\alpha\|+\|\alpha\|^{-1}$, and the product is at most
$(\|\alpha\|+\|\alpha\|^{-1})\|\alpha\|^{-1}\le2$. So the reverse inclusion costs $4j/N$ per monomial of degree $2j$.

\begin{proof}[Proof of Proposition~\ref{prop:variational}]
First let $\dim\cH<\infty$, and rescale the pair wave functions to norm $1$, which does not increase $\|c\|_1$. The
set $\cA_N$ is compact, so $H$ has a maximizer $\alpha\in\cA_N$. Lemmas~\ref{lem:reverse} and~\ref{lem:s5-lipschitz}
give $\omega\in\cG_N$ with $H(\alpha_\omega)\ge H(\alpha)-4k\|c\|_1/N$, and \eqref{eq:s5-lower-G} gives
$\lambda_{\max}(H_N)\ge\max_{\cA_N}H-(C'_{\le2k}+4k)\|c\|_1/N$. If $\dim\cH=\infty$, apply this in $\Pi_m\cH$ as in
Lemma~\ref{lem:s5-eigenbound}(b), now with $\dim\Pi_m\cH\ge2N$. The compressed operators converge in norm on
$\wedge^N\cH$, and the compression of any $\alpha\in\cA_N$ lies in $\cA_N(\Pi_m\cH)$ and has converging pair values.
With the upper bound, this gives $C''_{\le2k}=\max(C_{\le2k},C'_{\le2k}+4k)$.
\end{proof}

\begin{remark}[Odd $N$ and small dimension]\label{rem:s5-odd}
Proposition~\ref{prop:variational} assumes that $N$ is even and $\dim\cH\ge2N$. For odd $N\ge3$ and
$\dim\cH\ge2N-1$, it holds with $8k$ in place of $4k$ (Appendix~\ref{app:projected}). For $N=1$ it holds as stated. In that case $\cG_1$ consists of Slater determinants, so
$\alpha_\omega=0$, and pair values on $\cA_1$ are at most $2^{-j}$, so the reverse inclusion costs at most
$\|c\|_1/2$. If $N\le M=\dim\cH<2N$, particle--hole duality ($s_k\mapsto1-s_k$ in \eqref{eq:bcs-normal}) shows that
the amplitudes of $\cG_N$ are those of $\cG_{M-N}$, and the same proofs give Proposition~\ref{prop:variational} with
$\cA_{M-N}$ in place of $\cA_N$ and $8k$ in place of $4k$. With $\cA_N$ itself it fails: for even $N$, $M=N+2$ and $g$ spread evenly
over the $M/2$ pair modes, $\max_{\cA_N}N^{-1}|\langle g|\alpha\rangle|^2=M/(8N)$, while
$\lambda_{\max}(b^*(g)b(g))=2/M$.
\end{remark}

\subsection{Generalized Hartree--Fock theory: proof of Corollaries~\ref*{cor:ghf} and~\ref*{cor:condensation}}\label{sec:s5-ghf}

The upper bound needs care, because Proposition~\ref{prop:projected} controls the pair terms but not the one-body
term, which can be of any size. Projecting a minimizer $\omega$ of the pair energy shifts its one-particle density
matrix to that of the BCS state $\omega^\sharp$ with the same pair modes, unpaired orbitals and phases, and with the
occupations $s_k^\sharp$ of the modes given the total number of pairs (Lemma~\ref{lem:shift}). Since the pair energy
is stationary at $\omega$ along the line to $\omega^\sharp$, this shift costs only $O(1/N)$.

\begin{proof}[Proof of Corollary~\ref{cor:ghf}]
The lower bound on $\lambda_{\min}$ is Theorem~\ref{thm:eigen}. For the upper bound let $\omega$ minimize the pair
energy over $\cG_N$, which is compact. In the normal form of Appendix~\ref{app:B-sectors}, let $\omega_t$ be the BCS
state with the pair modes, unpaired orbitals and phases of $\omega$ and the occupations $s_k+t(s_k^\sharp-s_k)$, where
$s_k$ and $s_k^\sharp$ are the occupations of $\omega$ and $\omega^\sharp$. With $V=\|\alpha_\omega\|^2=\sum_ks_k(1-s_k)$,
Lemma~\ref{lem:shift}(ii) gives $|s_k^\sharp-s_k|\le\tau_1s_k(1-s_k)/\max(V,1)$, with $\tau_1$ from
Lemma~\ref{lem:B-overlaps}. So for $|t|\le1/\tau_1$ the occupations lie in $[0,1]$ and have the same sum as those of
$\omega$, and $\omega_t\in\cG_N$. Along this line $\gamma_{\omega_t}$ is linear in $t$, and the pair amplitude has a
derivative $\dot\alpha$ at $t=0$ with
\[
  \|\dot\alpha\|^2=\sum_k\frac{(1-2s_k)^2(s_k^\sharp-s_k)^2}{4s_k(1-s_k)}\le\frac{\tau_1^2V}{4\max(V,1)^2},
\]
where the sum runs over the modes with $0<s_k<1$, since the others do not move. Hence
$\|\alpha_\omega\|\,\|\dot\alpha\|\le\tau_1/2$. The pair energy is minimal at $t=0$, so its derivative vanishes there,
and Lemma~\ref{lem:s5-lipschitz}, applied to $\alpha_\omega$ and $\alpha_{\omega_t}$ as $t\to0$, gives
\[
  \Tr e\,(\gamma_{\omega^\sharp}-\gamma_\omega)=-\frac{d}{dt}H(\alpha_{\omega_t})\Big|_{t=0}\le\frac{k\,\tau_1\|c\|_1}N .
\]
Now $\Psi_\omega$ has the one-particle density matrix $\gamma_{\omega^\sharp}$ (Lemma~\ref{lem:shift}(i)), so
Proposition~\ref{prop:projected} gives
\begin{align*}
  \lambda_{\min}\le\langle\Psi_\omega|(H+T_0)\Psi_\omega\rangle&\le H(\alpha_\omega)+\frac{C'_{\le2k}\|c\|_1}N+\Tr e\gamma_{\omega^\sharp}\\
  &\le H(\alpha_\omega)+\Tr e\gamma_\omega+\big(C'_{\le2k}+k\tau_1\big)\frac{\|c\|_1}N .
\end{align*}
Finally, by Lemma~\ref{cor:s4-bcs-energy}, $H(\alpha_{\omega'})\le\omega'(H)+C_{\le2k}\|c\|_1/N$ for every
$\omega'\in\cG_N$. Since $\omega'(T_0)=\Tr e\gamma_{\omega'}$, the minimal pair energy is at most
$\min_{\cG_N}\omega'(H+T_0)+C_{\le2k}\|c\|_1/N$. This proves the corollary with
$C_{\rm HF}=C_{\le2k}+C'_{\le2k}+k\tau_1$.
\end{proof}

\begin{proof}[Proof of Corollary~\ref{cor:condensation}]
The measure reproduces the one-particle density matrix, so $\int\Tr e\gamma_\omega\,d\mu=\Tr\rho\,T_0$, and by
Theorem~\ref{thm:dF}(i) the integral $\int H(\alpha_\omega)\,d\mu$ differs from $\Tr\rho H$ by at most
$C_{\le2k}\|c\|_1/N$. With the upper bound $\lambda_{\min}\le E_{\rm pair}+\big(C'_{\le2k}+k\tau_1\big)\|c\|_1/N$
from the proof above,
\begin{align*}
  \int\big(H(\alpha_\omega)+\Tr e\gamma_\omega\big)\,d\mu
  &\le\Tr\rho(H+T_0)+\frac{C_{\le2k}\|c\|_1}N\le\lambda_{\min}+\delta+\frac{C_{\le2k}\|c\|_1}N\\
  &\le E_{\rm pair}+\delta+\frac{C_{\rm HF}\|c\|_1}N .
\end{align*}
The integrand of the corollary is nonnegative because $\mu$ lives on $\cG_N$, so the last statement follows by
Markov's inequality.
\end{proof}

\subsection{One-body operators and Fock space: proofs for Section~\ref*{sec:onebody}}\label{sec:s5-onebody}

The extensions in Section~\ref{sec:onebody} need only the analogue of Lemma~\ref{lem:s4-pair} for one-body
operators. The rest of the proofs is unchanged.

\begin{lemma}[One-body operators at a BCS state]\label{lem:s4-onebody}
Let $\varphi$ be a BCS state with $n_\varphi$ particles on average, $e$ an operator on $\cH$, and
$X=x(e)=N^{-1}\dG(e)$. Then, with $\varphi(X)$, $s_\varphi$ and $o_\varphi$ as in Section~\ref{sec:proof-eigen}, $|\varphi(X)|\le\|e\|_\op n_\varphi/N$, $s_\varphi(X)\le\sqrt2\,\|e\|_\op n_\varphi^{1/2}/N$ and
$o_\varphi(X)\le\|e\|_\op/N$. In terms of the Hilbert--Schmidt norm $\|e\|_2$, also $|\varphi(X)|\le\|e\|_2n_\varphi^{1/2}/N$
and $s_\varphi(X)\le\sqrt2\,\|e\|_2/N$.
\end{lemma}

\begin{proof}
As in Lemma~\ref{lem:s4-pair}, inserting $a=ud+vd^*$ into $\dG(e)=\sum_{ij}e_{ij}a_i^*a_j$ and normal ordering gives
\eqref{eq:s4-decomposition} with $P=Z-Z^T$, $Q=u^*eu-(v^*ev)^T$ and $R=Z'^T-Z'$, where $Z=u^*ev$ and $Z'=v^*eu$. We
have $\|u\|_\op,\|v\|_\op\le1$ and $\|v\|_2^2=\Tr\gamma_\varphi=n_\varphi$, since
$\varphi(a_i^*a_j)=\sum_p\overline{v_{ip}}v_{jp}$. So $\|Z\|_2$ and $\|Z'\|_2$ are at most
$\|e\|_\op n_\varphi^{1/2}$ and at most $\|e\|_2$, and $\|P\|_2,\|R\|_2$ are at most twice these. By (C1) in
Section~\ref{sec:s4-quasi}, this gives the bounds on $s_\varphi(X)$. In the form
$\dG(e)=\frac12(a^*,a)\,\mathrm{diag}(e,-e^T)(a,a^*)^T+\frac12\Tr e$, the substitution conjugates
$\mathrm{diag}(e,-e^T)$ by a unitary, and $Q$ is a block of the result, so $\|Q\|_\op\le\|e\|_\op$. Finally
$\varphi(\dG(e))=\Tr e\gamma_\varphi$ is at most $\|e\|_\op n_\varphi$, and at most
$\|e\|_2\|\gamma_\varphi\|_2\le\|e\|_2n_\varphi^{1/2}$, since $\gamma_\varphi^2\le\gamma_\varphi$.
\end{proof}

\begin{proof}[Proof of the extensions of Theorem~\ref{thm:dF}(i) in Section~\ref{sec:onebody}]
The proof of Theorem~\ref{thm:dF}(i) applies, with three changes. Let $x(e)=N^{-1}\dG(e)$ and
$y(e)=N^{-1/2}\dG(e)$, and rescale every $g$ and $e$ to norm $1$, in the operator norm for $x(e)$ and in the
Hilbert--Schmidt norm for $y(e)$. First, by Lemmas~\ref{lem:s4-pair} and~\ref{lem:s4-onebody}, all factors form a
$(1,\sqrt2N^{-1/2})$-bounded set at every BCS state with at most $N$ particles on average, using for $y(e)$ the bounds
in Hilbert--Schmidt norm and $o_\varphi(y(e))\le\|e\|_\op N^{-1/2}\le N^{-1/2}$. So in
Lemma~\ref{lem:s5-eigenbound}(a), $K_L$ is replaced by $\tilde K_L$, where
$E_L(1,\sqrt2N^{-1/2})=\tilde K_L(N)/N$ and $\tilde K_L(N)=\sum_{n=2}^L\binom Ln2^{n/2}\sigma_nN^{1-n/2}\le\tilde C_L:=\tilde K_L(1)$.
Second, the pair value $w(\alpha_\omega)$ is replaced by the product $w(\omega)$ of the expectations of the factors in
$\omega$. Third, the monomials of degree one, $x(e)$ and $y(e)$, need no estimate, because the measure reproduces
$\gamma_\rho$.

Now let $\rho$ be invariant under a compact group of unitaries $U$ on $\cH$, acting by their second quantization
$\Gamma(U)$. Replacing $\mu$ by its image under $\omega\mapsto\omega\big(\Gamma(U)^*\,\cdot\,\Gamma(U)\big)$ replaces
every $g$ by $(U^*\otimes U^*)g$ and every $e$ by $U^*eU$, which changes neither $\Tr\rho\,w$ nor $\nu(w)$. So the
average of $\mu$ over the group has the same properties. It is still phase invariant, since phase transformations
commute with $\Gamma(U)$, and it still reproduces $\gamma_\rho$, since $\gamma_\rho$ is invariant. The same averaging
applies to every de Finetti measure of $\rho$.
\end{proof}

\begin{proof}[Proof of Proposition~\ref{prop:fock}]
The proof is that of the extensions above, with $M$ in place of $N$ and all BCS states in place of $\cG_N$. Rescale
every $g$ and $e$ to norm $1$. Every BCS state $\varphi$ has at most $M$ particles on average, so
$|\langle g|\alpha_\varphi\rangle|\le\sqrt{M/2}$ by \eqref{eq:bcs-alpha} and $|\Tr e\gamma_\varphi|\le\sqrt M$ by
Lemma~\ref{lem:s4-onebody}, and the factors form a $(1,\sqrt2M^{-1/2})$-bounded set at every BCS state. So (ii) is
Proposition~\ref{prop:s4-expansion}(i). For (i), let $\tilde H$ be a hermitian polynomial in these monomials and $T_0$
a hermitian quadratic operator. Then $\tilde H+T_0$ preserves parity, and by the second bound of
Proposition~\ref{prop:s4-expansion}(i) its largest eigenvalue on the vectors of each parity is bounded as in
Lemma~\ref{lem:s5-eigenbound}(a), with the BCS states of that parity. These form a compact set by
Lemma~\ref{lem:bcs-complex}(i), and Lemma~\ref{lem:s5-duality}, applied to all BCS states or to those of the parity of
$\rho$, gives the measure. The matrix entries of $\gamma_\omega$ and $\alpha_\omega$ are indices with error $0$, which
enter through $T_0$, so the monomials of degree one are exact. A compact group of symmetries is handled as in the
preceding proof.
\end{proof}

\appendix
\appsection{BCS states and their pair amplitudes}\label{app:bcs}

The following facts are standard, except perhaps Lemma~\ref{lem:AN}. For
quasi-free states and Bogoliubov transformations see \cite{BachLiebSolovej94,Solovej14}, and for Bogoliubov
quasiparticles \cite[Chapter~7]{RingSchuck80} and \cite{BlaizotRipka86}.

\emph{Generalized density matrices.} For a state $\omega$ on $\cF$ with $\omega(\cN)<\infty$
put $\gamma_{ij}=\omega(a_j^*a_i)$ and $A_{ij}=\omega(a_ja_i)$, so that $\alpha_\omega=\sum_{i<j}A_{ij}e_i\wedge e_j$. The
generalized one-particle density matrix
$\Gamma_\omega=\big(\begin{smallmatrix}\gamma&A\\ A^*&\1-\bar\gamma\end{smallmatrix}\big)$ satisfies
$0\le\Gamma_\omega\le\1$, and $\omega$ is quasi-free if its correlation functions follow from $\Gamma_\omega$ by Wick's
theorem. Every $\Gamma$ of this block form with $0\le\Gamma\le\1$ and $\Tr\gamma<\infty$ belongs to a unique
quasi-free state, and the BCS states are the quasi-free states with $\Gamma^2=\Gamma$
\cite{BachLiebSolovej94,Solovej14}. For a BCS state the upper left block of $\Gamma^2=\Gamma$ reads
$AA^*=\gamma-\gamma^2$, so
\begin{equation}\label{eq:bcs-alpha}
  \|\alpha_\omega\|^2=\tfrac12\Tr(\gamma_\omega-\gamma_\omega^2)\le\tfrac12\,\omega(\cN),
\end{equation}
and $|\langle g|\alpha_\omega\rangle|\le\|g\|\sqrt{N/2}$ if $\omega(\cN)\le N$.

For a quasi-free state, Wick's theorem gives
$\omega(B^*(g)B(g))=|\langle g|\alpha_\omega\rangle|^2+\langle g|\gamma_\omega\otimes\gamma_\omega|g\rangle$, where
$\wedge^2\cH\subset\cH\otimes\cH$. So the two-particle density matrix of $\omega$ is
$|\alpha_\omega\rangle\langle\alpha_\omega|$ plus the restriction of $\gamma_\omega\otimes\gamma_\omega$ to
$\wedge^2\cH$, which lies between $0$ and $1$.

\emph{Normal forms.} Every $g\in\wedge^2\cH$ can be written as
\begin{equation}\label{eq:bcs-youla}
  g=\sum_k\lambda_k\,f_k\wedge f_{\bar k},\qquad\lambda_1\ge\lambda_2\ge\dots>0,
\end{equation}
with orthonormal $f_k,f_{\bar k}$ \cite{Hua44,Yang62,Youla61}, the pair modes of $g$ (Section~\ref{sec:setting}). The singular
values of $G$ are the paired singular values $\lambda_k$, each twice, so $\|g\|^2=\sum_k\lambda_k^2$ and
$\|G\|_\op=\lambda_1\le\|g\|$. By the theorem of Bloch and Messiah \cite{BlochMessiah62}, \cite[Appendix~E.1]{RingSchuck80},
the Fock vector of a BCS state with $\omega(\cN)<\infty$ is, up to a phase and in a suitable orthonormal basis $(f_i)$,
\begin{equation}\label{eq:bcs-normal}
  \Omega=\prod_{j\in J}a^*(f_j)\,\prod_k\Big(\sqrt{1-s_k}+\sqrt{s_k}\,a^*(f_k)a^*(f_{\bar k})\Big)|0\rangle ,
\end{equation}
with a finite set $J$ of indices, pairs $(k,\bar k)$ of indices outside $J$ and $s_k\in(0,1)$. Then
$\alpha_\omega=\sum_k\sqrt{s_k(1-s_k)}\,f_k\wedge f_{\bar k}$, $\omega(\cN)=|J|+2\sum_ks_k$, the parity is
$(-1)^{|J|}$, and the paired singular values of $\alpha_\omega$ are at most $\frac12$. Conversely, every vector
\eqref{eq:bcs-normal} with $\sum_ks_k<\infty$ is the Fock vector of a BCS state.

The normal form \eqref{eq:bcs-youla} also bounds the norm of a pair annihilator on $\wedge^n\cH$, a weak form of
Yang's bound \cite{Yang62}.

\begin{lemma}[Norm of pair operators]\label{lem:bcs-pairops}
For $g\in\wedge^2\cH$ and every $n$,
\begin{equation}\label{eq:bcs-norm}
  \|B(g)\|^2_{\wedge^n\cH\to\wedge^{n-2}\cH}\le\tfrac n2\|g\|^2 .
\end{equation}
\end{lemma}

\begin{proof}
In the normal form \eqref{eq:bcs-youla}, $B(g)=\sum_k\lambda_ka_{\bar k}a_k$ with $a_k=a(f_k)$. By the Cauchy--Schwarz
inequality and $n_kn_{\bar k}\le\frac12(n_k+n_{\bar k})$,
$\|B(g)\psi\|^2\le\|g\|^2\langle\psi|\sum_kn_kn_{\bar k}\psi\rangle\le\frac n2\|g\|^2\|\psi\|^2$ on $\wedge^n\cH$.
\end{proof}

\emph{Quasiparticles.} Let $\dim\cH=M<\infty$ and let $\mathcal V$ be the span of the $a_p$ and $a_p^*$, with the
inner product $\langle x|y\rangle=\{x^*,y\}$. A Bogoliubov transformation is a unitary map $\mathcal W$ of
$\mathcal V$ with $\mathcal W(x^*)=(\mathcal Wx)^*$, and it is implemented by an even or odd unitary $\mathcal U$ on
$\cF$ \cite{Solovej14}. The Fock vectors of the BCS states are the vectors $\varphi=\mathcal U|0\rangle$, and as in
Section~\ref{sec:proof-eigen} we write $\varphi$ also for the state. Its quasiparticle operators are
$d_p=\mathcal Ua_p\,\mathcal U^*$. The $d_p$ satisfy $d_p\varphi=0$ and the canonical anticommutation relations, and
$a=ud+vd^*$, where $\big(\begin{smallmatrix}u&v\\ \bar v&\bar u\end{smallmatrix}\big)$ is the unitary matrix of
$\mathcal W^{-1}$.

The exponentials $e^X$ in Section~\ref{sec:s4-thouless} are not unitary. The next lemma shows that they still map
BCS states to multiples of BCS states.

\needspace{4\baselineskip}
\begin{lemma}[Complex Bogoliubov maps]\label{lem:bcs-complex}
Let $\dim\cH=M<\infty$.
\begin{enumerate}[label=(\roman*)]
\item A vector $\psi\ne0$ is a multiple of a BCS state if and only if
  $\mathcal V_\psi=\{x\in\mathcal V:x\psi=0\}$ has dimension $M$. Always $\dim\mathcal V_\psi\le M$, and the set of
  BCS states of a given parity is compact.
\item If $S$ is invertible on $\cF$ and $S\mathcal VS^{-1}=\mathcal V$, then $S$ maps nonzero multiples of BCS
  states to such multiples, of the same parity if $S$ is even. This applies to $S=e^X$ for every quadratic operator
  $X$ with complex coefficients, and to products of such exponentials.
\end{enumerate}
\end{lemma}

\begin{proof}
(i) For $x,y\in\mathcal V_\psi$ the anticommutator $\{x,y\}$ is a scalar that annihilates $\psi\ne0$, so it vanishes,
and $\langle y^*|x\rangle=\{y,x\}=0$. Hence $\mathcal V_\psi\perp\mathcal V_\psi^*$, and $\dim\mathcal V_\psi\le M$
since $\dim\mathcal V=2M$. If $\dim\mathcal V_\psi=M$, an orthonormal basis $(d_p)$ of $\mathcal V_\psi$ satisfies the
canonical anticommutation relations, $a_p\mapsto d_p$ is a Bogoliubov transformation, implemented by some
$\mathcal U$, and $\psi\in\C\,\mathcal U|0\rangle$. The condition $\dim\mathcal V_\psi\ge M$ is a rank condition on
$x\mapsto x\psi$, so it is closed, and the unit vectors of a given parity that satisfy it form a compact set.

(ii) The space $\mathcal V_{S\psi}=S\mathcal V_\psi S^{-1}$ has the dimension of $\mathcal V_\psi$, so (i) applies, and an even
$S$ preserves parity. For $S=e^X$ we have $e^Xxe^{-X}=e^{\mathrm{ad}_X}x\in\mathcal V$, because
$[X,\mathcal V]\subset\mathcal V$, and likewise $e^{-X}xe^X\in\mathcal V$. Moreover $e^X$ is even, since $X$ is. A product of invertible even operators
with $S\mathcal VS^{-1}=\mathcal V$ is again such an operator.
\end{proof}

Part (i) identifies the BCS states with the pure spinors of Cartan and Chevalley \cite{Cartan38,Chevalley54}, and
the maps in part (ii) implement the nonunitary Bogoliubov transformations of Balian and Brezin \cite{BalianBrezin69}.

\begin{lemma}[Pair amplitudes with at most $N$ particles]\label{lem:AN}
Let $\cH$ be separable, $N>0$, and $s_-(t)=\frac12(1-\sqrt{1-4t^2})$, the smaller root of $s(1-s)=t^2$.
\begin{enumerate}[label=(\roman*)]
\item An amplitude $\alpha$ lies in the set $\cA_N$ of pair amplitudes of quasi-free states with at most $N$ particles on average (Theorem~\ref{thm:dF}(iii)) if and only if its paired singular values satisfy $\lambda_k\le\frac12$ and
  $\sum_ks_-(\lambda_k)\le N/2$, and then $\alpha$ is the amplitude of a BCS state with at most $N$ particles on
  average. The set $\cA_N$ contains the pair amplitudes of all states on $\cF$ with at most $N$ particles on average.
\item The set $\cA_N$ is convex, phase invariant, weakly compact and contained in the ball of radius $\sqrt{N/2}$.
\item If $g$ has paired singular values $\beta_k$ and $E_k=(\epsilon_0^2+\beta_k^2)^{1/2}$, then
  $\max_{\cA_N}|\langle g|\alpha\rangle|=\min_{\epsilon_0\ge0}\big[\frac12\sum_k(E_k-\epsilon_0)+\frac12\epsilon_0 N\big]$.
\end{enumerate}
\end{lemma}

\begin{proof}
(i) Take any state with $\Tr\gamma\le N$. The upper left block of $\Gamma-\Gamma^2\ge0$ gives
$AA^*\le\gamma-\gamma^2\le\frac14$, so $\lambda_k\le\frac12$. The function $x\mapsto s_-(\sqrt x)=\frac12(1-\sqrt{1-4x})$
is operator monotone on $[0,\frac14]$ and maps $\gamma-\gamma^2$ to $\min(\gamma,\1-\gamma)\le\gamma$. Applying it to
both sides and taking the trace, where each $\lambda_k^2$ is a double eigenvalue of $AA^*$, gives
$2\sum_ks_-(\lambda_k)\le\Tr\gamma\le N$. Conversely, if $\alpha$ satisfies the two conditions, then the state
\eqref{eq:bcs-normal} with $J=\emptyset$ and $s_k=s_-(\lambda_k)$ has amplitude $\alpha$ and $2\sum_ks_k\le N$
particles.

(ii) Every $\Gamma$ with $0\le\Gamma\le\1$ and $\Tr\gamma<\infty$ is the generalized one-particle density matrix of a
quasi-free state \cite[Theorem~2.3]{BachLiebSolovej94}. So $\cA_N$ is the image of the convex, phase-invariant set of
these $\Gamma$ with $\Tr\gamma\le N$ under a linear map, hence convex and phase invariant, and $s_-(t)\ge t^2$ gives
$\|\alpha\|^2\le\sum_ks_-(\lambda_k)\le N/2$. The largest paired singular value is continuous in norm, and the
functional $\sum_ks_-(\lambda_k)$ is the supremum of its finite partial sums over the largest $\lambda_k$, each
continuous in norm, hence norm lower semicontinuous. So $\cA_N$ is norm closed and convex, hence weakly closed, and
being bounded it is weakly compact.

(iii) By von Neumann's trace inequality, $|\langle g|\alpha\rangle|\le\sum_k\beta_k\lambda_k$, with equality when
$\alpha$ has its normal form on the pair modes of $g$, in the same order. So we maximize
$\sum_k\beta_k\sqrt{s_k(1-s_k)}$ over $s_k\in[0,1]$ with $\sum_ks_k\le N/2$. This is a concave problem with the
strictly feasible point $s=0$, so it equals its Lagrange dual, and
$\max_{0\le s\le1}[t\sqrt{s(1-s)}-\epsilon_0s]=\frac12(\sqrt{\epsilon_0^2+t^2}-\epsilon_0)$ gives the formula.
\end{proof}

\emph{Commutators of pair operators.} Let $G'$ be the coefficient matrix of a second pair wave function
$h\in\wedge^2\cH$. Normal ordering gives
\[
  [B(g),B^*(h)]=\langle g|h\rangle-\dG(K_{gh}),\qquad K_{gh}=G'^T\overline G .
\]
Since $|\langle g|h\rangle|\le\|g\|\|h\|$, $\|\dG(K)\|\le\|K\|_1$ on $\cF$ and
$\|K_{gh}\|_1\le\|G\|_2\|G'\|_2=2\|g\|\|h\|$, the normalized pair operators satisfy
$\|[b(g),b^*(h)]\|\le3\|g\|\|h\|/N$ on $\cF$.

\appsection{Projected BCS states}\label{app:projected}

Number projection of BCS states is standard in nuclear physics \cite[Section~11.4]{RingSchuck80}. In
Sections~\ref{app:B-poisson}--\ref{app:B-shift}, $\dim\cH<\infty$, $\omega\in\cG_N$ has Fock vector
$\Omega$, $n=\lfloor N/2\rfloor$, $p=\|P_N\Omega\|^2$, $\Psi=\Psi_\omega=P_N\Omega/\sqrt p$ and $V=\|\alpha_\omega\|^2$.
We use the notation of Section~\ref{sec:proof-eigen}.

\subsection{Poisson-binomial laws}\label{app:B-poisson}

A Poisson-binomial variable is a sum $S=\sum_k\xi_k$ of independent Bernoulli variables with
$\mathbb{P}(\xi_k=1)=s_k$ \cite{TangTang23}. The number of pairs in a BCS state is such a variable
(Section~\ref{app:B-sectors}). We write $\mathcal Q$ for the law of $S$ and $\nabla f(x)=f(x)-f(x-1)$.
Lemma~\ref{lem:poisson} says that $\mathcal Q$ varies slowly on the scale of the standard deviation $\sqrt V$ of $S$:
each finite difference gains a factor $V^{-1/2}$.

\needspace{4\baselineskip}
\begin{lemma}[Poisson-binomial laws]\label{lem:poisson}
Let $S$ have variance $V=\sum_ks_k(1-s_k)>0$.
\begin{enumerate}[label=(\roman*)]
\item $|\mathbb{E}e^{\mathrm i\theta S}|\le e^{-2V\theta^2/\pi^2}$ for $|\theta|\le\pi$.
\item $|\nabla^m\mathcal Q(x)|\le c_mV^{-(m+1)/2}$ for all integers $x$ and all $m\ge0$, where
  $c_m=\frac1{2\pi}\Gamma(\frac{m+1}2)(\frac{\pi^2}2)^{(m+1)/2}$.
\item If $n-1\le\mathbb{E}S\le n$ for an integer $n$, then $|\nabla \mathcal Q(n)|\le c_2V^{-3/2}$.
\item If $\mathbb{E}S=n$ is an integer, then $\mathbb{P}(S=n)\ge3/(4(4\sqrt V+1))$.
\end{enumerate}
\end{lemma}

\begin{proof}
(i) The characteristic function is a product over $k$, and for each factor
\[
  |1-s+se^{\mathrm i\theta}|^2=1-2s(1-s)(1-\cos\theta)\le\exp\big(-4s(1-s)\theta^2/\pi^2\big),
\]
since $1-\cos\theta\ge2\theta^2/\pi^2$ on $[-\pi,\pi]$.

(ii) By Fourier inversion,
\[
  \nabla^m\mathcal Q(x)=\frac1{2\pi}\int_{-\pi}^\pi(1-e^{\mathrm i\theta})^me^{-\mathrm i\theta x}\,\mathbb{E}e^{\mathrm i\theta S}\,d\theta .
\]
With $|1-e^{\mathrm i\theta}|\le|\theta|$ and (i), this is at most
$\frac1{2\pi}\int_{\R}|\theta|^me^{-2V\theta^2/\pi^2}d\theta=c_mV^{-(m+1)/2}$.

(iii) Here the general bound (ii) would only give $V^{-1}$. But $n$ is next to the maximum of $\mathcal Q$, where the first
difference is small. By Darroch's theorem \cite{Darroch64}, every maximum point of $\mathcal Q$ lies in $\{n-1,n\}$. If $n$ is a maximum point, then $\mathcal Q(n+1)\le \mathcal Q(n)$ gives
$0\le\nabla \mathcal Q(n)\le-\nabla^2\mathcal Q(n+1)$. If $n-1$ is a maximum point, then likewise $|\nabla \mathcal Q(n)|\le-\nabla^2\mathcal Q(n)$. In both
cases (ii) with $m=2$ applies.

(iv) By Darroch's theorem $n$ is a maximum point of $\mathcal Q$. By Chebyshev's inequality the integers in $(n-2\sqrt V,n+2\sqrt V)$ carry
probability at least $\frac34$. There are at most $4\sqrt V+1$ of them, and none has a larger probability than $n$.
\end{proof}

\subsection{Sectors and projected overlaps}\label{app:B-sectors}

By the Bloch--Messiah theorem \eqref{eq:bcs-normal}, there are orthonormal orbitals $e_k,e_{\bar k}$ (the pair modes),
an orbital $e_0$ if $N$ is odd, occupations $s_k\in[0,1]$ and phases $\theta_k$ with
\[
  \Omega=(a_0^*)^{N-2n}\prod_k\Omega_k,\qquad\Omega_k=(u_k+v_ke^{\mathrm i\theta_k}a_k^*a_{\bar k}^*)|0\rangle,\qquad
  u_k=\sqrt{1-s_k},\ v_k=\sqrt{s_k}.
\]
Here occupied orbitals without partner are grouped into modes with $s_k=1$, and by parity at most one, $e_0$, is
left. We call $e_0$ and the empty orbitals outside the pair modes \emph{unpaired}. In this form $\alpha_\omega=\sum_ku_kv_ke^{\mathrm i\theta_k}e_k\wedge e_{\bar k}$ and
$V=\|\alpha_\omega\|^2=\sum_ks_k(1-s_k)$.

Each mode $k$ is occupied by a pair with probability $s_k$, independently of the others.
So the number of pairs in $\Omega$ is the Poisson-binomial variable $S=\sum_k\xi_k$ with $\mathbb{P}(\xi_k=1)=s_k$.
Since $\omega(\cN)=N-2n+2\,\mathbb{E}S=N$, its expectation is $\mathbb{E}S=n$, and $p=\|P_N\Omega\|^2=\mathbb{P}(S=n)$. If $V=0$, then $\Omega$
is a Slater determinant and $p=1$. If $V>0$, Lemma~\ref{lem:poisson}(iv) gives
\begin{equation}\label{eq:B-p}
  \frac1p\le\tfrac43(4\sqrt V+1).
\end{equation}

This also proves the claim of Section~\ref{sec:setting} that, among the BCS states proportional to $e^{t\cN}\Omega$,
$t\in\R$, the state $\omega$ has the largest overlap with $\Psi$. Since $P_Ne^{t\cN}\Omega=e^{tN}P_N\Omega$ and
$\|e^{t\cN}\Omega\|^2=e^{2t(N-2n)}\,\mathbb{E}e^{4tS}$, their squared overlap is $e^{4tn}p/\mathbb{E}e^{4tS}$, whose
logarithm is concave in $t$ and stationary at $t=0$ because $\mathbb{E}S=n$.

Next we find the basis vectors $\prod_{q\in J}d_q^*\Omega$ that can overlap with $P_N\Omega$. On a pair mode the
quasiparticle operators are $d_k=u_ka_k-v_ke^{\mathrm i\theta_k}a_{\bar k}^*$ and
$d_{\bar k}=u_ka_{\bar k}+v_ke^{\mathrm i\theta_k}a_k^*$. Here $d_k^*$ and $d_{\bar k}^*$ change $n_k-n_{\bar k}$ by $1$
and $-1$, and $d_k^*d_{\bar k}^*$ turns $\Omega_k$ into the orthogonal vector
$\Omega_k^\perp=(-v_ke^{-\mathrm i\theta_k}+u_ka_k^*a_{\bar k}^*)|0\rangle$. On an unpaired orbital $e_j$ the
quasiparticle operator is $a_j$ or $a_j^*$, which changes its occupation. These occupations and the $n_k-n_{\bar k}$
commute with $P_N$ and have definite values in $\Omega$, so only sets $J$ made of whole pair modes contribute. Up to a
sign, the corresponding basis vectors are the vectors $\Phi_T$ that carry $\Omega_k^\perp$ on the pair modes $k\in T$
and $\Omega_k$ on the others.

To compute $\langle P_N\Omega|\Phi_T\rangle$ we expand both vectors in the occupations
$x_k\in\{0,1\}$ of the pair modes. On a mode $k\in T$, the components of $\Omega_k$ and $\Omega_k^\perp$ with $x_k=0$
and $x_k=1$ have the overlaps $-u_kv_ke^{-\mathrm i\theta_k}$ and $u_kv_ke^{-\mathrm i\theta_k}$, that is, $u_kv_k(2x_k-1)$ up to a
phase. On the other modes the overlaps are the probabilities $\mathbb{P}(\xi_k=x_k)$. Let $\mathcal Q_T$ be the law of $\sum_{k\notin T}\xi_k$. The
projection $P_N$ requires $\sum_kx_k=n$, so if $j$ of the $m=|T|$ modes in $T$ are occupied, the other modes contribute
$\mathcal Q_T(n-j)$. Summing over the occupations in $T$ gives the alternating sum $\sum_j\binom mj(-1)^{m-j}\mathcal Q_T(n-j)$, that is,
\begin{equation}\label{eq:B-sector}
  \big|\langle P_N\Omega|\Phi_T\rangle\big|=\Big(\prod_{k\in T}u_kv_k\Big)\,\big|\nabla^m\mathcal Q_T(n)\big| .
\end{equation}
So the projected overlap of an excitation of $m$ pair modes is an $m$-th finite difference of a Poisson-binomial
law, and Lemma~\ref{lem:poisson} bounds it.

\begin{lemma}[Projected overlaps]\label{lem:B-overlaps}
Let $V>0$, $m\ge1$, and let $\zeta\in\cF$ have $2m$ quasiparticles of $\Omega$. Then
\[
  |\langle P_N\Omega|\zeta\rangle|\le p\,\tau_m\|\zeta\|,
\]
and if $m=1$, then also $\sqrt V\,|\langle P_N\Omega|\zeta\rangle|\le p\,\tau_1\|\zeta\|$. The constants $\tau_m$
depend only on $m$ and are given in the proof.
\end{lemma}

\begin{proof}
Only the component $\sum_{|T|=m}\beta_T\Phi_T$ of $\zeta$ along the vectors $\Phi_T$ contributes to
$\langle P_N\Omega|\zeta\rangle$, and
$\|\beta\|\le\|\zeta\|$. By \eqref{eq:B-sector}, the Cauchy--Schwarz inequality and
$\sum_{|T|=m}\prod_{k\in T}s_k(1-s_k)\le V^m/m!$,
\begin{equation}\label{eq:B-cs}
  |\langle P_N\Omega|\zeta\rangle|\le\|\beta\|\,\Big(\frac{V^m}{m!}\Big)^{1/2}\max_{|T|=m}|\nabla^m\mathcal Q_T(n)|
  \le\Big(\frac{V^m}{m!}\Big)^{1/2}\max_{|T|=m}|\nabla^m\mathcal Q_T(n)|\,\|\zeta\| .
\end{equation}
Suppose first that $V\ge m$. Removing $m$ modes lowers the variance by at most $m/4$, so $\mathcal Q_T$ has variance at
least $\frac34V$, and Lemma~\ref{lem:poisson}(ii) gives $|\nabla^m\mathcal Q_T(n)|\le c_m(\frac34V)^{-(m+1)/2}$. With
\eqref{eq:B-p} and $\frac43(4\sqrt V+1)\le\frac{20}3\sqrt V$, the right side of \eqref{eq:B-cs} is at most
$p\cdot5(\frac43)^{(m+3)/2}c_m\|\zeta\|/\sqrt{m!}$.

If $V<m$, the trivial bound $|\langle P_N\Omega|\zeta\rangle|\le\sqrt p\,\|\zeta\|$ and \eqref{eq:B-p} give
$|\langle P_N\Omega|\zeta\rangle|\le p\,(\frac43(4\sqrt m+1))^{1/2}\|\zeta\|$. For $m\ge2$ these two cases give the
first bound, with $\tau_m=\max\{5(\frac43)^{(m+3)/2}c_m/\sqrt{m!},(\frac43(4\sqrt m+1))^{1/2}\}$.

For the second bound, $m=1$ and $T=\{k\}$, and we gain a factor $V^{-1/2}$ from the position of the maximum of
$\mathcal Q_{\{k\}}$. If $V\ge1$, this law has expectation in $[n-1,n]$ and variance at least $\frac34V$, so
Lemma~\ref{lem:poisson}(iii) gives $|\nabla \mathcal Q_{\{k\}}(n)|\le c_2(\frac34V)^{-3/2}$. With \eqref{eq:B-cs} and
\eqref{eq:B-p}, $\sqrt V\,|\langle P_N\Omega|\zeta\rangle|$ is at most $p\|\zeta\|$ times
\[
  \sqrt V\cdot\sqrt V\cdot c_2\big(\tfrac34V\big)^{-3/2}\cdot\tfrac{20}3\sqrt V=5\big(\tfrac43\big)^{5/2}c_2 .
\]
We put $\tau_1=5(\frac43)^{5/2}c_2$. Since $c_2=\pi^{5/2}/(8\sqrt2)$, this is $\frac5{8\sqrt2}(\frac{4\pi}3)^{5/2}\approx15.87$.
If $V<1$, the trivial bound gives the factor $\sqrt V\,p^{-1/2}\le(20/3)^{1/2}<\tau_1$. The first bound for $m=1$ follows
from the second if $V\ge1$, and from the trivial bound otherwise.
\end{proof}

\subsection{Proof of Proposition~\ref*{prop:projected}}

The proof follows that of Proposition~\ref{prop:s4-expansion}, with $\Omega$ in place of $\varphi$ and
Lemma~\ref{lem:B-overlaps} in place of the Cauchy estimates. By homogeneity we may assume that all pair wave functions
have norm $1$. By \eqref{eq:s5-proj}, $\langle\Psi|w\Psi\rangle=\langle P_N\Omega|w\Omega\rangle/p$. We expand
$w=X_1\cdots X_L$, $L=2j$, around the expectations $\omega(X_l)$ as in that proof. The term without fluctuations
contributes $w(\alpha_\omega)$, and the term with the fluctuations $\hat X_l$, $l\in I$, contributes
$\prod_{l\notin I}\omega(X_l)$ times $r_I=\langle P_N\Omega|\hat X_I\Omega\rangle/p$. By Lemma~\ref{lem:s4-pair} and
\eqref{eq:bcs-alpha},
\[
  |\omega(X_l)|\le\min\big(2^{-1/2},\sqrt{V/N}\big),\qquad s_\Omega(X_l),\,o_\Omega(X_l)\le N^{-1/2}.
\]

\emph{One fluctuation.} Unlike in Proposition~\ref{prop:s4-expansion}, these terms need not vanish. If $V=0$, then
$P_N\Omega=\Omega$ and $r_{\{l\}}=0$. If $V>0$, then $\hat X_l\Omega=X_l^+\Omega$ has norm at most $N^{-1/2}$, and the
second bound of Lemma~\ref{lem:B-overlaps} gives $|r_{\{l\}}|\le\tau_1(VN)^{-1/2}$. This is not small if $V$ is small.
But we may bound one of the other factors by $|\omega(X_{l'})|\le\sqrt{V/N}$, and the remaining $L-2$ by $2^{-1/2}$
each. So each of the $2j$ terms with one fluctuation is at most $\tau_12^{-(j-1)}/N$, and together they are at most
$j\,2^{2-j}\tau_1/N$.

\emph{Several fluctuations, $|I|=n'\ge2$.} We write $\hat X_I\Omega=\sum_{m=0}^{n'}\zeta_m$, where $\zeta_m$ has $2m$
quasiparticles of $\Omega$. The term $\zeta_0$ is a multiple of $\Omega$, so $|\langle P_N\Omega|\zeta_0\rangle|=p\|\zeta_0\|$.
For $m\ge1$, Lemma~\ref{lem:B-overlaps} gives $|\langle P_N\Omega|\zeta_m\rangle|\le p\,\tau_m\|\zeta_m\|$ if $V>0$, and
these terms vanish if $V=0$. With $\tau_0=1$, the Cauchy--Schwarz inequality and \eqref{eq:s4-sector},
\[
  |r_I|\le\sum_{m=0}^{n'}\tau_m\|\zeta_m\|\le\Big(\sum_{m=0}^{n'}\tau_m^2\Big)^{1/2}\|\hat X_I\Omega\|
  \le\Big(\sum_{m=0}^{n'}\tau_m^2\Big)^{1/2}\big(\tfrac32\big)^{n'}(2n'-1)!!\,N^{-n'/2}.
\]
For $n'=2$ an exact split gives a better constant:
$\hat X_1\hat X_2\Omega=X_1^+X_2^+\Omega+X_1^0X_2^+\Omega+X_1^-X_2^+\Omega$, with norms at most $\sqrt2N^{-1}$, $2N^{-1}$
and $N^{-1}$ by the bounds in the proof of Lemma~\ref{lem:s4-sector}, applied to the two-quasiparticle vector
$X_2^+\Omega$. Since $\sqrt2\,\tau_2\le\tau_1$, this gives $|r_I|\le(1+3\tau_1)N^{-1}$. So
$|r_I|\le\sigma'_{n'}N^{-n'/2}$, where $\sigma'_2=1+3\tau_1$ and
$\sigma'_{n'}=(\sum_{m=0}^{n'}\tau_m^2)^{1/2}(\frac32)^{n'}(2n'-1)!!$ for $n'\ge3$.

Since $\prod_{l\notin I}|\omega(X_l)|\le2^{-(L-n')/2}$ and there are $\binom L{n'}$ sets of size $n'$, adding up the
terms with one and with several fluctuations gives the bound $K'_j(N)/N$, where
\[
  K'_j(N):=j\,2^{2-j}\tau_1+\sum_{n'=2}^{2j}\binom{2j}{n'}2^{-\frac{2j-n'}2}\,\sigma'_{n'}\,N^{1-\frac{n'}2},\qquad C'_{2j}:=K'_j(1).
\]
For instance $K'_1(N)=1+5\tau_1$.\hfill$\square$

\subsection{The one-particle density matrix}\label{app:B-shift}

This subsection is needed only for the one-body term in Corollary~\ref{cor:ghf} (Section~\ref{sec:s5-ghf}). The
projection changes the occupation of the pair mode $k$ from $s_k$ to the conditional probability
$s_k^\sharp=\mathbb{P}(\xi_k=1\,|\,S=n)$. Let $\omega^\sharp$ be the BCS state with the pair modes, unpaired orbitals and phases of $\omega$ and occupations $s_k^\sharp$. This state does not depend on the choice of the normal form, since $s_k^\sharp$ depends only on $s_k$ and the multiset of the other occupations, and $s_k^\sharp=s_k$ if
$s_k\in\{0,1\}$.

\begin{lemma}[Shifted BCS state]\label{lem:shift}
Let $\omega\in\cG_N$.
\begin{enumerate}[label=(\roman*)]
\item $\omega^\sharp\in\cG_N$, and the one-particle density matrix of $\Psi_\omega$ is exactly $\gamma_{\omega^\sharp}$.
\item With $V=\|\alpha_\omega\|^2$, $|s_k^\sharp-s_k|\le\tau_1s_k(1-s_k)/\max(V,1)$. Hence $\|\gamma_\omega-\gamma_{\omega^\sharp}\|_1\le2\tau_1$.
\end{enumerate}
\end{lemma}

\begin{proof}
(i) The $s_k^\sharp$ are the occupation probabilities of the modes, given that there are $n$ pairs, so $\sum_ks_k^\sharp=n$
and $\omega^\sharp\in\cG_N$. To find the one-particle density matrix of $\Psi$, consider the unitaries
$e^{\mathrm i\theta(n_k-n_{\bar k})}$ and $e^{\mathrm i\theta n_j}$ with $j$ unpaired. They commute with $P_N$ and leave $\Omega$
invariant up to phases, so they leave the state $\Psi$ invariant. In the basis of the normal form, every off-diagonal operator $a_i^*a_j$ picks up a nontrivial phase under one of them, so its expectation in $\Psi$
vanishes. On the diagonal, $\langle\Psi|n_k\Psi\rangle=\langle\Psi|n_{\bar k}\Psi\rangle=s_k^\sharp$, and the unpaired orbitals keep their occupations.

(ii) If $V=0$, every $s_k$ is $0$ or $1$, and $s_k^\sharp=s_k$. Let $V>0$, and let $\mathcal Q_{\{k\}}$ be the law of $S-\xi_k$. Conditioning on $\xi_k$ gives
\[
  p=s_k\mathcal Q_{\{k\}}(n-1)+(1-s_k)\mathcal Q_{\{k\}}(n),\qquad s_k^\sharp=\frac{s_k\mathcal Q_{\{k\}}(n-1)}p,
\]
and subtracting, $s_k^\sharp-s_k=-s_k(1-s_k)\nabla \mathcal Q_{\{k\}}(n)/p$.
If $V\ge1$, Lemma~\ref{lem:poisson}(iii) and \eqref{eq:B-p} give $|\nabla \mathcal Q_{\{k\}}(n)|/p\le\tau_1/V$, as in the proof of Lemma~\ref{lem:B-overlaps}. If $V<1$, then $|\nabla \mathcal Q_{\{k\}}(n)|/p\le1/p\le\frac{20}3\le\tau_1$ by \eqref{eq:B-p}. This is the bound on $s_k^\sharp-s_k$.
Since $\gamma_\omega$ and $\gamma_{\omega^\sharp}$ are diagonal in the same basis, summing it over $k$ and $\bar k$ gives
the trace norm.
\end{proof}

\subsection{Reverse inclusion and odd particle number}

\begin{proof}[Proof of Lemma~\ref{lem:reverse}]
Put $V=\|\alpha\|^2$ and $n=N/2$, an integer since $N$ is even. If $V<1$, take a Slater determinant. Otherwise write
$\alpha=\sum_{k\le K}\lambda_ke^{\mathrm i\theta_k}e_k\wedge e_{\bar k}$ with $K=\lfloor\dim\cH/2\rfloor$ pair modes,
some of which may have $\lambda_k=0$. Then $K\ge N$, since $\dim\cH\ge2N$. Let
$s_k^\pm=\frac12(1\pm\sqrt{1-4\lambda_k^2})$. Then $\sum_ks_k^-\le n$ because
$\alpha\in\cA_N$, and $\sum_ks_k^+=K-\sum_ks_k^-\ge n$. Switching from $s_k^-$ to $s_k^+$ one mode at a time changes the
sum by at most $1$ per step, so some choice $s_k\in\{s_k^-,s_k^+\}$ has $\delta:=n-\sum_ks_k\in[0,1)$. Put
$s'_k=s_k+\delta\lambda_k^2/V$. Then $\sum_ks'_k=n$, and $s'_k\le1$ since $1-s_k\ge s_k^-\ge\lambda_k^2$ and
$\delta<1\le V$. Let $\omega$ be the BCS state with occupations $s'_k$ and phases $\theta_k$ on the pair modes
$(e_k,e_{\bar k})$. It has $2\sum_ks'_k=N$ particles on average and even parity, so $\omega\in\cG_N$. If $\lambda_k>0$, then
$|\sqrt{s'_k(1-s'_k)}-\lambda_k|\le|s'_k-s_k|/\lambda_k=\delta\lambda_k/V$, and if $\lambda_k=0$, both amplitudes
vanish on the mode $k$. So
$\|\alpha_\omega-\alpha\|\le\delta V^{-1/2}\le\|\alpha\|^{-1}\le\|\alpha\|$, since $\delta<1\le V$.
\end{proof}

\emph{Odd $N$: proof of Remark~\ref{rem:s5-odd}.} Let $N\ge3$ be odd, $2N-1\le M=\dim\cH<\infty$, and let $\alpha$ be a
maximizer of $H$ over $\cA_N$. As $s_-$ is convex with $s_-(0)=0$, the scaled amplitude $\alpha'=(1-\frac1N)\alpha$
lies in $\cA_{N-1}$, which changes the pair value of a monomial of degree $2j$ by at most $2j/N$. For an orthonormal
basis $(f_i)_{i\le M}$ let $P_i$ be the projection onto $f_i^\perp$ and $\alpha_i=(P_i\otimes P_i)\alpha'$. Compression
does not increase paired singular values and $s_-$ is increasing, so $\alpha_i\in\cA_{N-1}(f_i^\perp)$, and Lemma~\ref{lem:reverse} in $f_i^\perp$, of dimension at least $2(N-1)$, gives $\omega'_i\in\cG_{N-1}(f_i^\perp)$. The
state $\omega_i$ with Fock vector $a^*(f_i)\Omega'_i$ lies in $\cG_N$ and has the amplitude of $\omega'_i$.

It remains to bound the cost of the compression. Let $G$ and $A$ be the coefficient matrices of a pair wave function $g$ and of $\alpha'$. Then $|\langle g|\alpha'-\alpha_i\rangle|\le\|Gf_i\|\|Af_i\|$, since only row and column
$i$ enter, and $\sum_i\|Gf_i\|\|Af_i\|\le\|G\|_2\|A\|_2=2\|g\|\|\alpha'\|$. So, as in
Lemma~\ref{lem:s5-lipschitz}, the compression costs on average at most $2j/M\le2j/N$, and the reverse inclusion
$4j/N$. With the scaling this is $8j/N$ per monomial of degree $2j$. Since
$\lambda_{\max}(H_N)\ge\frac1M\sum_i\langle\Psi_{\omega_i}|H_N\Psi_{\omega_i}\rangle$, Proposition~\ref{prop:projected}
completes the proof as for even $N$. If $\dim\cH=\infty$, apply this in $\Pi_m\cH$ with $\dim\Pi_m\cH\ge2N-1$, as in
the proof of Proposition~\ref{prop:variational}.
\appsection{Optimality of the rate}\label{app:optimal}

We prove the claims of Remark~\ref{rem:optimal}. Let $N=2n$, and let $g_{\rm Y}$ be as in the example of Section~\ref{sec:setting}, with
$m\ge N$ pair modes. Then $B(g_{\rm Y})$ is $m^{-1/2}$ times the lowering operator of a quasi-spin
\cite{Anderson58,Kerman61}, and the state of the example, a Dicke state \cite{Dicke54}, has
$\langle b^*(g_{\rm Y})b(g_{\rm Y})\rangle=n(m-n+1)/(Nm)$. Every BCS state with $N$ particles on average has
$|\langle g_{\rm Y}|\alpha_\omega\rangle|^2/N\le n(m-n)/(Nm)$, which is smaller by $1/(2m)$. To see this, note that by the normal form
\eqref{eq:bcs-normal} the paired singular values of $\alpha_\omega$ are $\sqrt{s_k(1-s_k)}$ with $\sum_ks_k\le n$. Von
Neumann's trace inequality gives $|\langle g_{\rm Y}|\alpha_\omega\rangle|\le m^{-1/2}\sum_{k\le m}\sqrt{s_k(1-s_k)}$, and by
concavity this is at most $\sqrt{m\bar s(1-\bar s)}$, where $\bar s=m^{-1}\sum_{k\le m}s_k\le n/m\le\frac12$. For $m=2N$
the difference is $1/(4N)$, and no measure on $\cG_N$ can make up for it, so the rate $1/N$ in Theorem~\ref{thm:dF}(i) cannot be improved. The Dicke state is a projected BCS state, so the same holds for Theorem~\ref{thm:dF}(ii).

\appsection{Pair condensates in operator norm}\label{app:opnorm}

We prove Theorems~\ref{thm:opnorm} and~\ref{thm:yang}. Throughout this appendix $k\ge1$ is fixed, $C$ denotes a
constant that depends only on $k$ and may change from line to line, and $\|X\|_{(n)}$ is the norm of an operator $X$
restricted to $\wedge^n\cH$. For an orthonormal basis $(e_i)$ and ordered $j$-tuples $I=(i_1<\dots<i_j)$ let $a^*_I=a^*_{i_1}\cdots a^*_{i_j}$, $a_I=(a_I^*)^*$ and $e_I=a_I^*|0\rangle$. For $\Phi\in\wedge^j\cH$ let
$A^*(\Phi)=\sum_I\langle e_I|\Phi\rangle a_I^*$, the creation operator of degree $j$ with $A^*(\Phi)|0\rangle=\Phi$, so that $A^*(g)=B^*(g)$ for pairs, and let $A(\Phi)=A^*(\Phi)^*$. Then
$\langle\Phi|\gamma^{(j)}_\rho|\Phi\rangle=\Tr\rho A^*(\Phi)A(\Phi)$. For an operator $Z$ on $\wedge^j\cH$ let
$\dG^{(j)}(Z)=\sum_{I,J}\langle e_I|Z|e_J\rangle a_I^*a_J$. Then $\dG^{(j)}(|\Phi\rangle\langle\Psi|)=A^*(\Phi)A(\Psi)$,
the map $Z\mapsto\dG^{(j)}(Z)$ is linear and preserves positivity, and $\Tr\rho\,\dG^{(j)}(Z)=\Tr\gamma^{(j)}_\rho Z$.

\emph{Strategy.} As in Section~\ref{sec:proof-dF}, duality reduces \eqref{eq:opnorm} to an eigenvalue bound. For
hermitian $\Theta$ on $\wedge^{2k}\cH$ put $H_\Theta=N^{-k}\dG^{(2k)}(\Theta)$. We need
\begin{equation}\label{eq:op-goal}
  \lambda_{\max}\big(H_\Theta|_{\wedge^N\cH}\big)\le\sup_{\omega\in\cG_N}N^{-k}\langle p_\omega|\Theta|p_\omega\rangle+C\|\Theta\|_1N^{-1/2}.
\end{equation}
If $\Theta=|\Pi\rangle\langle \Pi|$ for a product $\Pi=B^*(g_1)\cdots B^*(g_k)|0\rangle$, then $H_\Theta=w^*w$ with the monomial
$w=b(g_1)\cdots b(g_k)$, and Theorem~\ref{thm:eigen} gives \eqref{eq:op-goal} with the better error $O(1/N)$. For
$\Theta=|\Phi\rangle\langle\Phi|$ with a general $\Phi=\sum_sc_s\Pi_s$ it gives the error $CR^2/N$ with
$R=\sum_s|c_s|$, which is useless when $\Phi$ is spread over many products (Section~\ref{sec:ideas}). We deal with
this in three steps.
\begin{enumerate}[label=(\arabic*)]
\item \emph{Splitting} (Lemma~\ref{lem:op-split}). Every unit vector $\Phi$ is the sum of a part $\Phi'$ with
  $R\le\sqrt N$ and a part $\Phi''$ whose overlap with every product of unit pair wave functions is at most $N^{-1/2}$.
\item \emph{Few products} (Proposition~\ref{prop:op-grouped}). For $\Phi'$ the error $R^2/N$ is still of order one.
  But in the expansion of Section~\ref{sec:proof-eigen} applied to $N^{-k}A^*(\Phi')A(\Phi')$, the main error term is
  the expectation of one factor times a fluctuation of order $R/N$ of the other. The expectation of $N^{-k/2}A(\Phi')$ in a BCS
  state $\varphi$ is exactly $N^{-k/2}\langle\Phi'|p_\varphi\rangle$, which is bounded, so the error is of order
  $R/N\le N^{-1/2}$.
\item \emph{Small overlaps} (Proposition~\ref{prop:op-yang}). For $\Phi''$ the operator
  $\dG^{(2k)}(|\Phi''\rangle\langle\Phi''|)$ is of order $N^{k-1}$ on $\wedge^N\cH$, one order below Yang's bound, so the
  cross terms between $\Phi'$ and $\Phi''$ are of order $N^{-1/2}$. The bound follows from a hierarchy of Yang-type
  bounds, obtained by normal ordering and induction on $k$. The induction uses steps (1) and (2).
\end{enumerate}

\subsection{Products of pairs}

For pair wave functions $g_1,\dots,g_k\in\wedge^2\cH$ we call the vector
$\Pi(g_1,\dots,g_k)=B^*(g_1)\cdots B^*(g_k)|0\rangle$ a \emph{product}. By
Lemma~\ref{lem:bcs-pairops}, $\|\Pi(g_1,\dots,g_k)\|\le\sqrt{k!}\prod_i\|g_i\|$. The \emph{injective norm} of
$\Phi\in\wedge^{2k}\cH$ is its largest overlap with a product of unit pair wave functions,
\[
  \|\Phi\|_\vee=\sup\big\{|\langle \Pi(g_1,\dots,g_k)|\Phi\rangle|:\|g_1\|=\dots=\|g_k\|=1\big\}\le\sqrt{k!}\,\|\Phi\|,
\]
and for $Z\ge0$ on $\wedge^{2k}\cH$ we put $\|Z\|_\vee=\sup\langle \Pi|Z|\Pi\rangle$ over the same products. For $k=1$
these are the usual norms. A \emph{product representation} of $\Phi$ is a finite sum $\Phi=\sum_sc_s\Pi_s$ with products
$\Pi_s$ of unit pair wave functions, and $R=\sum_s|c_s|$ is its weight. Recall that $p_\alpha=B^*(\alpha)^k|0\rangle/k!$. If $\alpha\ne0$, then
$p_\alpha=\|\alpha\|^k\Pi(\alpha/\|\alpha\|,\dots,\alpha/\|\alpha\|)/k!$, so for
$\|\alpha\|^2\le N/2$
\begin{equation}\label{eq:op-class}
  |\langle\Phi|p_\alpha\rangle|\le\frac{(N/2)^{k/2}}{k!}\|\Phi\|_\vee,\qquad
  \langle p_\alpha|Z|p_\alpha\rangle\le\frac{(N/2)^k}{k!^2}\|Z\|_\vee .
\end{equation}
The next lemma is an analogue of the weak regularity lemma of graph theory
\cite{FriezeKannan99,LovaszSzegedy07}, with a similar proof.

\begin{lemma}[Splitting]\label{lem:op-split}
For $\Phi\in\wedge^{2k}\cH$ and $\sigma>0$ there is a decomposition $\Phi=\Phi'+\Phi''$ with $\|\Phi''\|_\vee\le \sigma$,
$\|\Phi''\|\le\|\Phi\|$, $\|\Phi'\|\le2\|\Phi\|$, and a product representation of $\Phi'$ of weight at most
$\|\Phi\|^2/\sigma$.
\end{lemma}

\begin{proof}
Start with $\Phi''=\Phi$. As long as some product $\Pi$ of unit pair wave functions has $|\langle \Pi|\Phi''\rangle|>\sigma$,
replace $\Phi''$ by its projection orthogonal to $\Pi$, that is, subtract $c\Pi$ with $c=\langle \Pi|\Phi''\rangle/\|\Pi\|^2$.
This lowers $\|\Phi''\|^2$ by $\delta=|\langle \Pi|\Phi''\rangle|^2/\|\Pi\|^2>\sigma^2/k!$, so the procedure stops, and
$|c|=\delta/|\langle \Pi|\Phi''\rangle|<\delta/\sigma$. The numbers $\delta$ add up to at most $\|\Phi\|^2$, so the
coefficients of $\Phi'=\Phi-\Phi''$ add up to at most $\|\Phi\|^2/\sigma$. Each step is an orthogonal projection, so $\|\Phi''\|\le\|\Phi\|$ and $\|\Phi'\|\le2\|\Phi\|$.
\end{proof}

\subsection{Grouped expectations}

For a vector $\Phi$ with a product representation we expand $N^{-k/2}A(\Phi)$ around its expectation in a BCS state
$\varphi$, as in Section~\ref{sec:proof-eigen}. The new feature is that the expectations of the products are added up
over the representation before they are estimated. By part (i) of the next lemma, this sum is
$N^{-k/2}\langle\Phi|p_{\alpha_\varphi}\rangle$, which does not depend on the representation and is bounded even when
the weight is large. Part (ii) does the same for the terms with one fluctuation.

\begin{lemma}[Products at a BCS state]\label{lem:op-exchange}
Let $\varphi$ be a BCS state with pair amplitude $\alpha$.
\begin{enumerate}[label=(\roman*)]
\item For every $\Phi\in\wedge^{2k}\cH$, $\varphi(A(\Phi))=\langle\Phi|p_\alpha\rangle$.
\item Let $\dim\cH<\infty$ and $\varphi\in\cG_N$, and let $g_1,\dots,g_k,u\in\wedge^2\cH$ be unit vectors and
  $\Pi=\Pi(g_1,\dots,g_k)$. Then
  \[
    \Big|\frac{\langle \Pi|B^*(\alpha)^{k-1}B^*(u)|0\rangle}{(k-1)!}-\sum_{l=1}^k\langle g_l|u\rangle\prod_{i\ne l}\langle g_i|\alpha\rangle\Big|\le CN^{\frac{k-2}2}.
  \]
\end{enumerate}
\end{lemma}

\begin{proof}
(i) Both sides are antilinear in $\Phi$, so let $\Phi=a_{i_1}^*\cdots a_{i_{2k}}^*|0\rangle$. Then
$A(\Phi)=a_{i_{2k}}\cdots a_{i_1}$. By Wick's theorem its expectation in $\varphi$ is the Pfaffian of the antisymmetric
$2k\times2k$ matrix with entries $\varphi(a_{i_{l'}}a_{i_l})=\mathsf A_{i_li_{l'}}$, where $\mathsf A$ is the coefficient
matrix of $\alpha$. This Pfaffian is also the coefficient of $a^*_{i_1}\cdots a^*_{i_{2k}}|0\rangle$ in
$B^*(\alpha)^k|0\rangle/k!$.

(ii) The function $f(\alpha')=\langle \Pi|p_{\alpha'}\rangle-\prod_i\langle g_i|\alpha'\rangle$ is a homogeneous polynomial of
degree $k$ in $\alpha'\in\wedge^2\cH$. If the coefficient matrix of $\alpha'$ has operator norm at most $\frac12$, then
$\alpha'$ is the pair amplitude of a BCS state $\varphi'$, by \eqref{eq:bcs-normal}, and by (i) $f(\alpha')$ is the
difference between $\varphi'(B(g_k)\cdots B(g_1))$ and $\prod_i\varphi'(B(g_i))$. By Lemma~\ref{lem:s4-pair}, $s_{\varphi'}$
and $o_{\varphi'}$ of $B(g_i)$ are at most $1$, and $|\varphi'(B(g_i))|\le\|\alpha'\|$, so \eqref{eq:s4-classical} gives
\[
  |f(\alpha')|\le\sum_{n=2}^k\binom kn \kappa_n\,\|\alpha'\|^{k-n}.
\]
Let $|z|=1$. The coefficient matrix of $\alpha$ has operator norm at most $\frac12$, by \eqref{eq:bcs-normal}, and
that of $u$ has operator norm at most $\|u\|=1$. So this bound applies to $(\alpha+zu)/3$, whose norm is at most
$\sqrt N$ because $\|\alpha\|^2\le N/2$. By homogeneity, $|f(\alpha+zu)|\le CN^{(k-2)/2}$. Now
$f(\alpha+zu)$ is a polynomial in $z$, and its derivative at $z=0$ is the difference in (ii). Cauchy's
estimate on the unit circle completes the proof.
\end{proof}

\begin{proposition}[Grouped expectations]\label{prop:op-grouped}
Let $\dim\cH<\infty$, let $\psi\in\wedge^N\cH$ be a unit vector, and $\varphi,\eta,\chi$ as in
Lemma~\ref{lem:s4-thouless}. Let $\Phi\in\wedge^{2k}\cH$ have norm at most $2$ and a product representation of weight
at most $\sqrt N$, like the part $\Phi'$ of a unit vector in Lemma~\ref{lem:op-split} with $\sigma=N^{-1/2}$. Put
$W=N^{-k/2}A(\Phi)$ and $\mathsf a=N^{-k/2}\langle\Phi|p_\varphi\rangle$. Then
\[
  \frac{|\langle\chi|W^*W\varphi\rangle|}\eta+\big|\langle\varphi|W^*W\varphi\rangle-|\mathsf a|^2\big|
  \le C\Big(\frac1N+\frac{|\mathsf a|}{\sqrt N}\Big).
\]
\end{proposition}

\begin{proof}
Let $\alpha=\alpha_\varphi$, $\beta(g)=\varphi(b(g))=N^{-1/2}\langle g|\alpha\rangle$ and
$\hat b(g)=b(g)-\beta(g)$, which is antilinear in $g$. By Lemma~\ref{lem:s4-thouless}(iv), $\varphi\in\cG_N$, so
Lemma~\ref{lem:s4-pair} gives $|\beta(g)|\le\|g\|/\sqrt2$, and $s_\varphi,o_\varphi$ of $\hat b(g)$ and $\hat b(g)^*$ are
at most $\|g\|N^{-1/2}$.

\emph{The expansion.} Let $\Phi=\sum_sc_s\Pi(g_{s,1},\dots,g_{s,k})$ with unit vectors $g_{s,i}$ and
$R=\sum_s|c_s|\le\sqrt N$. Then $W=\sum_s\overline{c_s}\,b(g_{s,1})\cdots b(g_{s,k})$, and
$\varphi(W)=\mathsf a$ by Lemma~\ref{lem:op-exchange}(i). We write each factor as $\beta+\hat b$ and expand. The factors
commute and $\hat b$ is antilinear, so the terms with one fluctuating factor add up to $\hat b(x)$, with
\[
  x=\sum_sc_s\sum_l\prod_{i\ne l}\overline{\beta(g_{s,i})}\,g_{s,l}.
\]
The terms with at least two fluctuating factors form an operator $V$, in which each product $\hat b_I$ of the
$\hat b(g_{s,i})$, $i\in I$, is replaced by $\hat b_I-\varphi(\hat b_I)$. Then $\varphi(V)=\varphi(\hat b(x))=0$, so
$W=\mathsf a+\hat b(x)+V$. Since $|\beta|\le1$, the terms of $V$ with $|I|=n$ have coefficients adding up to at most
$\binom knR$, and by \eqref{eq:s4-mean} each constant $\varphi(\hat b_I)$ is at most $\kappa_nN^{-n/2}$.

\emph{The linear fluctuation.} For a unit vector $u$, $\langle u|x\rangle$ is $N^{-(k-1)/2}$ times the complex
conjugate of $\sum_s\overline{c_s}\sum_l\langle g_{s,l}|u\rangle\prod_{i\ne l}\langle g_{s,i}|\alpha\rangle$.
Lemma~\ref{lem:op-exchange}(ii) replaces this sum, up to $CRN^{(k-2)/2}$, by
$\langle\Phi|B^*(\alpha)^{k-1}B^*(u)|0\rangle/(k-1)!$, which is at most
$C\|\Phi\|N^{(k-1)/2}$ in modulus by Lemma~\ref{lem:bcs-pairops}. Hence $\|x\|\le C(\|\Phi\|+RN^{-1/2})\le C$.

\emph{The overlap with $\chi$.} Applied to $\varphi$, the terms of $W^*W$ that consist of $|\mathsf a|^2$, or of an
expectation and $\hat b(x)$ or $\hat b(x)^*$, give a multiple of $\varphi$ or two-quasiparticle vectors, which are
orthogonal to $\chi$. The other terms have at least two fluctuations, where a constant $\varphi(\hat b_I)$ counts as
$|I|$ of them, so Lemma~\ref{lem:s4-thouless}(iii) applies, with $\eps=\|x\|N^{-1/2}$ for $\hat b(x)$ and $\hat b(x)^*$
and $\eps=N^{-1/2}$ otherwise. The terms $\hat b(x)^*\hat b(x)$, an expectation with $V$ or $V^*$, $\hat b(x)^*V$ and
$V^*\hat b(x)$, and $V^*V$ give, in this order,
\[
  \frac{|\langle\chi|W^*W\varphi\rangle|}\eta\le\frac{\|x\|^2}N+\frac{C|\mathsf a|R}N+\frac{CR\|x\|}{N^{3/2}}
  +\frac{CR^2}{N^2}\le C\Big(\frac1N+\frac{|\mathsf a|}{\sqrt N}\Big).
\]

\emph{The expectation in $\varphi$.} Since $\hat b(x)\varphi$ and $V\varphi$ are orthogonal to $\varphi$,
\[
  \langle\varphi|W^*W\varphi\rangle-|\mathsf a|^2=\|(\hat b(x)+V)\varphi\|^2\le\frac{2\|x\|^2}N+\frac{CR^2}{N^2}\le\frac CN,
\]
because Lemma~\ref{lem:s4-pair} gives $\|\hat b(x)\varphi\|\le\|x\|N^{-1/2}$, and
\eqref{eq:s4-sector} gives $\|V\varphi\|\le CR/N$, since
$\|(\hat b_I-\varphi(\hat b_I))\varphi\|\le\|\hat b_I\varphi\|$.
\end{proof}

\subsection{A hierarchy of Yang bounds}

Yang's bound says that $\|A(\Phi)\|_{(n)}^2$ is at most of order $n^k$ for unit $\Phi\in\wedge^{2k}\cH$. We need that
only the overlaps of $\Phi$ with products contribute at this order, and that the rest is of order $n^{k-1}$.
The tool is the normal ordering of $A(\Phi)A^*(\Phi)$.
\begin{lemma}[Normal ordering]\label{lem:op-normal}
Let $\Phi\in\wedge^\ell\cH$, $\ell\ge1$. Then
\[
  A(\Phi)A^*(\Phi)=\sum_{j=0}^\ell(-1)^j\,\dG^{(j)}(Z_j),\qquad
  Z_j=\sum_I|A(e_I)\Phi\rangle\langle A(e_I)\Phi|,
\]
where $I$ runs over the ordered $(\ell-j)$-tuples, $Z_\ell=|\Phi\rangle\langle\Phi|$ and $Z_0=\|\Phi\|^2$.
Each $Z_j$ is positive, and $\Tr Z_j=\binom\ell j\|\Phi\|^2$. If $\ell=2k$, then $\|Z_{2k-2}\|_\vee\le\|\Phi\|_\vee^2$.
\end{lemma}

\begin{proof}
By Wick's theorem, $A(\Phi)A^*(\Phi)$ is the sum over $q$ of the terms in which $q$ of its $\ell$ annihilators are
contracted with $q$ of its $\ell$ creators. Summing over the contracted indices gives
$\sum_IA^*(A(e_I)\Phi)A(A(e_I)\Phi)=\dG^{(\ell-q)}(Z_{\ell-q})$, with $I$ over the ordered $q$-tuples, and
bringing the remaining $\ell-q$ annihilators to the right of the remaining $\ell-q$ creators gives the sign
$(-1)^{(\ell-q)^2}=(-1)^{\ell-q}$. The trace of $Z_j$ is $\langle\Phi|\dG^{(\ell-j)}(\1)\Phi\rangle$, and
$\dG^{(\ell-j)}(\1)=\binom{\cN}{\ell-j}$. For a product $\Pi$ of $k-1$ unit pair wave functions,
$\langle \Pi|Z_{2k-2}|\Pi\rangle=\sum_I|\langle B^*(e_I)\Pi|\Phi\rangle|^2$ with $I$ over the ordered pairs. This is
$\|v\|^2$ for the vector $v\in\wedge^2\cH$ with $\langle e_I|v\rangle=\langle B^*(e_I)\Pi|\Phi\rangle$, and
$\|v\|=\sup_{\|u\|=1}|\langle B^*(u)\Pi|\Phi\rangle|\le\|\Phi\|_\vee$.
\end{proof}

For $\ell=2$ this is the commutator $[B(g),B^*(g)]=\|g\|^2-\dG(K_{gg})$ of Appendix~\ref{app:bcs}. For $\ell=2k$ the
term with $j=2k$ is $A^*(\Phi)A(\Phi)$ and the terms with odd $j$ are negative operators, so on every $\wedge^m\cH$
\begin{equation}\label{eq:op-AAstar}
  A(\Phi)A^*(\Phi)\le A^*(\Phi)A(\Phi)+\sum_{i=0}^{k-1}\dG^{(2i)}(Z_{2i}).
\end{equation}

\begin{proposition}[Yang hierarchy]\label{prop:op-yang}
For every $k\ge1$, every $n$ and every positive trace-class operator $Z$ on $\wedge^{2k}\cH$,
\begin{equation}\label{eq:op-yang}
  \|\dG^{(2k)}(Z)\|_{(n)}\le C\big(n^k\|Z\|_\vee+n^{k-1}\Tr Z\big),
\end{equation}
and in particular $\|A(\Phi)\|_{(n)}^2\le C(n^k\|\Phi\|_\vee^2+n^{k-1}\|\Phi\|^2)$ for $\Phi\in\wedge^{2k}\cH$.
\end{proposition}

\begin{proof}
Let (Y$^{\rm op}_k$) denote the bound \eqref{eq:op-yang} and (Y$_k$) its special case for
$Z=|\Phi\rangle\langle\Phi|$. We use induction on $k$. The normal ordering reduces (Y$_k$) to (Y$^{\rm op}_i$) with
$i<k$. For (Y$^{\rm op}_k$), Lemma~\ref{lem:op-split} splits the eigenvectors of $Z$ into parts with small injective
norm, bounded by (Y$_k$), and parts with product representations, bounded by Proposition~\ref{prop:op-grouped}. We may
assume $2k\le n\le\dim\cH$, since otherwise $\dG^{(2k)}(Z)=0$ on $\wedge^n\cH$.

For $k=1$, Theorem~\ref{thm:dF}(i) and (iii) at particle number $n$ give, as in Remark~\ref{rem:gamma2},
$\gamma^{(2)}_\rho\le\int|\alpha\rangle\langle\alpha|\,d\mu+2$ with $\|\alpha\|^2\le n/2$ on the support of $\mu$. This is
(Y$^{\rm op}_1$), since $\|Z\|_\vee=\|Z\|_\op$ for $k=1$. Now let $k\ge2$, and assume (Y$^{\rm op}_i$) for all $i<k$.

\emph{Proof of (Y$_k$).} Let $\Phi\in\wedge^{2k}\cH$ and $\tilde n\ge2k$. By \eqref{eq:op-AAstar},
\[
  \|A(\Phi)\|_{(\tilde n)}^2=\|A(\Phi)A^*(\Phi)\|_{(\tilde n-2k)}
  \le\|A(\Phi)\|_{(\tilde n-2k)}^2+\sum_{i=0}^{k-1}\|\dG^{(2i)}(Z_{2i})\|_{(\tilde n-2k)}.
\]
For $i=k-1$, (Y$^{\rm op}_{k-1}$) and Lemma~\ref{lem:op-normal} bound the term by
$C(\tilde n^{k-1}\|\Phi\|_\vee^2+\tilde n^{k-2}\|\Phi\|^2)$. For $i=0$ the term is $\|\Phi\|^2$. For $1\le i\le k-2$,
(Y$^{\rm op}_i$) and $\|Z_{2i}\|_\vee\le i!\,\Tr Z_{2i}$ bound the term by $C\tilde n^i\Tr Z_{2i}\le C\tilde n^{k-2}\|\Phi\|^2$.
So each step from $\tilde n$ to $\tilde n-2k$ adds at most $C(n^{k-1}\|\Phi\|_\vee^2+n^{k-2}\|\Phi\|^2)$. Iterating
from $\tilde n=n$ down to $\tilde n<2k$, where $A(\Phi)=0$, takes at most $n/(2k)$ steps, which gives (Y$_k$).

\emph{Proof of (Y$^{\rm op}_k$).} Let $\dim\cH<\infty$. The case $\dim\cH=\infty$ follows
by compression to finite-dimensional subspaces, as in Lemma~\ref{lem:s5-eigenbound}(b). Let
$Z=\sum_rt_r|\Phi_r\rangle\langle\Phi_r|$ with $t_r\ge0$ and orthonormal $\Phi_r$. Split each $\Phi_r$ by
Lemma~\ref{lem:op-split} with $\sigma=n^{-1/2}$, so that $\|\Phi''_r\|_\vee\le n^{-1/2}$ and $\Phi'_r$ has a product
representation of weight at most $\sqrt n$. Let $Z'$ and $Z''$ be the corresponding sums over $\Phi'_r$ and
$\Phi''_r$. Since $|x+y\rangle\langle x+y|\le2|x\rangle\langle x|+2|y\rangle\langle y|$ and $\dG^{(2k)}$ preserves
positivity, $\|\dG^{(2k)}(Z)\|_{(n)}\le2\|\dG^{(2k)}(Z')\|_{(n)}+2\|\dG^{(2k)}(Z'')\|_{(n)}$. By (Y$_k$),
$\|\dG^{(2k)}(Z'')\|_{(n)}\le\sum_rt_r\|A(\Phi''_r)\|_{(n)}^2\le Cn^{k-1}\Tr Z$.

For $Z'$, let $\psi\in\wedge^n\cH$ be an eigenvector of $\dG^{(2k)}(Z')$ for its largest eigenvalue, and
$\varphi,\eta,\chi$ as in Lemma~\ref{lem:s4-thouless}, so that $\varphi\in\cG_n$. As in \eqref{eq:s4-basic}, the
eigenvalue is $\langle\varphi|\dG^{(2k)}(Z')\varphi\rangle+\langle\chi|\dG^{(2k)}(Z')\varphi\rangle/\eta$. So
Proposition~\ref{prop:op-grouped} at particle number $n$, applied to each $\Phi'_r$, gives
\[
  n^{-k}\|\dG^{(2k)}(Z')\|_{(n)}\le\sum_rt_r\Big(|\mathsf a_r|^2+\frac Cn+\frac{C|\mathsf a_r|}{\sqrt n}\Big),\qquad
  \mathsf a_r=n^{-k/2}\langle\Phi'_r|p_\varphi\rangle .
\]
By \eqref{eq:op-class}, $\sum_rt_r|\mathsf a_r|^2=n^{-k}\langle p_\varphi|Z'|p_\varphi\rangle\le\|Z'\|_\vee$, and then
the Cauchy--Schwarz inequality gives $\sum_rt_r|\mathsf a_r|\le(\|Z'\|_\vee\Tr Z)^{1/2}$. Hence
\begin{align*}
  \|\dG^{(2k)}(Z')\|_{(n)}&\le n^k\|Z'\|_\vee+Cn^{k-1}\big(\Tr Z+\sqrt{n\|Z'\|_\vee\Tr Z}\big)\\
  &\le C\big(n^k\|Z'\|_\vee+n^{k-1}\Tr Z\big),
\end{align*}
and $\|Z'\|_\vee\le2\|Z\|_\vee+2\|Z''\|_\vee\le2\|Z\|_\vee+2\Tr Z/n$. Together with the bound on $Z''$, this is
(Y$^{\rm op}_k$).
\end{proof}

\subsection{Conclusion of the proof of Theorem~\ref*{thm:opnorm}(i)}\label{sec:op-proof}

The next lemma contains \eqref{eq:op-goal} as the case $\tilde H=0$, $e=0$, $q=1$. Duality needs the combined form,
because one measure has to serve all polynomials and all $k$.

\begin{lemma}[Combined eigenvalue bound]\label{lem:op-combined}
Let $\dim\cH<\infty$, let $\tilde H$, $c$ and $\eps_w$ be as in Lemma~\ref{lem:s5-eigenbound}, let $e$ be hermitian on $\cH$, and
let $\Theta_1,\dots,\Theta_q$ be hermitian trace-class operators, $\Theta_l$ on $\wedge^{2k_l}\cH$. Then, with
constants $C^{\rm op}_k$ that depend only on $k$,
\begin{multline*}
  \lambda_{\max}\Big(\big(\tilde H+\dG(e)+\textstyle\sum_lH_{\Theta_l}\big)\big|_{\wedge^N\cH}\Big)\\
  \le\sup_{\omega\in\cG_N}\Big[\tilde H(\alpha_\omega)+\Tr e\gamma_\omega+\sum_lN^{-k_l}\langle p_\omega|\Theta_l|p_\omega\rangle\Big]
    +\sum_w|c_w|\eps_w+\sum_lC^{\rm op}_{k_l}\|\Theta_l\|_1N^{-1/2}.
\end{multline*}
\end{lemma}

\begin{proof}
We first replace each $\Theta_l$ by an operator built from vectors with product representations. Fix $l$, let $k=k_l$, and write
$\Theta_l=\sum_jt_j|\Phi_j\rangle\langle\Phi_j|$ with orthonormal $\Phi_j$, so that $\|\Theta_l\|_1=\sum_j|t_j|$. Split
each $\Phi_j$ by Lemma~\ref{lem:op-split} with $\sigma=N^{-1/2}$, and let
$\Theta'_l=\sum_jt_j|\Phi'_j\rangle\langle\Phi'_j|$. Since
$|\Phi\rangle\langle\Phi|-|\Phi'\rangle\langle\Phi'|=|\Phi'\rangle\langle\Phi''|+|\Phi''\rangle\langle\Phi|$ for
$\Phi=\Phi'+\Phi''$,
\[
  H_{\Theta_l}-H_{\Theta'_l}=N^{-k}\sum_jt_j\big(A^*(\Phi'_j)A(\Phi''_j)+A^*(\Phi''_j)A(\Phi_j)\big).
\]
By Proposition~\ref{prop:op-yang}, $\|A(\Phi''_j)\|_{(N)}^2\le CN^{k-1}$, while $\|A(\Phi_j)\|_{(N)}^2$ and
$\|A(\Phi'_j)\|_{(N)}^2$ are at most $CN^k$. So this difference has norm at most $C\|\Theta_l\|_1N^{-1/2}$ on
$\wedge^N\cH$. The pair values change by at most the same amount, since
$N^{-k}|\langle p_\omega|(\Theta_l-\Theta'_l)|p_\omega\rangle|\le C\|\Theta_l\|_1N^{-1/2}$ for all $\omega\in\cG_N$, by
\eqref{eq:op-class} and $\|\Phi''_j\|_\vee\le N^{-1/2}$. It therefore suffices to prove the bound with $\Theta'_l$
in place of $\Theta_l$ in the operator and in the pair values.

Let $\psi$ be an eigenvector for the largest eigenvalue of $\tilde H+\dG(e)+\sum_lH_{\Theta'_l}$ on $\wedge^N\cH$, and
$\varphi$ a BCS state of parity $(-1)^N$ of maximal overlap with $\psi$, so that $\varphi\in\cG_N$ by
Lemma~\ref{lem:s4-thouless}(iv). By \eqref{eq:s4-basic}, the eigenvalue differs from
$\langle\varphi|\cdot\,\varphi\rangle$ by $\langle\chi|\cdot\,\varphi\rangle/\eta$. Both terms are linear in the
operator, so we may bound them summand by summand, for the same $\varphi$. For $\tilde H$ we use the proof of
Proposition~\ref{prop:s4-expansion}(i), as in Lemma~\ref{lem:s5-eigenbound}. It uses only that $\varphi$ maximizes the
overlap with $\psi$. The term $\dG(e)$ contributes exactly $\Tr e\gamma_\varphi$, since
$\langle\chi|\dG(e)\varphi\rangle=0$ by Lemma~\ref{lem:s4-thouless}(i). For
$H_{\Theta'_l}=\sum_jt_jW_j^*W_j$, with $W_j=N^{-k/2}A(\Phi'_j)$, we use Proposition~\ref{prop:op-grouped}. Its numbers
$\mathsf a_j=N^{-k/2}\langle\Phi'_j|p_\varphi\rangle$ satisfy $|\mathsf a_j|\le2$ and
$\sum_jt_j|\mathsf a_j|^2=N^{-k}\langle p_\varphi|\Theta'_l|p_\varphi\rangle$, so $H_{\Theta'_l}$ contributes this pair
value up to $C\|\Theta_l\|_1N^{-1/2}$. Adding the bounds gives the claim.
\end{proof}

\emph{Duality.} We apply Lemma~\ref{lem:s5-duality} as in the proof of Theorem~\ref{thm:dF}(i), with a third kind
of index: for every $k$ and every hermitian trace-class $\Theta$ on $\wedge^{2k}\cH$,
$f_\Theta(\omega)=N^{-k}\langle p_\omega|\Theta|p_\omega\rangle$, $x_\Theta=\Tr\rho\,H_\Theta=N^{-k}\Tr\gamma^{(2k)}_\rho\Theta$
and $\eps_\Theta=C^{\rm op}_k\|\Theta\|_1N^{-1/2}$. These are real, so Lemma~\ref{lem:op-combined}, applied to the
operators $\Re(c_\Theta)\Theta$, gives the assumption. Since the operator norm is dual to the trace norm, the
conclusion is \eqref{eq:opnorm} for every $k$, with the same measure. The phase averaging changes none of these
integrals, since $p_{e^{\mathrm i\theta}\alpha}=e^{\mathrm ik\theta}p_\alpha$.

For $\dim\cH=\infty$ we take $\mathcal K=\cA_N$ as there, and $f_\Theta$ is weakly continuous on it: if $\Theta$ has
finitely many nonzero matrix elements $\langle e_I|\Theta|e_J\rangle$, it is a polynomial in finitely many coefficients
of $\alpha$, and in general it is a uniform limit of such functions, since $\|p_\alpha\|\le\|\alpha\|^k/\sqrt{k!}$.
Lemma~\ref{lem:op-combined} extends to $\dim\cH=\infty$ by compression, as in Lemma~\ref{lem:s5-eigenbound}(b), since
$\|\dG^{(2k)}(\Theta)\|_{(N)}\le\binom N{2k}\|\Theta\|_1$ and the compressions of $\Theta$ converge in trace norm.\hfill$\square$

\subsection{Optimality of the rate: proof of Theorem~\ref*{thm:opnorm}(ii)}\label{app:optimal-opnorm}

We superpose two states that differ by trading two condensed pairs for one
quartet. The $2k$-particle density matrix then has an off-diagonal element of order $N^{k-1/2}$. A quartet spread over
$m$ sets of four orbitals has overlap $O(m^{-1/2})$ with every $p_\alpha$, so no mixture of BCS states produces this
element.

Let $k\ge2$ and let $N\ge8k$ be even. The state consists of a pair condensate and about $N/(8k)$ quartets. Let $\cH$ contain
orthonormal orbitals $e_l,e_{\bar l}$, $l\le K_0$, for the pairs and $f_{i1},\dots,f_{i4}$, $i\le m$, for the quartets,
and put
\[
  g_0=K_0^{-1/2}\sum_{l\le K_0}e_l\wedge e_{\bar l},\quad B_0=B(g_0),\qquad
  Q^*=m^{-1/2}\sum_{i\le m}a^*_{i1}a^*_{i2}a^*_{i3}a^*_{i4},
\]
with $a^*_{iu}=a^*(f_{iu})$. Let $|n,q\rangle$ be the normalized vector proportional to $B_0^{*n}Q^{*q}|0\rangle$.
As in Appendix~\ref{app:optimal}, $K_0^{1/2}B_0$ and $m^{1/2}Q$ are lowering operators of quasi-spins (the quartet
creators commute and square to zero), so
\[
  B_0|n,q\rangle=\sqrt{n(K_0-n+1)/K_0}\,|n-1,q\rangle,\qquad Q|n,q\rangle=\sqrt{q(m-q+1)/m}\,|n,q-1\rangle .
\]
Let $q=\lfloor N/(8k)\rfloor$, $n_0=N/2-2q$, and let $\Psi=(|n_0,q\rangle+|n_0-2,q+1\rangle)/\sqrt2$, a state of $N$
fermions. As a test operator take $\Theta=|\Phi_1\rangle\langle\Phi_2|+|\Phi_2\rangle\langle\Phi_1|$ with the unit vectors
$\Phi_1\propto B_0^{*k}|0\rangle$, $k$ pairs, and $\Phi_2\propto Q^*B_0^{*(k-2)}|0\rangle$, one quartet and $k-2$ pairs.
They are orthogonal, so $\Theta$ has rank two and $\|\Theta\|_1=2$.

\emph{The quantum value.} The operator $A^*(\Phi_1)A(\Phi_2)$ trades a quartet for two pairs. It maps
$|n_0-2,q+1\rangle$ to a multiple $\tau|n_0,q\rangle$ and $|n_0,q\rangle$ to a vector orthogonal to $\Psi$, so
$\Tr\Theta\gamma^{(2k)}_\Psi=2\Re\langle\Psi|A^*(\Phi_1)A(\Phi_2)\Psi\rangle=\tau$. As $K_0$ and $m$
tend to infinity at fixed $N$, the quasi-spin formulas give
\[
  \tau\to\sqrt{q+1}\,\Big(\frac{(n_0-2)!}{(n_0-k)!}\,\frac{n_0!}{(n_0-k)!}\Big)^{1/2}\frac1{\sqrt{k!\,(k-2)!}}
  \ge\frac{\sqrt{q+1}\,(n_0-k+1)^{k-1}}{\sqrt{k!\,(k-2)!}} ,
\]
and with $q+1\ge N/(8k)$ and $n_0-k+1\ge N/8$ the right side is at least $4c^{\rm op}_kN^{k-1/2}$, where
$c^{\rm op}_k=(8k)^{-1/2}8^{-(k-1)}/(4\sqrt{k!(k-2)!})$. So for $K_0$ and $m$ large, $N^{-k}\Tr\Theta\gamma^{(2k)}_\Psi\ge3c^{\rm op}_kN^{-1/2}$.

\emph{The pair value.} We show that $|\langle\Phi_2|p_\alpha\rangle|\le Cm^{-1/2}\|\alpha\|^k$ for every
$\alpha\in\wedge^2\cH$. Since $\Phi_2$ is the wedge product of the quartet vector
$m^{-1/2}\sum_if_{i1}\wedge\cdots\wedge f_{i4}$ and a unit vector,
$|\langle\Phi_2|p_\alpha\rangle|\le m^{-1/2}\sum_i\|Q_ip_\alpha\|$ with $Q_i=a(f_{i4})\cdots a(f_{i1})$.
In an orthonormal basis $(e_x)$ containing the orbitals $f_{iu}$, let $\alpha_x=\sum_y\mathsf A_{xy}e_y$, with
$\mathsf A$ the coefficient matrix of $\alpha$, so that $[a_x,B^*(\alpha)]=a^*(\alpha_x)$ and
$\sum_x\|\alpha_x\|^2=2\|\alpha\|^2$, and let $s_i$ be the sum of $\|\alpha_x\|^2$ over the four orbitals $x$ of the
quartet $i$. Moving the four annihilators of $Q_i$ to the right through $B^*(\alpha)^k|0\rangle$ gives at most
$4!\,k^4$ terms. In a term where $r\le2$ of the annihilators meet a creator $a^*(\alpha_y)$ produced by an earlier one,
$4-r$ factors $B^*(\alpha)$ are used up, $r$ matrix elements $\mathsf A_{yx}$ with $|\mathsf A_{yx}|\le\|\alpha_y\|$
appear, and $4-2r$ creators $a^*(\alpha_x)$ remain, with $x,y$ in the quartet $i$. By Lemma~\ref{lem:bcs-pairops}
the term has norm at most $C\|\alpha\|^{k-4+r}s_i^{(4-r)/2}\le C\|\alpha\|^{k-2}s_i$, since $s_i\le2\|\alpha\|^2$ and
$4-r\ge2$. Summing over the disjoint quartets, with $\sum_is_i\le2\|\alpha\|^2$, gives
$\sum_i\|Q_ip_\alpha\|\le C\|\alpha\|^k$. With $|\langle\Phi_1|p_\alpha\rangle|\le\|p_\alpha\|\le\|\alpha\|^k/\sqrt{k!}$,
it follows that every probability measure $\mu$ on $\{\|\alpha\|^2\le N/2\}$ satisfies
\[
  \Big|\Tr\Theta\int N^{-k}|p_\alpha\rangle\langle p_\alpha|\,d\mu(\alpha)\Big|\le2N^{-k}\sup_\alpha|\langle\Phi_1|p_\alpha\rangle||\langle\Phi_2|p_\alpha\rangle|\le Cm^{-1/2}.
\]

\emph{Conclusion.} Let $\Delta$ be the difference of the two operators in \eqref{eq:opnorm}, for $\rho=|\Psi\rangle\langle\Psi|$
and any such $\mu$. Then $\|\Delta\|\ge|\Tr\Theta\Delta|/\|\Theta\|_1\ge\frac12(3c^{\rm op}_kN^{-1/2}-Cm^{-1/2})\ge c^{\rm op}_kN^{-1/2}$
for $K_0$ and $m$ large.

\subsection{Yang's bound: proof of Theorem~\ref*{thm:yang}}\label{app:yang}

The upper bound is a corollary of the de Finetti theorem in operator norm. By Theorem~\ref{thm:opnorm}(i),
$\gamma^{(2k)}_\rho$ is, up to $O(N^{k-1/2})$, a mixture of the operators $|p_\alpha\rangle\langle p_\alpha|$, so up
to this error its largest eigenvalue is at most the largest $\|p_\alpha\|^2$. For odd $K$ we use Bell's argument
\cite{Bell62}. The lower bound is a computation for Yang's states.

\begin{proof}[Proof of Theorem~\ref{thm:yang}]
\emph{Upper bound.} Theorem~\ref{thm:opnorm}(i) gives a probability measure $\mu$ on pair amplitudes $\alpha$ such that
\begin{equation}\label{eq:op-witness}
  \Tr\gamma^{(2k)}_\rho Z\le\int\langle p_\alpha|Z|p_\alpha\rangle\,d\mu(\alpha)+C^{\rm op}_kN^{k-1/2}\Tr Z
\end{equation}
for every positive trace-class operator $Z$ on $\wedge^{2k}\cH$. Here $\alpha=\alpha_\omega$ with $\omega\in\cG_N$ if
$M<\infty$, and $\alpha\in\cA_N$ if $M=\infty$. In both cases $\|\alpha\|^2\le\frac12N(1-N/M)$, by
Remark~\ref{rem:holes} if $M<\infty$ and by Lemma~\ref{lem:AN}(ii) if $M=\infty$.
By Lemma~\ref{lem:bcs-pairops}, $B^*(\alpha)$ maps $\wedge^{2j-2}\cH$ to $\wedge^{2j}\cH$ with norm at most
$\sqrt j\,\|\alpha\|$, so $\|B^*(\alpha)^k|0\rangle\|^2\le k!\,\|\alpha\|^{2k}$ and
\[
  \|p_\alpha\|^2\le\frac{\|\alpha\|^{2k}}{k!}\le\frac1{k!}\Big(\frac N2\Big(1-\frac NM\Big)\Big)^k ,
\]
the first term of the bound in Theorem~\ref{thm:yang}. Both inequalities are equalities up to a factor $1+O(1/N)$
for the amplitude of the BCS state in the example of Section~\ref{sec:setting}, if $N$ and $M$ are even and the pair
modes span $\cH$. Its projection is Yang's state. It remains to show that
$\langle\Phi|\gamma^{(K)}_\rho|\Phi\rangle\le\sup_\alpha\|p_\alpha\|^2+CN^{k-1/2}$ for unit vectors $\Phi$.

\emph{Even $K=2k$.} For a unit vector $\Phi\in\wedge^{2k}\cH$, \eqref{eq:op-witness} with
$Z=|\Phi\rangle\langle\Phi|$ gives this bound.

\emph{Odd $K=2k+1$.} Let $\Phi\in\wedge^{2k+1}\cH$ be a unit vector. In Lemma~\ref{lem:op-normal} with $\ell=2k+1$,
the term $j=\ell$ is $-A^*(\Phi)A(\Phi)$, and since $A(\Phi)A^*(\Phi)\ge0$ and the other terms with odd $j$ are
negative,
\[
  A^*(\Phi)A(\Phi)\le\sum_{i=0}^k\dG^{(2i)}(Z_{2i}),\qquad Z_{2k}=\sum_x|a_x\Phi\rangle\langle a_x\Phi| .
\]
For $i<k$, $\Tr\gamma^{(2i)}_\rho Z_{2i}\le CN^i$ by the even case, since
$\Tr Z_{2i}=\binom{2k+1}{2i}$. For $i=k$ we use \eqref{eq:op-witness} with $Z=Z_{2k}$, of trace $2k+1$.
Let $Tf=a^*(f)p_\alpha$, a linear map from $\cH$ to $\wedge^{2k+1}\cH$. Then
$\langle p_\alpha|Z_{2k}|p_\alpha\rangle=\sum_x|\langle\Phi|Te_x\rangle|^2=\langle\Phi|TT^*|\Phi\rangle\le\|T^*T\|$, and
$T^*T\le\|p_\alpha\|^2$, since $\langle f|T^*T|f\rangle=\|a^*(f)p_\alpha\|^2=\|f\|^2\|p_\alpha\|^2-\|a(f)p_\alpha\|^2$. This
gives the bound.

\emph{Lower bound.} Let $N=2n$ and $M=2m$. Yang's states are $B^*(g_{\rm Y})^n|0\rangle$, normalized, with $g_{\rm Y}$
as in Section~\ref{sec:setting} and pair modes spanning $\cH$, and for odd $K$ the same kind of state of $n-1$ pairs
on $m-1$ pair modes with the remaining mode filled. In our normalization, their $\gamma^{(K)}$ has the eigenvalue
$\binom nk\binom{m-n+k}k/\binom mk$ for $K=2k$ and $\binom{n-1}k\binom{m-n+k}k/\binom{m-1}k$ for $K=2k+1$
\cite[Eqs.~(9) and (10)]{Yang63}, \cite[Corollary~3.7]{CarlenLiebReuvers16}. Each of the $k$ factors of these ratios is
at least $1-\frac nm$, so both values are at least $\binom{n-1}k(1-\frac nm)^k$, which is the first term minus
$O(N^{k-1})$. If $N$ or $M$ is odd, we take Yang's state of $2\lfloor N/2\rfloor$ particles on an even number
$M'\ge M-2$ of the orbitals and, if $N$ is odd, put the last particle in a remaining orbital. This does not decrease the
largest eigenvalue, and it changes the first term by $O(N^{k-1})$.
\end{proof}

\section*{Acknowledgements and funding}
I thank Fernando Brand\~ao and the Institute for Quantum Information and Matter (IQIM) at Caltech for their
hospitality during a visit in 2017, at which the question of a fermionic de Finetti theorem came up. Part of this
work was supported by the Royal Society through a Newton International Fellowship (NF160313). I would like to thank
the Isaac Newton Institute for Mathematical Sciences, Cambridge, for support and hospitality during the programme
Mathematics of Many-Body Entanglement, where this paper was finished. This work was supported by EPSRC grant
no.~EP/Z000580/1 and by the Simons Foundation, Award SFI-MPS-T-Institutes-00006117, through a Simons Foundation
Fellowship of the Newton Institute. I am a member of the Gruppo Nazionale per la Fisica Matematica (GNFM) of the
Istituto Nazionale di Alta Matematica Francesco Severi (INdAM).

\section*{Declaration on the use of artificial intelligence}
The paper grew out of heuristic notes that I wrote in 2017, after the visit mentioned above. These proposed a de Finetti theorem for pairs of fermions, with antisymmetrized geminal powers in the role of product states, and its connection with $N$-representability. I shaped these ideas into the present results with Claude (Anthropic), which found the proof strategy and created the first draft. I edited the paper extensively with the help of Claude, checked all the proofs myself, and take full responsibility for its content.


\end{document}